\documentclass[preprint,12pt]{elsarticle}

\usepackage{amssymb}
\usepackage{hyperref}
\usepackage{amsmath}
\usepackage{float}
\usepackage{rotating}
\usepackage{booktabs}
\usepackage{subcaption}
\usepackage{cuted}
\usepackage{bm}

\newcommand{\beqn}{\begin{equation}}
\newcommand{\eeqn}{\end{equation}}
\newcommand{\beqnarr}{\begin{eqnarray}}
\newcommand{\eeqnarr}{\end{eqnarray}}
\newcommand{\baling}{\begin{alignat}{1}}
\newcommand{\ealing}{\end{alignat}}

\newcommand\bU{\boldsymbol U}

\newcommand\bPhi{\boldsymbol{\Phi}}
\newcommand\bPsi{\boldsymbol{\Psi}}
\newcommand\bSigma{\boldsymbol{\Sigma}}
\newcommand\bvarphi{\boldsymbol{\varphi}}

\journal{}

\begin{document}

\begin{frontmatter}



\title{Large-scale CFD analysis of urban airflow and pollutant transport over a 24-hour period associated with POD/PCA analysis: the Vallecas district (Madrid) case study}

\author[first,second]{Paul Jeanney}
\author[third]{Clara Garcia-S\'anchez}
\author[second]{Susana Saiz}
\author[first]{José Miguel Pérez}
\author[first]{Soledad Le Clainche}

\affiliation[first]{organization={ETSI Aeronautica y del Espacio, Universidad Politecnica de Madrid},
            addressline={Plaza Cardenal Cisneros, 3}, 
            city={Madrid},
            postcode={28040},
            country={Spain}}
\affiliation[second]{organization={Arup},
            addressline={Calle de Alfonso XI, 12, Retiro}, 
            city={Madrid},
            postcode={28014},
            country={Spain}}
\affiliation[third]{organization={3D Geoinformation Research Group, Faculty of Architecture and the Built Environment, Delft University of Technology},
            city={Delft},
            postcode={2628 BL},
            country={Netherlands}}

\begin{abstract}
Ambient air pollution from road traffic remains a major health risk in dense urban environments, particularly where residential and educational facilities are located close to high-traffic corridors. This study investigates the Vallecas district of Madrid, an area designated for urban regeneration where approximately 1,400 housing units and a green student residence are planned adjacent to two major motorways. A three-dimensional model of the district, reconstructed from LiDAR point clouds and building footprint data, is used to perform twenty-four hourly Reynolds-Averaged Navier-Stokes (RANS) simulations of the wind field and the passive transport of carbon monoxide, nitrogen oxides and particulate matter. The simulations reproduce the most polluted day recorded in 2024 and are driven by measured hourly meteorological conditions together with road-traffic emissions. To analyse this large dataset, Proper Orthogonal Decomposition (POD) and Principal Component Analysis (PCA) are applied. To the authors' knowledge, this is the first study to perform a joint POD analysis on a combined velocity-pollutant concentration dataset in a real large-scale urban CFD configuration, statistically linking the two fields at the snapshot level rather than through physical feedback. Whereas previous urban POD studies have generally decomposed the velocity field alone, coupling the pollutant field allows the resulting modes to relate the dominant airflow structures directly to pollutant transport and accumulation. POD arrange the variables jointly within the snapshot matrix, to obtain the spatial modes, while PCA quantifies the contribution of each hourly simulation to every POD mode. Together, they identify the dominant flow structures and associated pollutant patterns, and reveal which hourly wind conditions activate each mode. This jointly decomposed representation reveals wind patterns linked to the most energetic modes that are not identified by single-variable analyses of either the velocity or pollutant fields alone. The leading coupled-variable modes correspond to stagnation conditions, primarily associated with weak winds from the dominant wind sector, which lead to enhanced pollutant accumulation within the urban canopy. Such conditions are frequent in Madrid, where atmospheric stagnation affects more than 40\% of days per year. The proposed methodology provides a physically interpretable framework for identifying the flow structures governing urban pollutant dispersion and will be incorporated into ModelFLOWs-app\footnote{The software is available at \url{https://modelflows.github.io/modelflowsapp/}.}.
\end{abstract}




\end{frontmatter}




\section{Introduction}

Ambient outdoor air pollution remains one of the leading environmental health risks worldwide, contributing to millions of premature deaths each year through cardiovascular and respiratory diseases \citep{cohen2017estimates,lelieveld2015contribution,brunekreef2002air}, and to hundreds of thousands of deaths annually across Europe \citep{EEA2024}. A recent review of the health impacts of nitrogen oxides (NO$_x$), carbon dioxide (CO$_2$) and particulate matter (PM) identifies vehicle exhaust and industrial activity as their dominant sources and associates inhalation exposure with respiratory, cardiovascular and neurological disorders \citep{taha2025comprehensive}. The same review stresses that these pollutants do not act in isolation: NO$_x$ reacts with volatile organic compounds to form ozone, and PM acts as a carrier for toxic gases, so that combined exposure aggravates the individual health outcomes. The magnitude of the long-term effect has been quantified by a meta-analysis of cohort studies, which reports an excess mortality risk of 6\% for all causes and 11\% for cardiovascular disease per 10 $\mu$g/m$^3$ increase in PM$_{2.5}$, with similar associations for NO$_2$ and elemental carbon, both markers of combustion sources \citep{hoek2013long}. The growing evidence that health effects occur even at relatively low pollutant concentrations has led the World Health Organization to tighten its air quality guidelines in 2021 \citep{who2021aqg}, while the revised European Ambient Air Quality Directive has brought regulatory limit values substantially closer to these recommendations \citep{EU2024aaqd}. Within urban environments, carbon monoxide (CO), NO$_x$ and PM are among the pollutants of greatest concern because they originate primarily from road traffic and their dispersion is strongly influenced by local meteorological conditions and the surrounding built environment. These pollutants can be treated as passive scalars in Computational Fluid Dynamics (CFD) simulations \citep{Warhaft2000,Tominaga2013}, making them suitable indicators for investigating street-scale transport processes with low computational costs. In particular, CO provides a useful tracer of traffic-related emissions while also acting as a precursor of both CO$_2$ and ozone formation.

Road traffic remains the dominant source of urban CO, NO$_x$ and PM emissions, and numerous epidemiological studies have demonstrated the increased health risks associated with living close to major roads \citep{hei2010traffic,boogaard2022long}. Pollutant concentrations within cities, however, are usually not controlled by emissions alone. The interaction between traffic intensity, atmospheric conditions and the complex urban geometry produces highly heterogeneous concentration fields, with street canyons, building wakes and recirculation regions often creating local hotspots of poor air quality \citep{Gousseau2011,Vardoulakis2003}. Conventional monitoring networks cannot resolve these small-scale spatial variations, making high-resolution CFD an essential tool for investigating pollutant transport and exposure in urban environments \citep{Tominaga2013,Gousseau2011,Blocken2015}.

The present work focuses on the Puente de Vallecas (Madrid, Spain) district, a densely urbanised area bordered by major transport corridors and containing residential neighbourhoods, schools and public facilities. The district has recently been identified by the Madrid municipality as a strategic urban regeneration area, with plans including approximately 1,400 new housing units and a green student residence \citep{ElEconomista2024Vallecas}. Assessing how future developments may influence pollutant exposure therefore requires a detailed understanding of the existing ventilation and dispersion mechanisms. To this end, a three-dimensional model of the district was generated using the open-source tool city4CFD \citep{city4cfd}, based on LiDAR point clouds and building footprint data from the Madrid Geoportal website, producing a Level of Detail 2.2 representation that balances geometric realism with computational cost.

Airflow and pollutant dispersion were simulated using the RANS-based \texttt{simpleFoam} solver within OpenFOAM \citep{openfoam}, coupled with passive scalar transport for CO, NO$_x$ and PM. Rather than analysing a single representative wind condition, twenty-four independent CFD simulations were performed, one for each hour of the most polluted day recorded in 2024. Every simulation incorporated the measured hourly wind speed and direction together with the corresponding estimated traffic emissions, providing a realistic representation of the diurnal variability of both the atmospheric forcing and the emission sources. This simulation campaign produced a comprehensive database of urban flow and pollutant fields from which the dominant transport mechanisms can be extracted.

Although CFD provides detailed information on airflow and pollutant dispersion, interpreting a large ensemble of high-resolution simulations remains challenging. Modal decomposition techniques such as Proper Orthogonal Decomposition (POD) offer an effective way of reducing the dimensionality of the dataset while preserving its dominant coherent structures \citep{Lumley1967,Berkooz1993,Sirovich1987}. POD has become one of the standard modal decomposition techniques in fluid mechanics \citep{Taira2017}, and has been applied to urban configurations to identify the coherent structures, such as arch vortices, that govern momentum transport around buildings \citep{PODurban1,PODurban2}. It is also used to build reduced-order models of transient flows, either on its own or combined with Dynamic Mode Decomposition \citep{LeClainche2015,LeClainche2021}. In contrast to the conventional application of POD to transient LES or experimental datasets, where it is used to identify oscillatory dynamics, the present work applies POD to an ensemble of twenty-four statistically independent steady RANS solutions. In this context, the decomposition is used not to analyse temporal evolution, but to identify the dominant spatial flow and pollutant structures associated with the different meteorological conditions sampled throughout the day.

The POD analysis is complemented by Principal Component Analysis (PCA) \citep{Hotelling1933, PCA}, which quantifies the contribution of each hourly simulation to every POD mode. Because the velocity and the pollutant concentration have different units and numerical ranges, the data are auto-scaled before the decomposition so that both variables contribute equally to the resulting modes. This provides a direct link between the extracted coherent structures and the corresponding meteorological conditions, allowing the dominant transport mechanisms to be interpreted in terms of specific wind conditions rather than simply as mathematical modes. Together, POD and PCA transform the CFD database into a compact and physically interpretable description of the urban flow and dispersion behaviour.

The principal novelty of this work lies in extending the modal analysis beyond the conventional single-variable framework. Previous studies have generally applied POD in single-variable only (generally with velocity fields) \citep{PODurban1,PODurban2}. Here, the decomposition is performed not only on each variable separately but also, to the authors' knowledge for the first time in a realistic urban CFD application, on a coupled dataset containing both the velocity magnitude and pollutant concentration. By analysing the two fields simultaneously, the resulting POD modes directly relate the dominant airflow structures to pollutant transport and accumulation, while the associated PCA identifies the meteorological conditions under which these coupled mechanisms develop. This joint velocity-pollutant analysis provides information that cannot be obtained directly from separate decompositions of the flow and scalar fields.

The objectives of this study are therefore threefold: (1) to compile an hourly estimation of meteorological conditions together with road-specific traffic emissions estimated using the COPERT methodology and traffic data for the most polluted day recorded in 2024; (2) to perform a campaign of twenty-four CFD simulations, one for each hourly condition, in order to resolve the corresponding urban airflow and pollutant dispersion over the Vallecas district; and (3) to apply POD and PCA, both separately and in a coupled velocity-pollutant framework, to identify the dominant transport structures and the meteorological conditions governing pollutant accumulation. Together, these steps establish a workflow that combines physics-based numerical simulation with data-driven modal analysis to improve the understanding of urban pollutant transport physics in this area and to support urban planning actions.

\section{Case study description}

\subsection{Geographical location and urban characteristics}

\begin{figure*}[ht]
  \centering
  \includegraphics[width=1\textwidth]{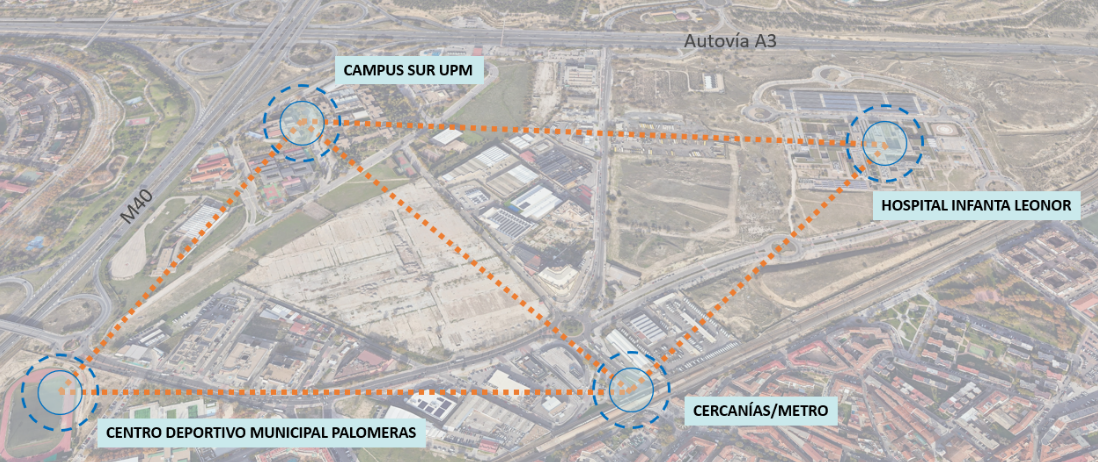}
  \caption{Zone of interest, Puente de Vallecas, according to the requests of the Ayuntamiento de Madrid. Base map from Google Maps \citep{GoogleMaps}.}
  \label{ZOI}
\end{figure*}

The study area (figure \ref{ZOI}) is located within the Puente de Vallecas district, in the southeastern part of Madrid, Spain. The selected domain stands at the intersection of two of the city's principal eastern transport infrastructures, the A-3 motorway and the M-40 ring road, and is surrounded by residential neighbourhoods, educational facilities, healthcare services and public institutions, including the Campus Sur of the Universidad Politécnica de Madrid (UPM), the Hospital Infantil Universitario Niño Jesús, a Cercanías-Metro interchange and the Palomeras municipal sports complex. This combination of intense traffic activity and strategic infrustructures uses makes the area particularly suitable for investigating urban pollutant dispersion and population exposure.

Puente de Vallecas has recently been designated by the Ayuntamiento de Madrid as a priority area for urban regeneration \citep{ElEconomista2024Vallecas}. The redevelopment project includes the construction of approximately 1,400 residential units, a green student residence and substantial improvements to public spaces and urban infrastructure, with the objective of transforming a former industrial area into a sustainable mixed-use neighbourhood. As the district is expected to accommodate a growing residential population while remaining adjacent to major traffic corridors, understanding the existing air quality and ventilation characteristics is essential for supporting future planning decisions.

The A-3 and M-40 constitute two of the busiest road corridors in the Madrid metropolitan area. The A-3 provides the main eastern radial connection between Madrid and the Mediterranean region, carrying large volumes of transport and freight traffic, as well as with residential suburbs and local business/industrial parks, which are actually the main drivers of day-to-day traffic. Instead, the M-40 distributes traffic around the metropolitan area by linking the city's principal radial motorways. Their proximity to the city's center generates persistent traffic congestion and consequently high emissions of traffic-related pollutants, including CO, NO$_x$ and PM, making this sector one of the most emission-intensive environments within the city. The close coexistence of major emission sources with residential areas, educational buildings and recreational facilities creates a particularly sensitive urban environment in which pollutant exposure is governed by complex interactions between traffic emissions, local meteorological conditions and the surrounding urban morphology. 

\section{Passive scalar modelling and road pollutants estimations}
\label{sec:passive_scalar}

Pollutant dispersion is modelled using the passive scalar transport formulation \citep{Warhaft2000,Tominaga2013}, which assumes that the transported species are sufficiently dilute that they do not modify the flow field. The instantaneous transport equation for a passive scalar concentration $c$ is given by:

\begin{equation}
\frac{\partial c}{\partial t}
+ \nabla \cdot \left( \mathbf{u}\, c \right)
= \nabla \cdot D_m\, \nabla c + \dot{S}_c,
\label{eq:scalar_inst}
\end{equation}

where $\mathbf{u}$ is the instantaneous velocity field, $D_m$ is the molecular diffusivity of the species in air, and $\dot{S}_c$ represents the volumetric source term associated with road-traffic emissions.

Assuming a statistically stationary flow with clear time-scale separation between mean flow dynamics and turbulent fluctuations, the Reynolds decomposition is applied to the velocity vector and scalar concentration ($\mathbf{u} = \overline{\mathbf{U}} + \mathbf{u}'$ and $c = \bar{c} + c'$). Here, overbars denote time-averaged quantities and primes represent turbulent fluctuations. Time-averaging equation (1) then yields,

\begin{equation}
\frac{\partial \bar{c}}{\partial t}
+ \nabla \cdot \left( \bar{\mathbf{U}}\,\bar{c} \right)
= \nabla \cdot \left( D_m\, \nabla \bar{c} \right)
- \nabla \cdot \overline{\mathbf{u}' c'}
+ \dot{S}_c.
\label{eq:scalar_rans_open}
\end{equation}

The turbulent scalar flux, $\overline{\mathbf{u}'c'}$, whose divergence appears in equation \eqref{eq:scalar_rans_open}, is unclosed and must be modelled. In this work, the closure is provided through the Gradient Diffusion Hypothesis (GDH), which assumes that the turbulent scalar flux is proportional to the local mean concentration gradient,

\begin{equation}
\overline{\mathbf{u}' c'} = -D_t\, \nabla \bar{c}
= -\frac{\nu_t}{Sc_t}\, \nabla \bar{c},
\label{eq:gdh}
\end{equation}

where $D_t$ is the turbulent diffusivity, $\nu_t$ is the eddy viscosity supplied by the turbulence model, and $Sc_t$ is the turbulent Schmidt number. Substituting equation \eqref{eq:gdh} into equation \eqref{eq:scalar_rans_open} yields the closed RANS transport equation,

\begin{equation}
\frac{\partial \bar{c}}{\partial t}
+ \nabla \cdot \left( \bar{\mathbf{U}}\,\bar{c} \right)
= \nabla \cdot \left[ \left( \frac{\nu}{Sc} + \frac{\nu_t}{Sc_t} \right) \nabla \bar{c} \right]
+ \dot{S}_c.
\label{eq:scalar_transport}
\end{equation}

The passive scalar transport is solved in a fully decoupled, one-way-coupled manner. The RANS momentum and turbulence equations are first advanced to full convergence, yielding the steady mean velocity field $\bar{\mathbf{U}}$ and eddy-viscosity distribution $\nu_t$. This converged flow field is then frozen, and equation \eqref{eq:scalar_transport} is solved as a separate step for each pollutant species. Since the scalar exerts no feedback on the momentum equations, the concentration field does not influence the velocity solution, and several species can be transported on the same frozen flow field without repeating the flow computation. The scalar transport is dominated by turbulent mixing, and the turbulent Schmidt number was fixed at $\mathrm{Sc}_t=0.7$, in agreement with values commonly adopted for atmospheric and urban dispersion simulations \citep{Tominaga2013,Blocken2015}.

The passive scalar approach has been extensively validated against both wind-tunnel experiments and full-scale field measurements of urban pollutant dispersion \citep{Tominaga2013,Gousseau2011,Vardoulakis2003}. One of its principal advantages is that, once the airflow has been computed, multiple pollutant species can be transported independently without requiring additional flow simulations. Their computations are relatively cheap compared to the corresponding CFD simulation. 

At the neighbourhood scale, pollutant dispersion is controlled by the interaction between the approaching atmospheric boundary layer and the urban morphology. Buildings modify the incoming flow through separation, wake formation and recirculation, generating highly heterogeneous ventilation patterns. Within street canyons, these flow structures can significantly reduce ventilation efficiency and promote pollutant accumulation at pedestrian level, while relatively small variations in wind direction may substantially alter the resulting concentration fields \citep{Gousseau2011,Vardoulakis2003}. Resolving these flow features is therefore essential for accurately predicting urban pollutant dispersion and assessing air-quality conditions in densely built environments.

\subsection{Estimation procedure of road traffic emissions}

The estimation of traffic-related emissions from the A-3 and M-40 motorways required three main inputs: hourly traffic flows, mean vehicle speeds, and fleet composition. In the following, $r \in \{\mathrm{A3},\mathrm{M40}\}$ denotes the road, $g \in \{L,H\}$ the vehicle group (light or heavy vehicles), and $h=0,\ldots23$ the hour of the day, with $h=0$ corresponding to the interval 00:00-01:00. The day studied comes from the 2024 air-quality monitoring data coming from the Madrid City Council \cite{AyuntamientoMadridMeteo}, which identified February 1st as the most polluted day of the year in terms of NO$_x$. The traffic flows and mean speeds were therefore estimated for taking this day as a base.

Daily traffic volumes were obtained from the counting stations of the Spanish Ministry of Transport \citep{MITMA2024}. For the A-3, the traffic volumes of an average Thursday in February 2024 were used, giving $N_{\mathrm{A3},L}=156{,}465$ light vehicles and $N_{\mathrm{A3},H}=8{,}742$ heavy vehicles per day. For the M-40, only the annual average daily traffic (AADT) for 2024 was available. These volumes were converted to estimates for an average Thursday in February by applying the ratio observed on the A-3:

\begin{equation}
N_{\mathrm{M40},g}
=
\mathrm{AADT}_{\mathrm{M40},g}
\frac{N_{\mathrm{A3},g}}
{\mathrm{AADT}_{\mathrm{A3},g}},
\label{eq:m40_daily}
\end{equation}

where $N_{r,g}$ is the daily number of vehicles in group $g$ on road $r$ for an average Thursday in February, and $\mathrm{AADT}_{r,g}$ is the corresponding annual average daily traffic. This gives $N_{\mathrm{M40},L}=144{,}809$ and $N_{\mathrm{M40},H}=8{,}525$ vehicles per day.

The daily traffic volumes were distributed over the 24 hours using the hourly profiles of an average Thursday of February 2024. The station provides the percentage of daily traffic passing in each direction for each hour, separately for light and heavy vehicles. The two directions were combined into a single hourly profile for each group, weighted by their respective daily traffic volumes:

\begin{equation}
\phi_g(h)
=
\frac{
a_{1,g}(h)D_{1,g}
+
a_{2,g}(h)D_{2,g}
}{
\displaystyle
\sum_{h'=0}^{23}
\left[
a_{1,g}(h')D_{1,g}
+
a_{2,g}(h')D_{2,g}
\right]
},
\label{eq:profile}
\end{equation}

where $a_{1,g}(h)$ and $a_{2,g}(h)$ are the hourly traffic percentages in directions 1 and 2, respectively, and $D_{1,g}$ and $D_{2,g}$ are the corresponding daily traffic volumes, while $h'$ is the summation index. The resulting profile satisfies $\sum_{h=0}^{23}\phi_g(h)=1$. The hourly traffic flows of light and heavy vehicles on road $r$ were then calculated as

\begin{equation}
Q_{r,L}(h)=N_{r,L}\phi_L(h),
\qquad
Q_{r,H}(h)=N_{r,H}\phi_H(h),
\label{eq:hourly_flow}
\end{equation}

where $Q_{r,L}(h)$ and $Q_{r,H}(h)$ are expressed in vehicles per hour. Since no hourly traffic profiles were available for the M-40, the profiles obtained at the A-3 station were applied to both roads.

The hourly mean speed on the A-3, $v_{\mathrm{A3}}(h)$, was calculated from the measurements provided by the Madrid City Council detector network \citep{AyuntamientoMadridMeteo}, by averaging the four 15-minute measurements within each hour. As no continuous speed data were available for the M-40, its hourly speed profile was estimated from the A-3 profile and adjusted using the two measurements reported by Gramaglia et al. \citep{Gramaglia}. 

The fleet was divided into six vehicle categories: diesel passenger cars, petrol passenger cars, light commercial vehicles, motorcycles, trucks, and buses. The first four categories form the light-vehicle group, while trucks and buses form the heavy-vehicle group. The proportion of each category within its group was determined from the 2024 vehicle-class counts at the corresponding station:

\begin{equation}
w_{r,c}
=
\frac{n_{r,c}}{\displaystyle\sum_{c'\in g} n_{r,c'}},
\qquad c\in g,
\label{eq:group_share}
\end{equation}

where $n_{r,c}$ is the daily number of vehicles in category $c$ on road $r$, after accounting for the diesel/petrol split of passenger cars, and the sum runs over all categories of the same group $g$. Since the stations do not provide information on fuel type, passenger cars were further divided into diesel (69.7\%) and petrol (30.3\%) vehicles using the zone C proportions reported by Pérez et al. \citep{Perez2018Fleet}. This subdivision was applied only to passenger cars, which represent the largest part of the traffic (87\% on the A-3 and 82\% on the M-40) and whose emission factors differ strongly between diesel and petrol vehicles. The remaining categories were each represented by a single vehicle class. The two levels of the decomposition have different temporal resolutions: the split between light and heavy vehicles is available for each hour through the hourly profiles of equation \eqref{eq:hourly_flow}, whereas the vehicle-class counts are only provided as daily totals. The proportions $w_{r,c}$ within each group were therefore assumed to remain constant throughout the day, while the share of heavy and light vehicles varies from hour to hour.

The hourly traffic flow of each vehicle category was then obtained from the hourly flow of its corresponding group:

\begin{equation}
Q_{r,c}(h)
=
\begin{cases}
Q_{r,L}(h)\,w_{r,c}, & c\in L,\\[2mm]
Q_{r,H}(h)\,w_{r,c}, & c\in H.
\end{cases}
\label{eq:category_flow}
\end{equation}

This formulation accounts for the hourly variation in the relative proportions of light and heavy vehicles while keeping the composition within each group constant.

\subsection{Emission modelling}

Hourly emissions of CO, NO$_x$, PM were estimated using the COPERT methodology, following the EMEP/EEA Air Pollutant Emission Inventory Guidebook 2024 \citep{COPERT}. COPERT provides hot-exhaust emission factors $EF_{i,c}(v)$, expressed in g/km per vehicle, as a function of vehicle speed for each pollutant $i$ and vehicle category $c$.

Each category was represented by a single COPERT vehicle class: medium diesel passenger cars (Euro 5, DPF), medium petrol passenger cars (Euro 5, PFI), diesel light commercial vehicles (N1-III, Euro 5, DPF), four-stroke motorcycles with engine capacities of 250--750 cm$^3$ (Euro 4), rigid trucks of 20--26 t (Euro V, SCR, 50\% load), and standard urban buses of 15--18 t (Euro V, SCR, 50\% load). These classes were selected in the absence of detailed information on the age and emission standards of the actual vehicle fleet.

Before evaluating the emission factors, vehicle speeds were restricted to the applicable validity range of each COPERT curve. In particular, speeds for trucks and buses were capped at 85 km/h. The same hourly road speed was otherwise applied to all vehicle categories on a given road.

The hourly mass emission rate of pollutant $i$ from road segment $r$ was calculated by summing the contributions of the six vehicle categories:

\begin{equation}
E_{i,r}(h)
=
\frac{L_r}{3.6\times10^6}
\sum_c
Q_{r,c}(h)
EF_{i,c}\bigl(v_r(h)\bigr),
\label{eq:emission}
\end{equation}

where $Q_{r,c}(h)$ is the hourly traffic flow of category $c$ in vehicles per hour, $L_r$ is the length of the road segment within the computational domain in kilometres, and $EF_{i,c}$ is the corresponding emission factor in g/km per vehicle. The lengths of the A-3 and M-40 segments within the computational domain were 3.34 km and 3.00 km, respectively.

\begin{figure*}[!ht]
  \centering
  \includegraphics[width=1\textwidth]{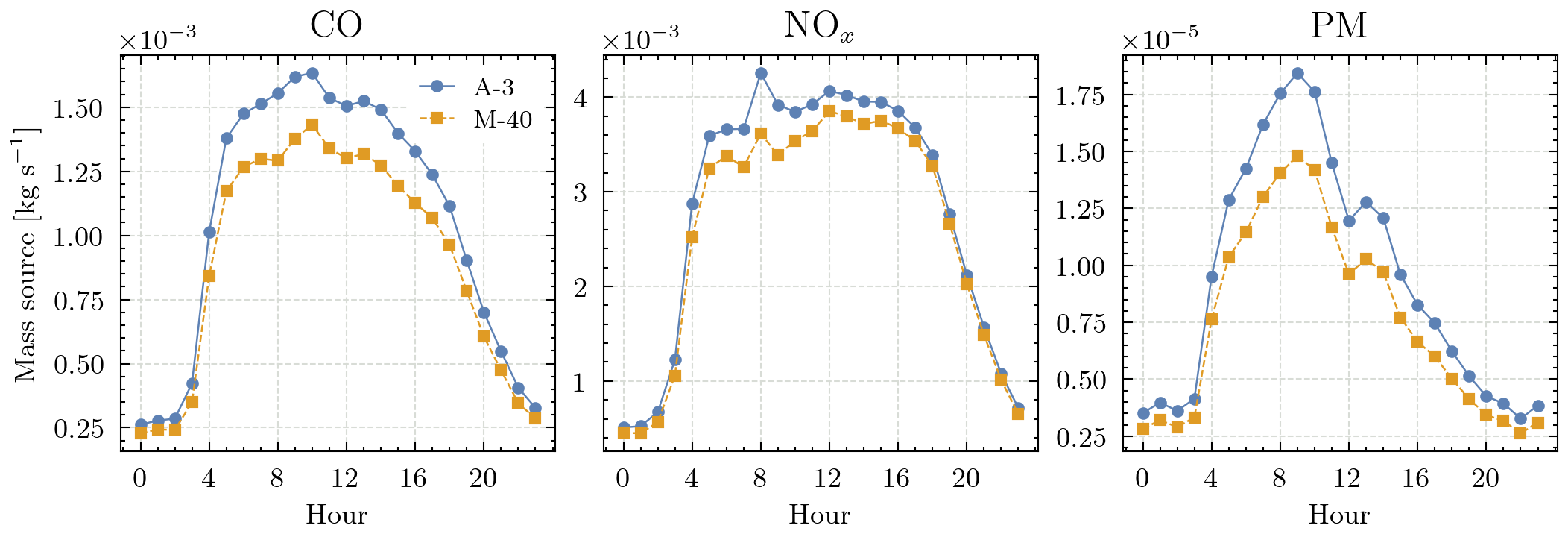}
  \caption{Estimated diurnal profile of the mass source of carbon
  monoxide (CO), nitrogen oxides (NO$_x$) and particulate matter (PM) emitted by road traffic over the course of a day. Emission rates were computed from the hourly
  traffic flow using the COPERT methodology (see equation \eqref{eq:emission}), and reflect the characteristic morning and evening rush-hour peaks. Hours are given in Madrid local time (CET, UTC+1).}
  \label{fig:traffic_profiles}
\end{figure*}

The resulting emission rates were calculated for each road and each hour of the day, providing the source terms for the 24 hourly CFD simulations. Where required by the numerical implementation, the total mass emission rate was converted into a linear or volumetric source term according to the representation of the road emissions in the computational mesh. The resulting hourly emission profiles are presented in figure \ref{fig:traffic_profiles}.

Only hot-exhaust emissions were considered. Cold-start emissions and non-exhaust PM from tyre, brake, and road wear were excluded. NO$_x$ was treated as a passive scalar in the CFD simulations, without modelling chemical transformations between its constituent species. 

\section{CFD model description}

Scale-resolving approaches such as LES \citep{bouzeid2009,garciasanchez2018} resolve a broader range of turbulent scales, but their cost is substantially larger than that of the RANS framework adopted here. As a reference, ref. \citep{garciasanchez2014} reported approximately 340,000 CPU-hours for a single realisation over a comparable urban geometry in 2018, whereas each of the simulations reported here required 6,080 CPU-hours (76 hours of wall-clock time on 80 cores), amounting to 145,920 CPU-hours for the complete set of 24 runs. A further practical limitation is that LES of urban flow is frequently carried out on Cartesian grids combined with an immersed boundary treatment of solid obstacles \citep{peskin2002}, which constrains the attainable grid spacing and, consequently, the geometric detail with which the built environment can be represented. For the prediction of mean wind and mean concentration fields, RANS therefore remains the more feasible option and scales more favourably to the number of wind directions considered here. The limitations of the approach are acknowledged: steady RANS does not represent the unsteady dynamics of the flow, and the eddy-viscosity closure is least accurate in separated regions and building wakes, where local stress equilibrium does not hold. These shortcomings are well documented and the approach has nonetheless been extensively validated against wind-tunnel and field measurements of mean flow in a number of urban configurations \citep{garciasanchez2018,garciasanchez2014,hertwig2012,moonen2011,salim2011}, which supports its use for the mean quantities of interest here.

\subsection{Governing equations}

The airflow within the computational domain is modelled by solving the steady-state incompressible Reynolds-Averaged Navier-Stokes (RANS) equations. The governing equations for momentum and mass conservation are:
\begin{align}
\partial_j \left( \bar{u}_j \bar{u}_i \right) &=
-\frac{1}{\rho}\,\partial_i \bar{p}
+ \nu\,\partial_j \partial_j \bar{u}_i
+ \partial_j \overline{u'_i u'_j},
\label{eq:momentum}
\end{align}
and
\begin{align}
\partial_i \bar{u}_i &= 0,
\label{eq:continuity}
\end{align}

where $\rho$ is the constant air density, $\nu$ is the kinematic viscosity of air ($\nu_{\mathrm{air}}\approx1.5\times10^{-5}$ m$^2$ s$^{-1}$), $\bar{u}_i$ is the Reynolds-averaged velocity, $\bar{p}$ is the mean pressure, and $\overline{u'_i u'_j}$ denotes the Reynolds stress tensor arising from the turbulent velocity fluctuations $u'_i$. Einstein notation is adopted throughout, with repeated indices implying summation over the three Cartesian directions. The operator $\partial_i(\cdot)$ denotes the partial derivative with respect to the coordinate $x_i$. The coordinate system is fixed with respect to the urban geometry: $x$ and $y$ span the horizontal (ground) plane and $z$ is the vertical coordinate, aligned with gravity and normal to the ground.

Closure of the RANS equations is achieved through the Boussinesq eddy-viscosity hypothesis, which relates the Reynolds stresses to the mean strain rate according to:
\begin{equation}
    -\overline{u'_i u'_j} =
    \nu_t \left( \partial_j \bar{u}_i + \partial_i \bar{u}_j \right)
    - \tfrac{2}{3}\,k\,\delta_{ij},
    \label{eq:boussinesq}
\end{equation}

where $\nu_t$ is the eddy viscosity, $k$ is the turbulent kinetic energy (TKE), and $\delta_{ij}$ is the Kronecker delta. The eddy viscosity is obtained using the standard $k$--$\varepsilon$ turbulence model proposed by Launder and Spalding \citep{launder}, in which the transport equations for $k$ and its dissipation rate $\varepsilon$ are:

\begin{align}
\partial_j \left( k\,\bar{u}_j \right) &=
\partial_j \!\left[ \left( \nu + \frac{\nu_t}{\sigma_k} \right) \partial_j k \right]
+ P_k - \varepsilon + S_k,
\label{eq:kEq}
\end{align}
and
\begin{align}
\partial_j \left( \varepsilon\,\bar{u}_j \right) &=
\partial_j \!\left[ \left( \nu + \frac{\nu_t}{\sigma_\varepsilon} \right) \partial_j \varepsilon \right]
+ C_{1\varepsilon}\,\frac{\varepsilon}{k}\,P_k
- C_{2\varepsilon}\,\frac{\varepsilon^{2}}{k}
+ S_\varepsilon,
\label{eq:epsEq}
\end{align}
where $P_k$ represents the production of turbulent kinetic energy by mean velocity gradients. Since the present simulations neglect buoyancy effects and do not include vegetation-induced drag, the source terms are set to $S_k=S_\varepsilon=0$. The model constants are taken as $\sigma_k=1.0$, $C_{1\varepsilon}=1.44$ and $C_{2\varepsilon}=1.92$. Following the recommendations of Hargreaves and Wright \citep{hargreaves2007use}, the turbulent Prandtl number for $\varepsilon$ is assigned the modified value $\sigma_\varepsilon=1.11$ to preserve a horizontally homogeneous neutral atmospheric boundary layer. This formulation is combined with roughness-based wall functions following the methodology of Parente et al. \citep{boundariesUrban2}, as described in the following subsections. Finally, the turbulent or eddy viscosity $\nu_t$ is computed as:
\begin{equation}
    \nu_t = C_\mu \frac{k^2}{\varepsilon},
    \label{eq:nut}
\end{equation}
where $C_\mu=0.09$ is the standard closure coefficient of the $k$--$\varepsilon$ model.

\subsection{Numerical model}

The governing equations were solved using the finite-volume method implemented in OpenFOAM (version 8) \citep{openfoam}. Pressure and velocity coupling was achieved with the Semi-Implicit Method for Pressure Linked equations (SIMPLE) algorithm \citep{Patankar1980}. All spatial terms were discretised using second-order accurate schemes equipped with flux and gradient limiters to enforce boundedness. Gradients of the velocity and of the turbulence quantities were evaluated with the \texttt{cellLimited Gauss linear 1} scheme. The convective term of the momentum equation was discretised with the second-order upwind \texttt{bounded Gauss linearUpwind limited} scheme, the gradient correction being evaluated with the same cell-limited gradient. The convective terms of the $k$ and $\varepsilon$ transport equations, as well as those of the CO, NO$_x$ and PM transport equations \eqref{eq:scalar_transport}, were discretised with the total-variation-diminishing \texttt{bounded Gauss limitedLinear 1} scheme, whose stronger limiting guarantees that the turbulence quantities and the pollutant concentrations remain non-negative. Diffusion terms were discretised with the \texttt{Gauss linear corrected} scheme, the explicit non-orthogonal correction being applied without limiting. In accordance with Godunov's theorem \citep{Godunov1959}, these limiters reduce the reconstruction to first order locally, in the immediate vicinity of steep gradients and local extrema, so that formal second-order accuracy is retained throughout the smooth regions of the flow while spurious oscillations and unphysical negative scalar concentrations are suppressed. This compromise is standard practice for urban CFD on unstructured meshes, where mesh non-orthogonality around building edges makes unlimited second-order schemes prone to instability \citep{Blocken2015,Franke2011}.

The simulations were performed with the MPI-parallelised \texttt{simpleFoam} solver. The pressure equation was solved with a geometric-algebraic multigrid (GAMG) solver using a Gauss--Seidel smoother, while the velocity, the turbulence quantities and the pollutant concentrations were solved with a smooth solver using a symmetric Gauss--Seidel smoother; in all cases the absolute tolerance of the linear solver was $10^{-6}$ and the relative tolerance $0.1$. Under-relaxation factors of $0.3$ were applied to the pressure and $0.7$ to the velocity, turbulence and scalar transport equations, and no non-orthogonal correctors were used. Each case was run for 20,000 iterations; at the end of the run the normalised residuals of all solved variables were of the order of $10^{-7}$.

As described in section \ref{sec:passive_scalar}, the passive scalar transport equations were not solved simultaneously with the momentum equations within the SIMPLE loop. The flow simulation was first run to convergence and, in a second and separate computation, equation \eqref{eq:scalar_transport} was solved on the frozen velocity and eddy-viscosity fields for CO, NO$_x$ and PM. Since the coupling is strictly one-way, the pollutant fields exert no influence on the flow solution, and all three species were transported on the same converged flow field.

\subsection{Computational domain}
\label{sec:domain}
\label{sec:geom}

A major challenge in urban CFD is the preparation of the computational geometry. Generating a watertight three-dimensional representation of buildings, terrain and surface features suitable for mesh generation is often one of the most time-consuming stages of the workflow, particularly for district-scale studies. In the present work, the urban geometry of Puente de Vallecas was reconstructed using the open-source software City4CFD \citep{city4cfd}, which provides an automated workflow for generating a CFD ready city models from geospatial datasets.

\begin{figure*}[ht]
  \centering
  \includegraphics[width=1\textwidth]{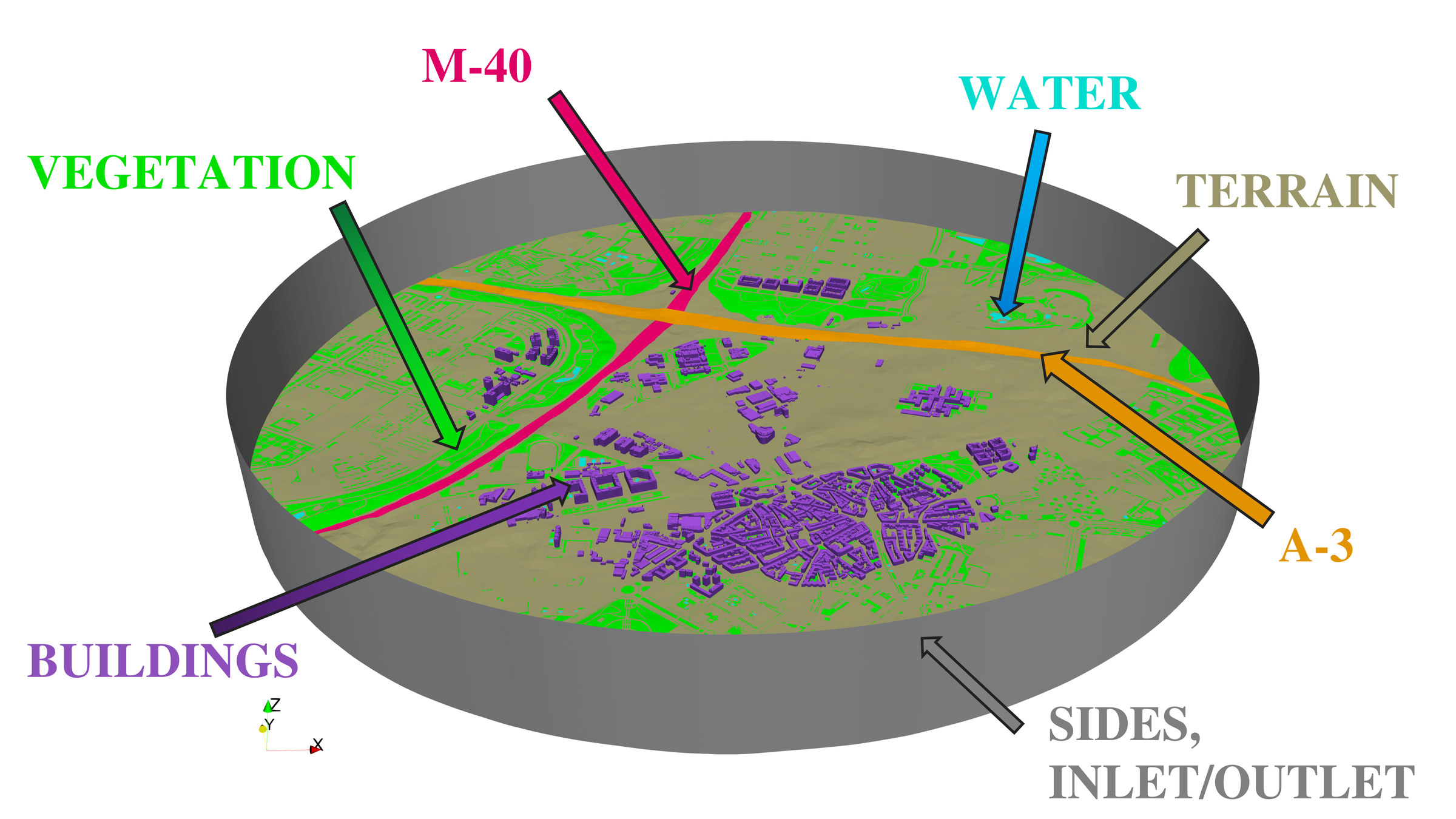}
  \caption{Surface patches of the computational domain: buildings,
  terrain, vegetation and water are distinct layers of the reconstructed
  geometry, each receiving its own boundary treatment and roughness
  length, while the lateral surface serves as inlet/outlet. M-40 and A-3 roads are modelled as volume sources of traffic emissions.}
  \label{boundaries2}
\end{figure*}

Building footprints and LiDAR point clouds were obtained from the Madrid Geoportal website \citep{GeoportalMadrid}. Buildings were reconstructed at Level of Detail (LoD) 2.2, providing sufficient geometric detail to resolve the main urban morphology while maintaining an acceptable computational cost for the twenty-four CFD simulations performed in this study. The same workflow was used to reconstruct the terrain, vegetation and water bodies as separate surface patches (figure \ref{boundaries2}), allowing each surface type to be assigned its own roughness characteristics and boundary conditions. Terrain elevations were extracted directly from the LiDAR data, ensuring that the computational domain follows the natural topography of the district rather than assuming a flat ground surface. The resulting geometry is fully watertight and provides a consistent basis for mesh generation.

\begin{figure*}[ht]
  \centering
  \includegraphics[width=1\textwidth]{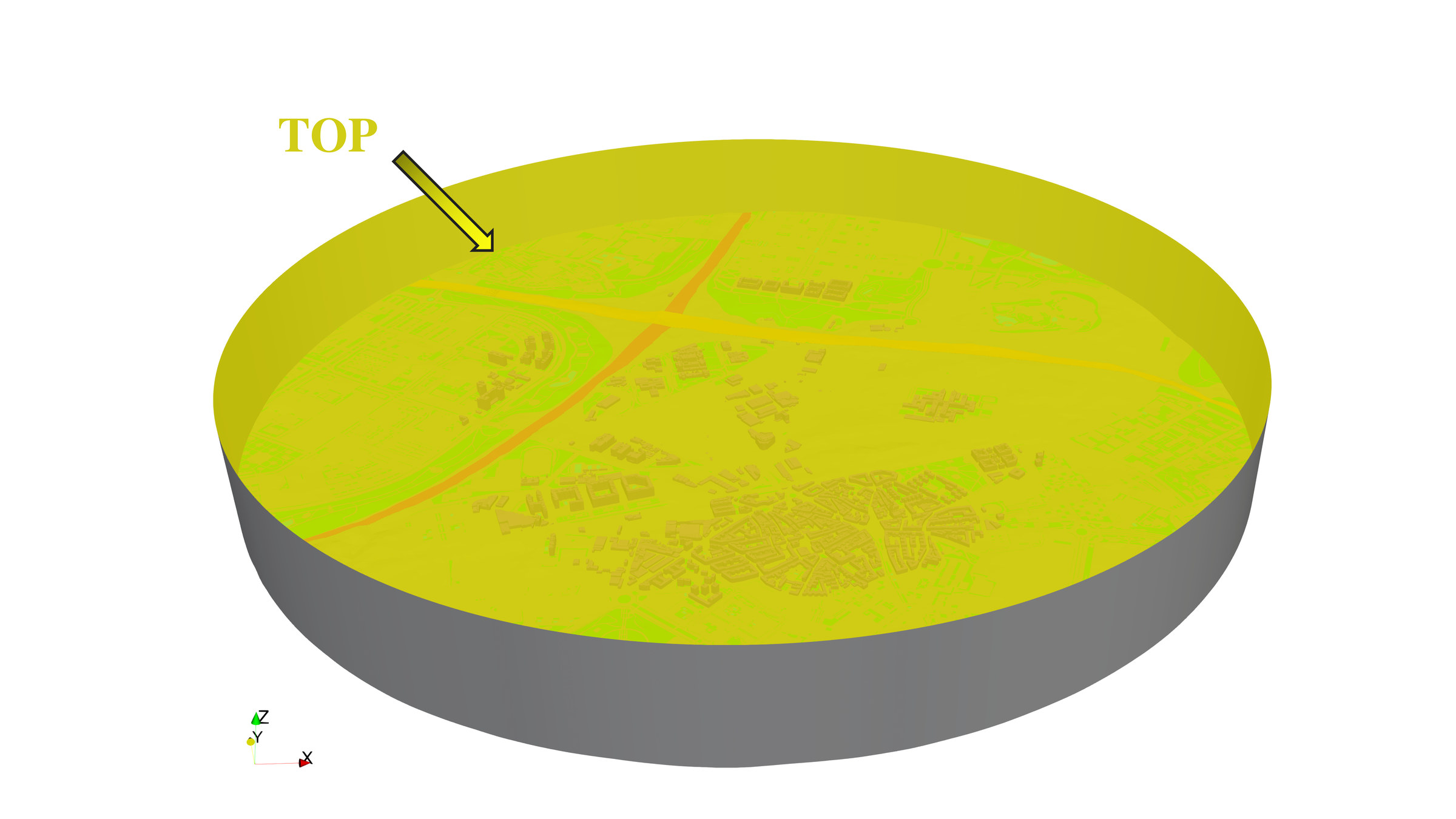}
  \caption{Cylindrical computational domain enclosing the reconstructed
  urban geometry of the district. The top boundary is highlighted; the
  lateral surface acts as inlet or outlet depending on the hourly wind
  direction (section \ref{sec:bcs}).}
  \label{boundaries1}
\end{figure*}

The computational domain was designed following the best-practice for urban CFD \citep{Blocken2015,Franke2011}. A cylindrical domain was adopted to enclose the region of interest (ROI), with sufficient length between the urban area and the outer boundaries to minimise their influence on the simulated flow (figure \ref{boundaries1}). Following these guidelines, the horizontal extent of the domain was approximately fifteen times the maximum building height, while the vertical extent was six times the maximum building height. This resulted in a cylindrical domain approximately $3,410$ m in diameter and between $317$ m and $358$ m high, the variation reflecting the local terrain elevation.

The mesh was refined around the region of interest to accurately resolve the urban morphology and progressively coarsened towards the outer boundaries, as described in section \ref{sec:bcs}. The cylindrical configuration provides the same distance between the urban area and the lateral boundary for every wind direction, allowing all twenty-four hourly simulations to be performed on a single computational mesh. Consequently, only the inlet boundary conditions were modified between simulations, while the mesh remained unchanged throughout the CFD campaign.

\subsection{Boundary conditions}
\label{sec:bcs}

At the lateral boundary, the velocity, turbulent kinetic energy and dissipation rate were prescribed according to the logarithmic atmospheric boundary layer (ABL) profiles defined in equation \eqref{eq:abl_profiles} and oriented according to the hourly wind direction. Velocity was imposed using the \texttt{atmBoundaryLayerInletVelocity} boundary condition, turbulent kinetic energy with \texttt{atmBoundaryLayerInletK}, and the dissipation rate with an \texttt{inletOutlet} condition. All three are mixed conditions of the \texttt{inletOutlet} type, in which the prescribed ABL profile is applied as a Dirichlet condition on the faces where the flow enters the domain, whereas a zero-gradient condition is recovered on the faces where the flow leaves it. The inflow/outflow state is evaluated face by face from the sign of the local mass flux and is updated at every iteration, so that no portion of the boundary has to be designated as an inlet or an outlet beforehand. The turbulent viscosity was computed directly from $k$ and $\varepsilon$ using the \texttt{calculated} boundary condition. Pressure was treated with the \texttt{freestreamPressure} condition, which applies the complementary treatment: a zero-gradient condition where the flow enters the domain and the prescribed freestream value where it leaves. The lateral cylindrical boundary therefore acts simultaneously as an inlet and an outlet, which enables the same computational mesh to be used for all wind directions without redefining the boundary patches. At the top boundary, a \texttt{symmetry} condition was applied.

At solid surfaces (buildings, terrain, vegetation and water), a no-slip condition was applied to the velocity, while pressure was assigned a zero-gradient condition. Turbulent kinetic energy was treated with the \texttt{kqRWallFunction}. For buildings, the standard \texttt{nutkWallFunction} and \texttt{epsilonWallFunction} were used for the turbulent viscosity and dissipation rate, respectively. Terrain, vegetation and water surfaces employed the rough-wall functions proposed by Parente et al. \citep{boundariesUrban2}, namely \texttt{nutkAtmRoughWallFunction} and \texttt{epsilonz0WallFunction}, which account for the aerodynamic roughness length $z_0$ and ensure consistency between the wall treatment and the prescribed logarithmic ABL profile. Combined with the modified turbulence-model constant $\sigma_\varepsilon = 1.11$, this boundary-condition framework preserves a horizontally homogeneous neutral atmospheric boundary layer throughout the computational domain.

\subsection{Numerical grid}
\label{sec:grid}

The computational mesh is generated with the \texttt{snappyHexMesh}
utility of OpenFOAM, following the same workflow for every hourly
simulation since the geometry and the wind direction only change the
boundary conditions, not the mesh itself. Starting from a background mesh
that spans the cylindrical domain of section \ref{sec:domain}, the utility
proceeds in the usual two stages: castellation, in which the background
cells intersecting the buildings, the terrain, the vegetation and the
water surfaces are iteratively split according to a hierarchy of
refinement regions, so that the local resolution increases close to these
surfaces and coarsens gradually towards the outer; and snapping,
in which the resulting cell faces are morphed onto the reconstructed
geometry described in section \ref{sec:geom} to conform to the actual
building and terrain shapes rather than to their staircase approximation.

For \texttt{snappyHexMesh} to reproduce the urban geometry correctly, the
underlying background mesh is first refined inside two nested boxes
enclosing the region of interest, whose margins are defined as multiples
of the maximum building height. The outer box is assigned a level 1
refinement and the inner one a level 2 refinement; in this notation,
level 1 means that the background cell size is halved, whereas level 2
means that it is divided by a factor of four. These volumetric regions
are complemented by a distance-based refinement designed to resolve the
surfaces themselves. Around the buildings, every cell lying within the
first $4$ m normal to a fa\c{c}ade is refined to level 5, that is, the
background cell size is reduced by a factor $2^5 = 32$; the cells in the
following $8$ m are refined to level 4 (a reduction by a factor $2^4$),
and those in the next $13$ m to level 3. The same strategy is applied to
the terrain, the vegetation and the water surfaces, for which the first
$2$ m normal to the surface are refined to level 5, the following $10$ m
to level 4 and the next $13$ m to level 3. All four surface types
additionally carry a level 5 surface refinement, the feature edges of the
buildings being resolved at the same level, and four cells are imposed
between two successive refinement levels so that the transitions remain
smooth.

No prismatic boundary layer is added at the walls, consistent with the
use of wall functions rather than a wall-resolved treatment of the
near-wall turbulence. The resulting hexahedra-dominant mesh contains
approximately 100 million cells, with the irregular cell
distribution that arises from meshing a complex urban geometry. This cell
count follows from the compromise adopted for the geometry: the Level of
Detail 2.2 reconstruction retains the building morphology that governs
the street-level flow while keeping a campaign of twenty-four
large-scale simulations affordable, in line with established best
practice for CFD simulations of the urban environment
\citep{Blocken2015,Franke2011}. The sensitivity of the solution to the
spatial discretisation is assessed on the validation case of section
\ref{sec:gci}.

\subsection{Grid convergence study}
\label{sec:gci}

To carry out the grid convergence test, three grids were generated using the
same meshing strategy and refinement hierarchy, with only the background cell
size scaled between them. Table \ref{tab:grids} details the three meshes
considered, where the representative grid size is computed as

\begin{equation}
  h = \left(\frac{V}{N}\right)^{1/3},
  \label{eq:hrep}
\end{equation}

where $V = 3.3686\times10^{9}\,\mathrm{m^{3}}$ is the domain volume, identical
on all three grids, and $N$ is the total number of cells. The resulting
refinement ratios, $r_{21} = 1.341$ and $r_{32} = 1.343$, both exceed the value
of $1.3$ recommended by Celik et al. \cite{celik2008} and are nearly equal.

\begin{table}[htbp]
  \centering
  \caption{Description of the three grids used to understand the sensitivity of
  the mesh to the predicted results.}
  \label{tab:grids}
  \begin{tabular}{lcc}
    \toprule
    Mesh name & Number of cells & Representative grid size \\
              & ($\times10^{6}$) & $h$ (m) \\
    \midrule
    Coarse  & 40.17  & 4.377 \\
    Nominal & 97.36  & 3.259 \\
    Fine    & 234.59 & 2.431 \\
    \bottomrule
  \end{tabular}
\end{table}

\begin{figure}[!ht]
  \centering
  \includegraphics[width=\textwidth]{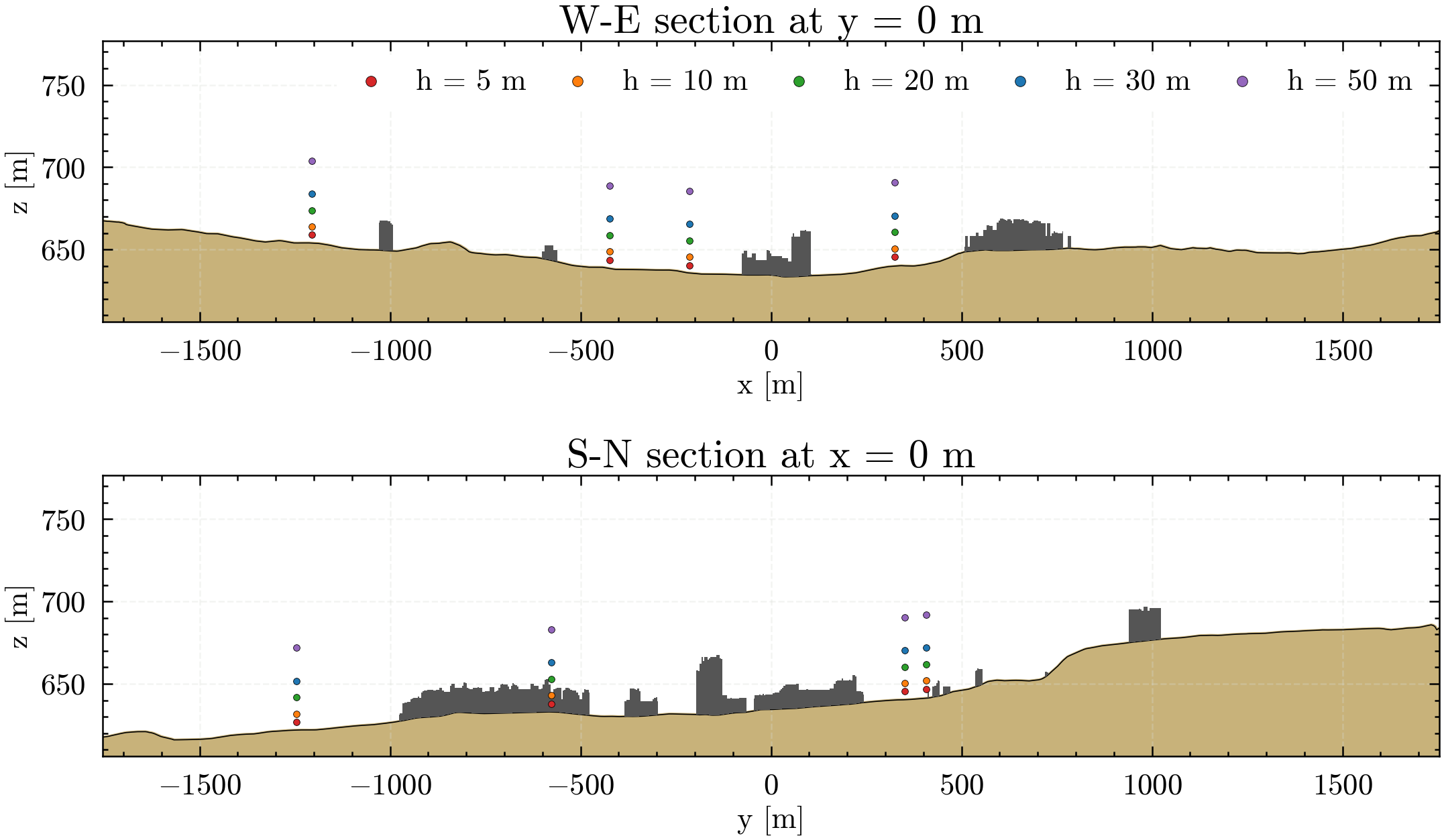}
  \caption{West--east ($y=0$ m, top) and south--north ($x=0$ m, bottom)
  vertical sections through the region of interest, showing the terrain profile
  (brown) and the building silhouettes (dark grey) together with the probe
  columns lying close to each cutting plane. The markers are coloured by the
  height $h$ above the local ground surface; because the sampling is
  terrain-following, the five levels of a column follow the topography rather
  than lying on horizontal planes.}
  \label{fig:probes_sections}
\end{figure}

\begin{figure}[!ht]
  \centering
  \includegraphics[width=0.72\textwidth]{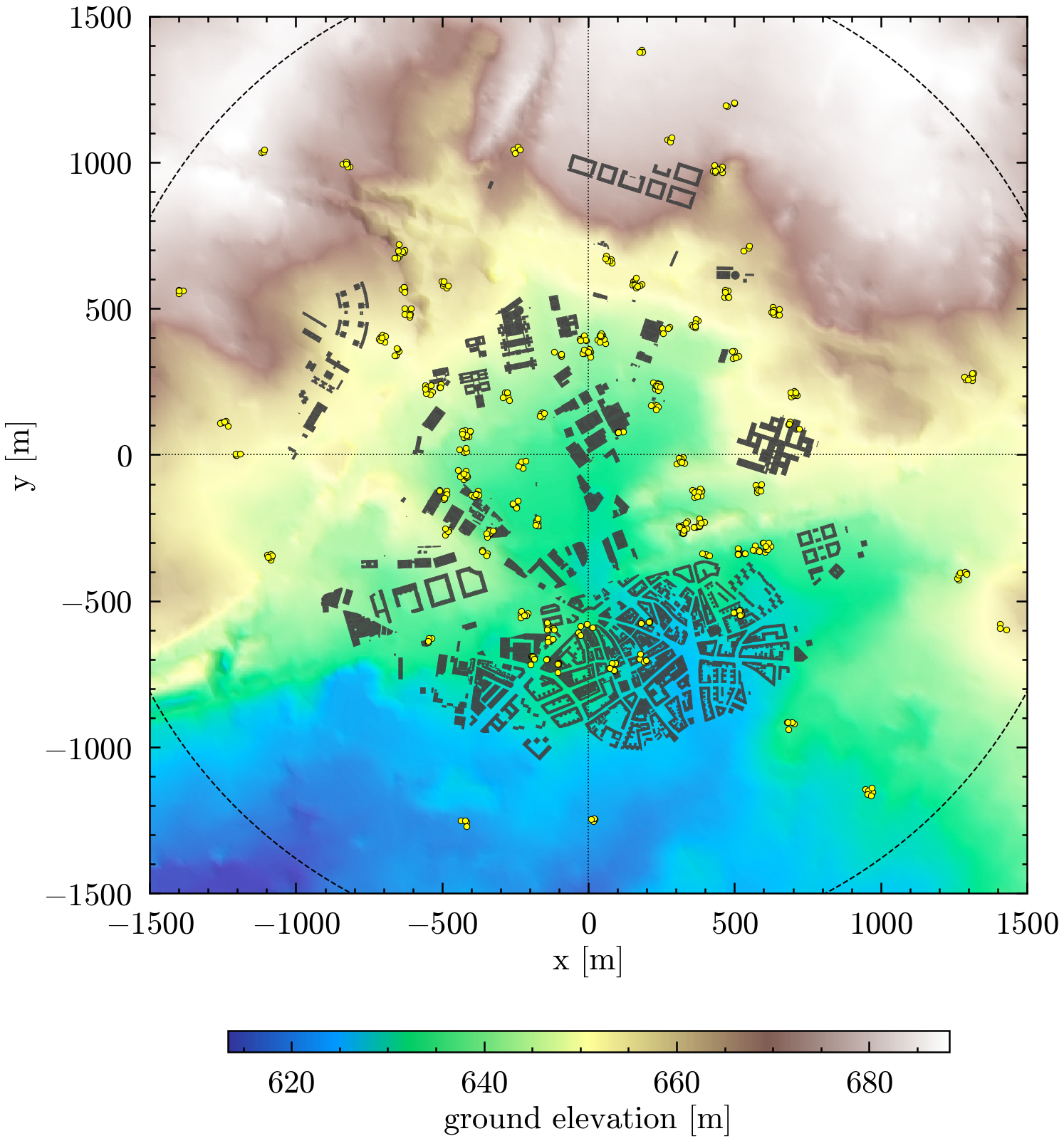}
  \caption{Horizontal distribution of the $500$ probe columns used in the grid
  convergence study (yellow markers), representing the ground elevation of
  the reconstructed terrain and the building footprints (dark grey).}
  \label{fig:probes_plan}
\end{figure}

As the flow field around the urban area is relatively complex, we sample
$2500$ probes distributed through the region of interest at five elevations
($5$, $10$, $20$, $30$ and $50\,\mathrm{m}$) above ground level ($z = z_{\mathrm{terrain}}(x,y) + h$), as shown in figure \ref{fig:probes_plan}. They were placed at locations chosen to represent the range of flow conditions the simulation is expected to resolve. Figure \ref{fig:probes_sections} shows these locations, including narrow streets and the immediate vicinity of façades, courtyards and passages between buildings, open squares and the edges of built blocks, and the undeveloped outskirts of the domain.
The median grid convergence index (GCI) parameter \citep{celik2008} is used here to estimate the
suitability and grid independence for this case. Probes exhibiting oscillatory
convergence were discarded, which affected less than $2\%$ of the sample for all
variables.

Table \ref{tab:gci} compares the statistical median values of the grid
convergence parameters used in this study. The GCI remains below $3\%$ for
the horizontal velocity components and for both turbulence quantities, and is
larger only for $\overline{u}_{3}$ and $\overline{p}$, which take near-zero
values over most of the domain and therefore inflate the relative error metrics.
As a result, the nominal mesh will be used for all the results discussed in the
following section as it is sufficiently accurate and computationally efficient
based on the metrics presented in table \ref{tab:gci}.

\begin{table}[htbp]
  \centering
  \caption{Grid convergence indicators for the three meshes used to test the
  sensitivity of the grid on the results predicted. Since the turbulent eddy
  viscosity ($\nu_{t}$) is a derived parameter, it has not been included in the
  table above.}
  \label{tab:gci}
  \begin{tabular}{lcccccc}
    \toprule
    Convergence parameter & $\overline{u}_{1}$ & $\overline{u}_{2}$ &
    $\overline{u}_{3}$ & $\overline{p}$ & $k$ & $\epsilon$ \\
    \midrule
    Apparent order            & 3.31 & 2.93 & 2.76 & 2.03 & 3.40 & 3.32 \\
    Relative error (\%)       & 2.17 & 0.79 & 3.83 & 4.16 & 1.38 & 2.69 \\
    Extrapolation error (\%)  & 1.55 & 0.64 & 3.51 & 6.77 & 0.93 & 1.78 \\
    GCI (\%)                  & 1.94 & 0.81 & 4.37 & 8.25 & 1.15 & 2.23 \\
    \bottomrule
  \end{tabular}
\end{table}

\subsection{ABL conditions}
\label{sec:abl}

To reproduce realistic atmospheric inflow conditions, the inlet boundary conditions were prescribed using the neutral Atmospheric Boundary Layer (ABL) formulation proposed by Parente et al. \citep{boundariesUrban2}. The friction velocity, $u_*$, was computed from the hourly reference wind speed, $U_{\mathrm{ref}}$, measured at the reference height $z_{\mathrm{ref}}=5.5$ m,
\begin{equation}
    u_* = \frac{\kappa \, U_{\text{ref}}}{\ln{\left( \frac{z_{\text{ref}} + z_0}{z_0} \right)}},
    \label{eq:ustar}
\end{equation}
where $\kappa=0.41$ is the von Karman constant and $z_0$ is the aerodynamic roughness length of the surface. The resulting inlet profiles for the mean velocity, turbulent kinetic energy and dissipation rate are:
\begin{equation}
    U(z) = \frac{u_*}{\kappa}\ln\!\frac{z + z_0}{z_0}, \qquad
    k = \frac{u_*^2}{\sqrt{C_\mu}}, \qquad
    \varepsilon(z) = \frac{u_*^3}{\kappa(z + z_0)},
    \label{eq:abl_profiles}
\end{equation}
where $C_\mu=0.09$ is the turbulence-model constant. In equations \eqref{eq:ustar} and \eqref{eq:abl_profiles}, $z$ denotes the height above the local ground surface, $z = z_{\mathrm{abs}} - z_{\mathrm{ground}}$, and not the absolute vertical coordinate of the computational domain. Since the terrain elevation varies by approximately $41$ m across the domain, the reference level $z_{\mathrm{ground}}$ was set independently for each of the twenty-four simulations to the terrain elevation of the upwind sector of the cylindrical boundary, that is, of the region through which the flow enters the domain for the corresponding hourly wind direction. The incoming logarithmic profile is thereby anchored to the ground level actually encountered by the approaching flow, whereas the remaining, downwind portion of the boundary operates under the zero-gradient condition described in section \ref{sec:bcs} and is therefore unaffected by this choice. The terrain-following ABL inlet condition used to impose these profiles, which provides valid inflow conditions in the presence of terrain variations along the boundary patch \citep{terrainmatters}. The mean velocity and the dissipation rate vary with height, whereas the turbulent kinetic energy depends only on the friction velocity and is uniform with $z$, consistent with the constant-shear-stress assumption of the surface layer on which the neutral ABL solution is based. The velocity profile was oriented according to the measured hourly wind direction, $\theta$, such that:
\begin{equation}
    \mathbf{U}_{\text{inlet}}(z) = U(z)
    \begin{pmatrix}
        \cos\theta \\
        \sin\theta \\
        0
    \end{pmatrix},
    \label{eq:inlet_velocity}
\end{equation}

where $\theta$ is the wind direction angle, measured anti-clockwise from the west and indicating the direction from which the wind originates. This formulation ensures consistency between the prescribed velocity profile, the turbulence quantities and the surface roughness, allowing the neutral atmospheric boundary layer to remain horizontally homogeneous throughout the computational domain.

\subsection{Local ground roughness}
\label{sec:roughness}

The influence of unresolved surface features on the atmospheric boundary layer is represented through the aerodynamic roughness length, $z_0$. A value of $z_0 = 0.25$ m was assigned to the urban terrain, representative of the dense built environment of the study area, while vegetation and water surfaces were prescribed with roughness lengths of $z_{0,\mathrm{vegetation}} = 0.10$ m and $z_{0,\mathrm{water}} = 0.002$ m, respectively.

As shown in figure \ref{boundaries2}, the semantic surfaces of the reconstructed geometry, namely terrain, vegetation and water, are not modelled explicitly but are assigned the appropriate aerodynamic roughness length $z_0$ based on the updated Davenport classification \citep{Davenport1960,Wieringa1992}, which relates each surface type to a representative value and is commonly used to prescribe ground roughness in urban CFD studies \citep{Shirzadi2020}. The terrain value, $z_0 = 0.25$ m, corresponds to the \emph{rough} class, characterised by scattered obstacles such as trees or hedgerows. Since the buildings are resolved explicitly in the geometry, this value does not represent the drag of the built environment as a whole, but only that of the unresolved ground-level obstacles of the district, such as street furniture, walls, parked vehicles and isolated trees. The vegetation value, $z_{0,\mathrm{vegetation}} = 0.10$ m, corresponds to the \emph{roughly open} class, which describes low vegetation with occasional obstacles such as single bushes, while $z_{0,\mathrm{water}} = 0.002$ m lies between the \emph{sea} and \emph{smooth} classes, consistent with the small inland water surfaces contained in the domain. Although several studies have investigated the effect of representing vegetation explicitly \citep{Fu2024,Hui2024}, it is modelled here implicitly through its roughness length, in order to keep the computational cost compatible with the twenty-four simulations performed.

The same roughness lengths were used both to define the inlet atmospheric boundary layer profiles (equation \ref{eq:abl_profiles}) and in the rough-wall functions described in section \ref{sec:bcs}. Maintaining this consistency between the inflow conditions and the wall treatment is essential to preserve a horizontally homogeneous neutral atmospheric boundary layer throughout the computational domain \citep{hargreaves2007use,boundariesUrban2}.

\subsection{Model validation}
\label{sec:validation}

The numerical framework described in the previous sections was validated against the CEDVAL A1-1 wind-tunnel experiment \citep{cedval}, which provides Laser Doppler Anemometry (LDA) measurements of the flow around an isolated rectangular building ($0.1 \times 0.15 \times 0.125$ m, scale 1:200) under neutral atmospheric boundary layer conditions. The validation employed the same numerical methodology used for the urban simulations, including the solver, turbulence model, inlet ABL formulation and rough-wall treatment. Only the computational geometry, mesh and inflow parameters were adapted to reproduce the experimental configuration.

The inflow boundary layer was prescribed with a friction velocity of $u_* = 0.374$ m,s$^{-1}$ and a roughness length of $z_0 = 7.5 \times 10^{-4}$ m, matching the wind-tunnel conditions. The computational domain measures $2.6 \times 1.4 \times 0.75$ m ($20.8H \times 11.2H \times 6H$), with the building located $5H$ downstream of the inlet and $15H$ upstream of the outlet. The computational mesh, generated with \texttt{snappyHexMesh}, contained approximately $3\times10^6$ cells.

The same benchmark was previously simulated by Parente et al. \citep{boundariesUrban2}. Although that study employed a different computational domain and mesh by exploiting the symmetry of the experimental configuration, it provides a useful numerical reference for comparison. Since the original numerical data are not publicly available, the corresponding profiles were reconstructed by digitising the published figures. Following the experimental convention, velocities were normalised by the reference velocity $U_{\mathrm{ref}} = 5.82$ m/s and lengths by the building height $H = 0.125$ m.

\begin{figure*}[!ht]
  \centering
  \includegraphics[width=1\textwidth]{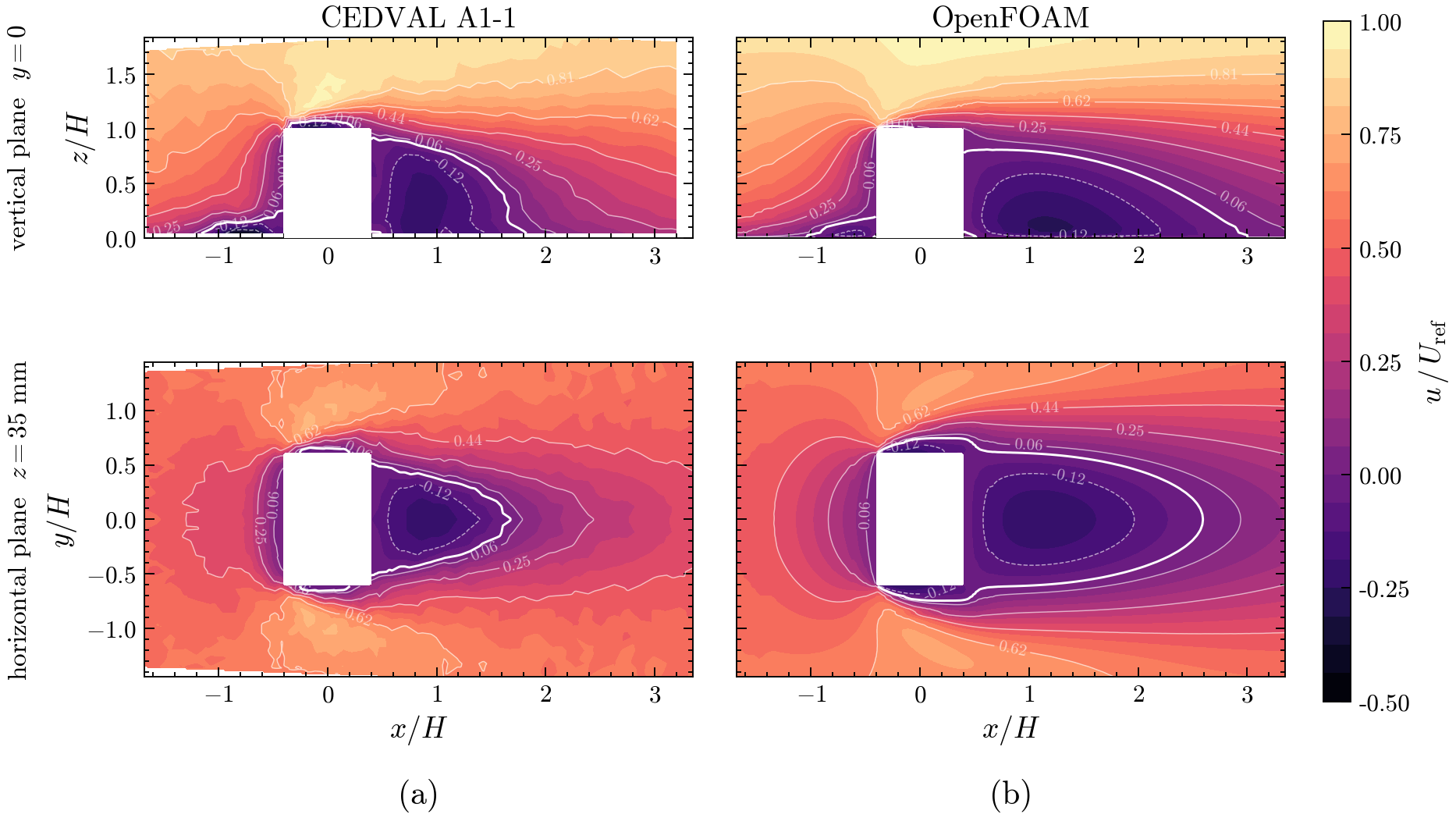}
  \caption{Validation against the CEDVAL A1-1 experiment: normalised
  streamwise velocity $u/U_{\text{ref}}$ on the vertical centre plane
  $y = 0$ (top) and on the horizontal plane $z = 35$ mm (bottom).
  (a) Experiment \citep{cedval}; (b) present simulation. The thick white
  line marks the $u = 0$ isoline.}
  \label{fig:val_fields_u}
\end{figure*}

\begin{figure*}[!ht]
  \centering
  \includegraphics[width=1\textwidth]{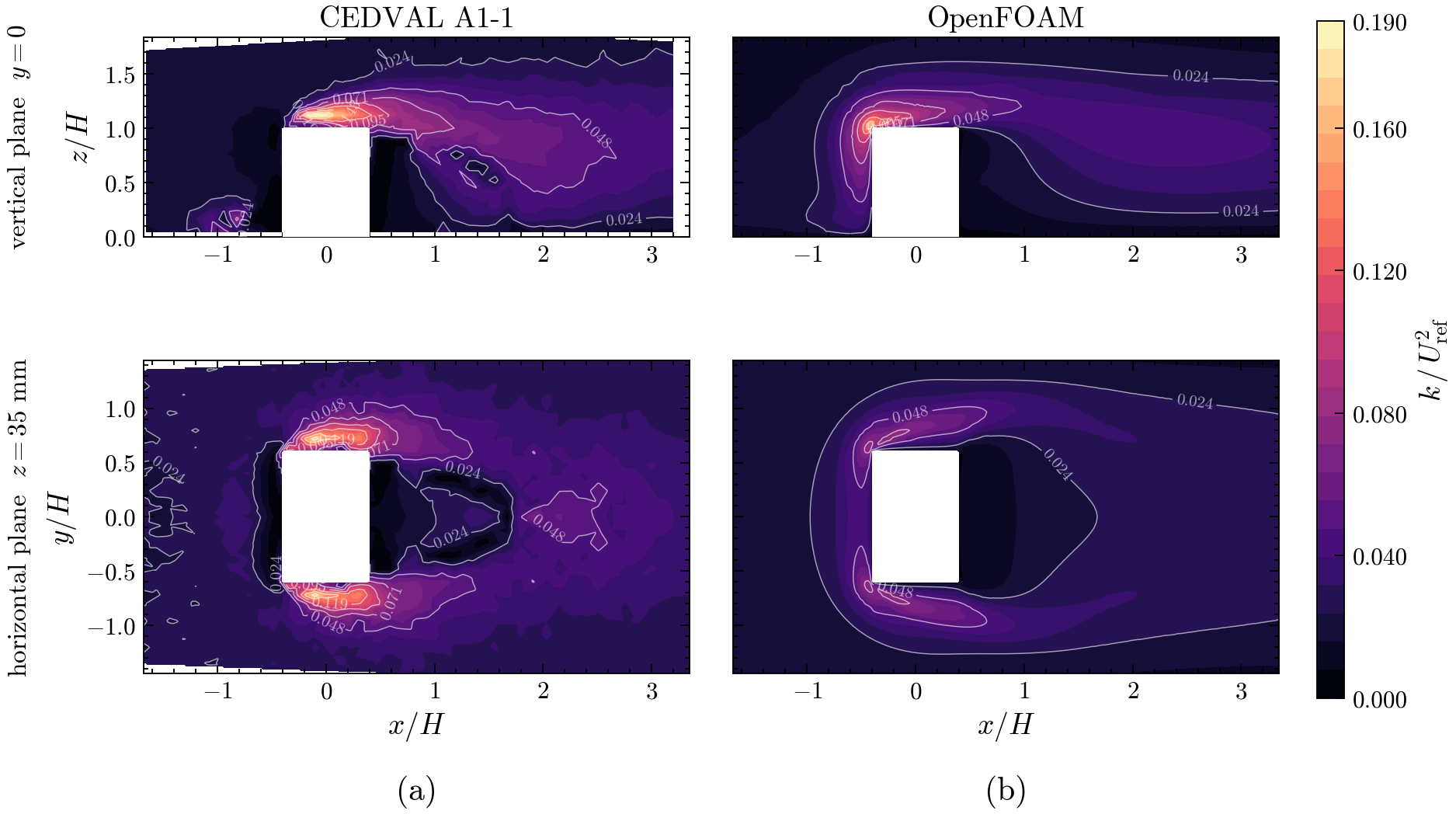}
  \caption{Validation against the CEDVAL A1-1 experiment: normalised
  turbulent kinetic energy $k/U_{\text{ref}}^2$ on the vertical centre
  plane $y = 0$ (top) and on the horizontal plane $z = 35$ mm (bottom).
  (a) Experiment \citep{cedval}; (b) present simulation.}
  \label{fig:val_fields_k}
\end{figure*}

\begin{figure*}[!ht]
  \centering
  \includegraphics[width=1\textwidth]{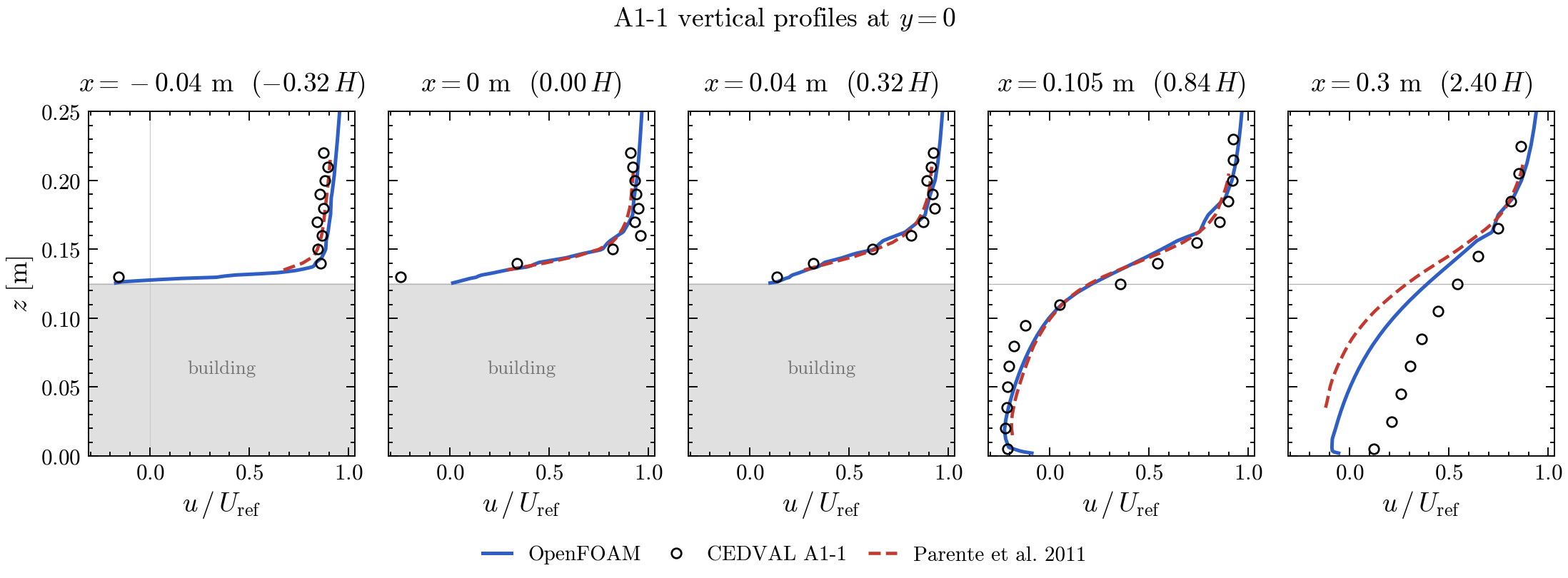}
  \caption{Vertical profiles of $u/U_{\text{ref}}$ at five streamwise
  stations of the CEDVAL A1-1 case ($y = 0$): present simulation,
  experimental data \citep{cedval} and numerical results of Parente et
  al. \citep{boundariesUrban2}, digitised from the original figures of that
  reference. The shaded region marks the building.}
  \label{fig:val_prof_u}
\end{figure*}

\begin{figure*}[!ht]
  \centering
  \includegraphics[width=1\textwidth]{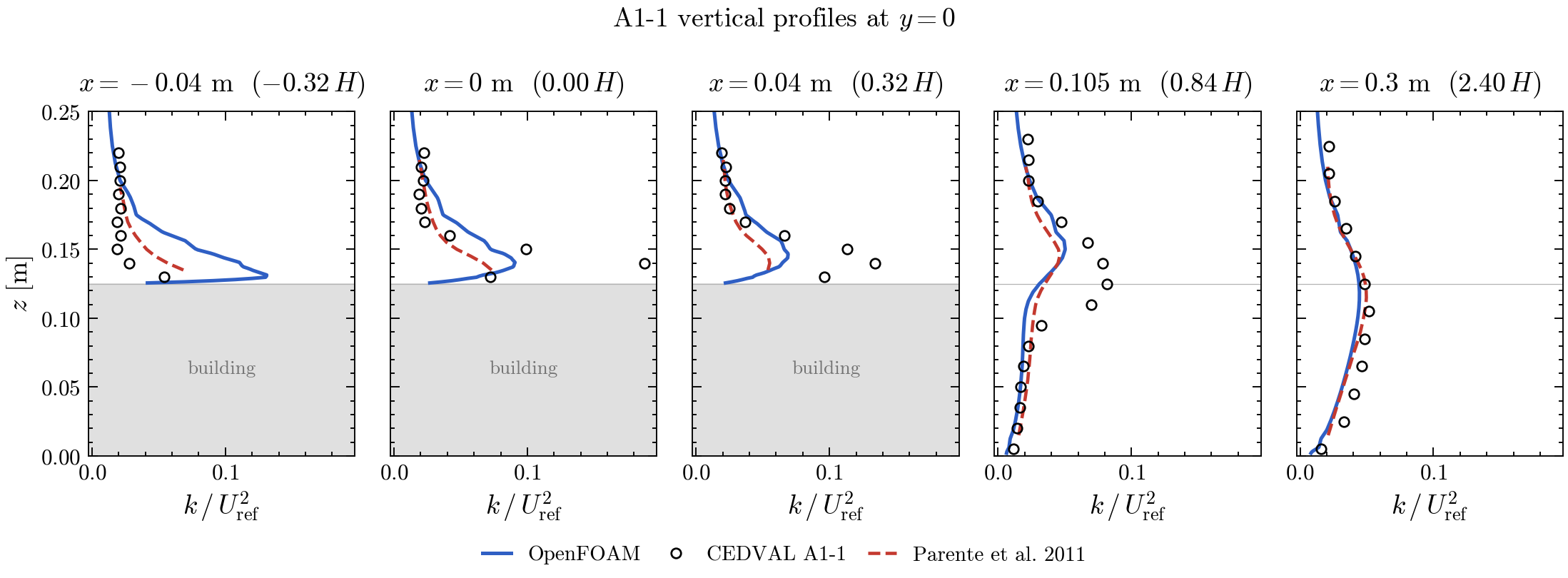}
  \caption{Vertical profiles of $k/U_{\text{ref}}^2$ at five streamwise
  stations of the CEDVAL A1-1 case ($y = 0$): present simulation,
  experimental data \citep{cedval} and numerical results of Parente et
  al. \citep{boundariesUrban2}, digitised from the original figures of that
  reference. The shaded region marks the building.}
  \label{fig:val_prof_k}
\end{figure*}

Figures \ref{fig:val_fields_u} and \ref{fig:val_fields_k} compare the measured and computed fields of $u/U_{\mathrm{ref}}$ and $k/U_{\mathrm{ref}}^2$ on the vertical centre plane and the horizontal plane at $z = 35$ mm. The corresponding vertical profiles at five streamwise locations are presented in figures \ref{fig:val_prof_u} and \ref{fig:val_prof_k}, together with the numerical results of Parente et al. \citep{boundariesUrban2}.

For the streamwise velocity, the mean absolute deviation at the profile locations is $\overline{|\Delta(u/U_{\mathrm{ref}})|}=0.065$, compared with 0.079 for the reference simulation. The largest discrepancy occurs in the downstream wake, where the standard $k$--$\varepsilon$ model overpredicts the recirculation length, a well-documented limitation of linear eddy-viscosity models for bluff-body flows. The same delayed wake recovery is observed in the reference simulation of this benchmark, which employs the same turbulence closure \citep{boundariesUrban2}, so that the deviations reported here are consistent with those documented in the literature rather than specific to the present set-up. At the most downstream station of figure \ref{fig:val_prof_u} ($x = 2.40H$), however, the present simulation reproduces the measured profile more closely than the reference numerical reference, the predicted wake recovery being faster and the profile lying nearer to the experimental data over the whole building height, although both simulations still underestimate the velocity in the lower part of the wake.

For turbulent kinetic energy, estimated from the measured velocity fluctuations as $k = 0.75(\sigma_1^2+\sigma_2^2)$, the mean absolute deviation is $\overline{|\Delta(k/U_{\mathrm{ref}}^2)|}=0.018$, compared with 0.015 for the reference simulation. The principal discrepancies are the overprediction of turbulence at the windward roof edge and the underprediction of the shear-layer peak above the roof, both recognised limitations of the standard $k$--$\varepsilon$ model \citep{boundariesUrban2}. Away from these highly localised regions, the agreement with the measurements is good and the wake recovery is well reproduced.

Overall, the numerical model reproduces the principal features of the mean flow and turbulence fields with an accuracy comparable to previous validated RANS studies. Considering the intended application to district-scale pollutant dispersion, where transport is primarily governed by the mean flow and wake development rather than by local turbulence peaks, the adopted numerical framework is considered sufficiently accurate for the simulations presented in this work.

\subsection{Simulation strategy}

The simulation campaign consists of twenty-four independent steady-state CFD simulations, one for each hour of 1 February 2024, the day that recorded the highest daily CO concentration at the nearest station of the Madrid air-quality monitoring network. This day was selected as the representative worst-case scenario for pollutant exposure within the study area. For each simulation, the inlet wind speed, $U_{\mathrm{ref}}$, measured at the reference height $z_{\mathrm{ref}} = 5.5$ m, and the wind direction, $\theta$, were prescribed from observations collected at a meteorological station located approximately 1.9 km from the centre of the computational domain.

\begin{figure}[!ht]
  \centering
  \includegraphics[width=0.8\textwidth]{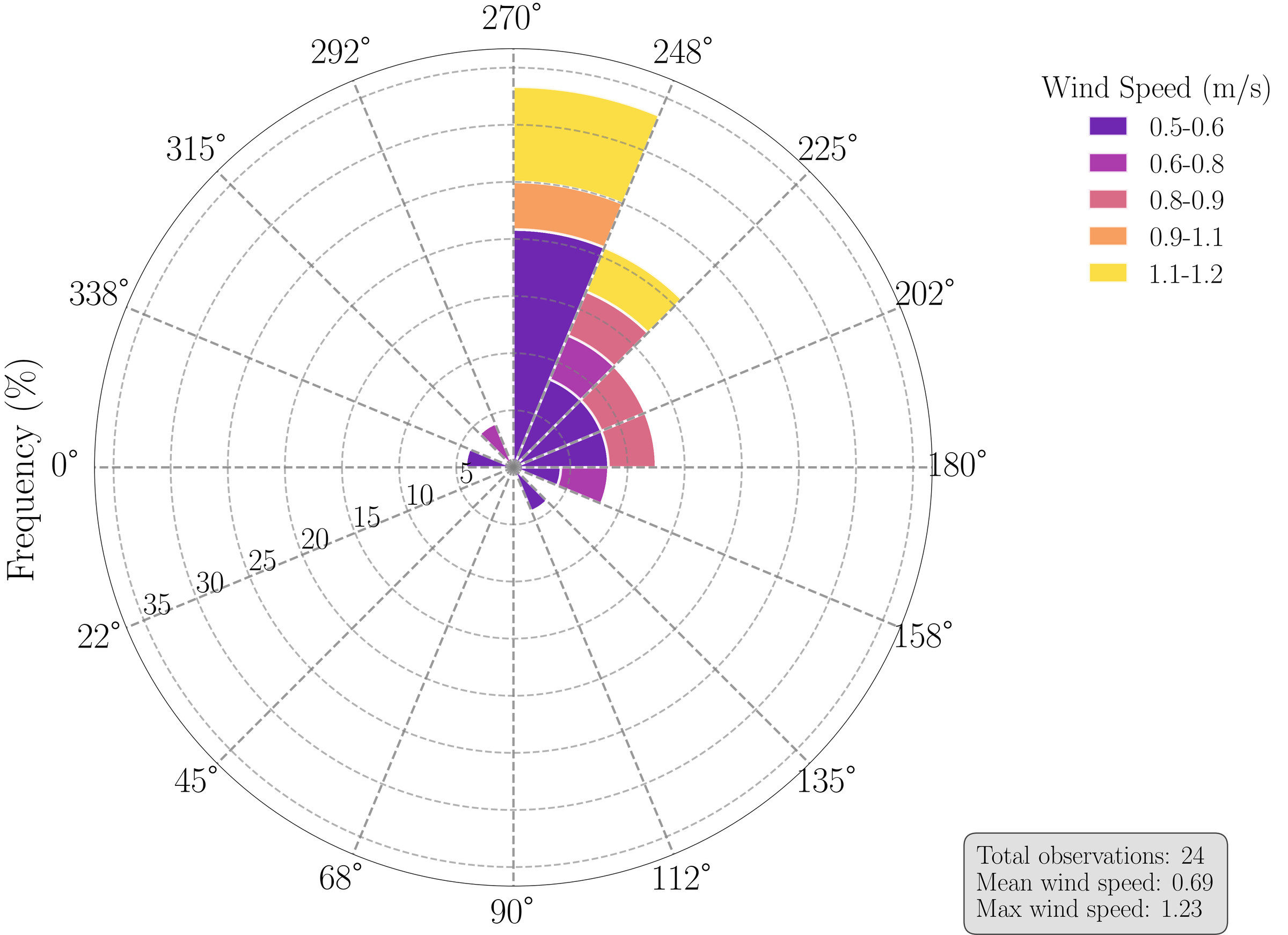}
  \caption{Wind rose of the twenty-four hourly records of table
  \ref{tab:wind}, expressed through the wind direction angle $\theta$ of
  equation \eqref{eq:inlet_velocity}, with $0^\circ$ corresponding to the
  west and angles increasing anti-clockwise. The sectors
  are coloured by wind speed class and the radial axis gives the frequency
  of occurrence of each direction.}
  \label{fig:wind_rose}
\end{figure}

The hourly meteorological conditions are summarised in table \ref{tab:wind}, while figure \ref{fig:wind_rose} presents the corresponding wind rose. The wind direction is dominated by north-to-east sectors, with 21 of the 24 hourly records having $\theta$ between $164^\circ$ and $268^\circ$. The remaining three hours correspond to isolated south-easterly (04:00) and west-to-north-westerly (17:00 and 19:00) winds. Wind speeds remain low throughout the day, ranging from 0.48 to 1.23 m/s, with a daily mean of 0.69 m/s. The strongest winds occur between 12:00 and 15:00, whereas nighttime and late-evening conditions are characterised by speeds below 0.62 m/s. The characteristic Reynolds number remains of the order of $10^6$. These weak winds promote limited ventilation within the urban canopy, favouring pollutant accumulation. Such conditions are far from exceptional in Madrid: applying the NCDC stagnation criteria (daily-mean surface wind speed below 3.2 m/s and upper-air wind speed below 13 m/s) to the records of the Madrid-Barajas airport station, Rasilla \'{A}lvarez et al. \citep{Rasilla2017} found that more than 40\% of days per year are stagnant, mostly as a result of anticyclonic ridges over the Iberian Peninsula. 

Since the wind originates almost exclusively from the north-to-east sector, this imbalance is expected to reappear in the modal decomposition of section \ref{sec:podpca_results}: POD ranks the modes by the energy they capture across the ensemble, so the flow and pollutant patterns that recur under this dominant sector will be concentrated in the leading modes, whereas the isolated south-easterly and westerly hours is expected to contribute to the lower-energy ones.

\begin{table}[!ht]
  \centering
  \caption{Hourly meteorological conditions of the twenty-four steady-state
  simulations: wind direction $\theta$ of equation
  \eqref{eq:inlet_velocity}, measured anti-clockwise from the west and
  indicating the direction from which the wind originates, and wind speed
  $U_{\text{ref}}$ measured at $z_{\text{ref}} = 5.5$ m.}
  \label{tab:wind}
  \begin{tabular}{ccc@{\hskip 2.5em}ccc}
    \toprule
    Hour & $\theta$ [$^\circ$] & $U_{\text{ref}}$ [m/s] &
    Hour & $\theta$ [$^\circ$] & $U_{\text{ref}}$ [m/s] \\
    \midrule
    00:00 & 243 & 0.48 & 12:00 & 255 & 1.12 \\
    01:00 & 164 & 0.48 & 13:00 & 236 & 1.12 \\
    02:00 & 203 & 0.48 & 14:00 & 266 & 1.23 \\
    03:00 & 251 & 0.56 & 15:00 & 268 & 0.98 \\
    04:00 & 132 & 0.52 & 16:00 & 244 & 0.85 \\
    05:00 & 254 & 0.62 & 17:00 & 307 & 0.77 \\
    06:00 & 230 & 0.73 & 18:00 & 268 & 0.48 \\
    07:00 & 199 & 0.58 & 19:00 & 355 & 0.49 \\
    08:00 & 168 & 0.66 & 20:00 & 266 & 0.48 \\
    09:00 & 181 & 0.81 & 21:00 & 198 & 0.54 \\
    10:00 & 235 & 0.62 & 22:00 & 205 & 0.49 \\
    11:00 & 219 & 0.85 & 23:00 & 264 & 0.61 \\
    \bottomrule
  \end{tabular}
\end{table}

All simulations were performed on the Magerit supercomputer at the Centro de Supercomputación y Visualización de Madrid (CeSViMa, Universidad Politécnica de Madrid) \citep{cesvima_magerit}. Each case was run on 80 processor cores using the \texttt{scotch} domain-decomposition method available in OpenFOAM. On average, each simulation required approximately 78 hours to complete 20,000 iterations. Together, these twenty-four simulations constitute the CFD database used for the POD and PCA analyses presented in the section \ref{sec:podpca_results}.

\section{CFD results}
\label{sec:results}
\subsection{Velocity and pressure field analysis}

\begin{figure*}[!ht]
  \centering
  \includegraphics[width=1\textwidth]{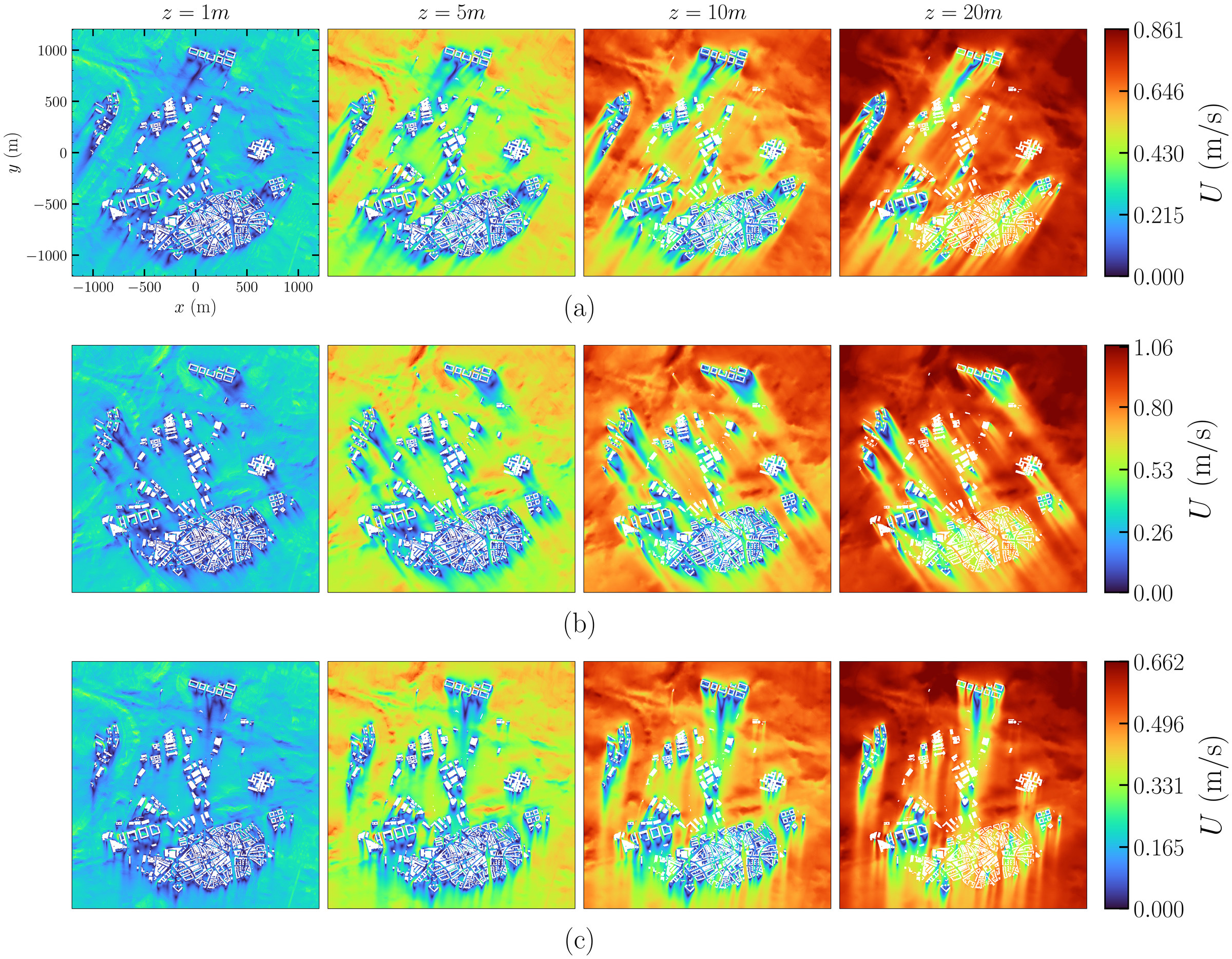}
  \caption{Velocity magnitude $U$ over the Vallecas district at the
  topographic (terrain-following) slices $z = 1$, $5$, $10$ and $20$ m above the ground, for
  three of the twenty-four simulated hours of the 1st of February 2024:
  (a) 10:00, (b) 17:00 and (c) 20:00. Each row shows the four slices of one
  hour, and each hour corresponds to a different wind direction and
  velocity configuration measured at the meteorological station, so the
  comparison illustrates how the flow pattern within the district changes
  with both the height above the ground and the inflow condition.}
  \label{fig:velocity_slices}
\end{figure*}

Figure \ref{fig:velocity_slices} shows the velocity magnitude over the district at four topographic planes (terrain following slices) at representatives wind conditions (10:00, 17:00 and 20:00). The complete sequence of the twenty-four hourly velocity fields is provided in appendix \ref{app:hourly} (figures \ref{fig:U_all_1}--\ref{fig:U_all_3}). As expected, the velocity increases with height: the slices at $z=1$ and $5$ m are characterised by relatively low velocities, whereas those at $z=10$ and especially $20$ m progressively approach the free-stream wind speed prescribed at the inlet. This vertical stratification reflects the logarithmic atmospheric boundary layer profile imposed at the domain boundaries. Under neutral conditions, wind speed increases with height following the logarithmic law of equation \eqref{eq:abl_profiles}. Close to the surface, the combined drag of the terrain and the buildings substantially reduces the flow velocity.

As the approaching boundary layer enters the urban area, the buildings strongly modify the incoming flow. Sharp edges and roof corners promote flow separation, generating recirculation bubbles and turbulent wakes downstream of individual buildings and building clusters. At the same time, streets aligned with the approaching wind accelerate the flow by channelling it through the urban area, whereas streets oriented nearly perpendicular to the wind develop the skimming-flow regime described by Oke \citep{Oke1988}, where a large recirculating vortex occupies most of the street canyon. These features are clearly visible in figure \ref{fig:velocity_slices}, where elongated low-velocity regions appear downstream of the buildings. Their orientation changes with the incident wind direction, with their intensity depending on the incoming wind speed. Although the free-stream velocity varies only between 0.48 and 1.23 m/s throughout the day, these relatively small differences noticeably modify the wake structures and the ventilation of the urban canopy.

These flow structures play a fundamental role in controlling pollutant transport. Air trapped inside a recirculation region is renewed slower than the surrounding flow because exchange with the atmosphere above the rooftops occurs only through turbulent mixing across the shear layer that bounds the vortex \citep{Oke1988}. As a result, pollutants released by road traffic remain inside these regions for longer periods instead of being rapidly advected downstream. The weak winds observed throughout the day further reinforce this mechanism. With an inlet velocity between 0.48 and 1.23 m/s (table \ref{tab:wind}), the ventilation capacity of the urban canopy is already limited before the flow interacts with the buildings. Once inside the street network, the reduced advection and the confined recirculation zones significantly increase the residence time of the pollutants, allowing pollutant concentrations to stagnate even under moderate emission rates. In this situation, in the urban area, poor ventilation rather than high emissions becomes the dominant mechanism controlling air quality.

\begin{figure*}[!ht]
  \centering
  \includegraphics[width=1\textwidth]{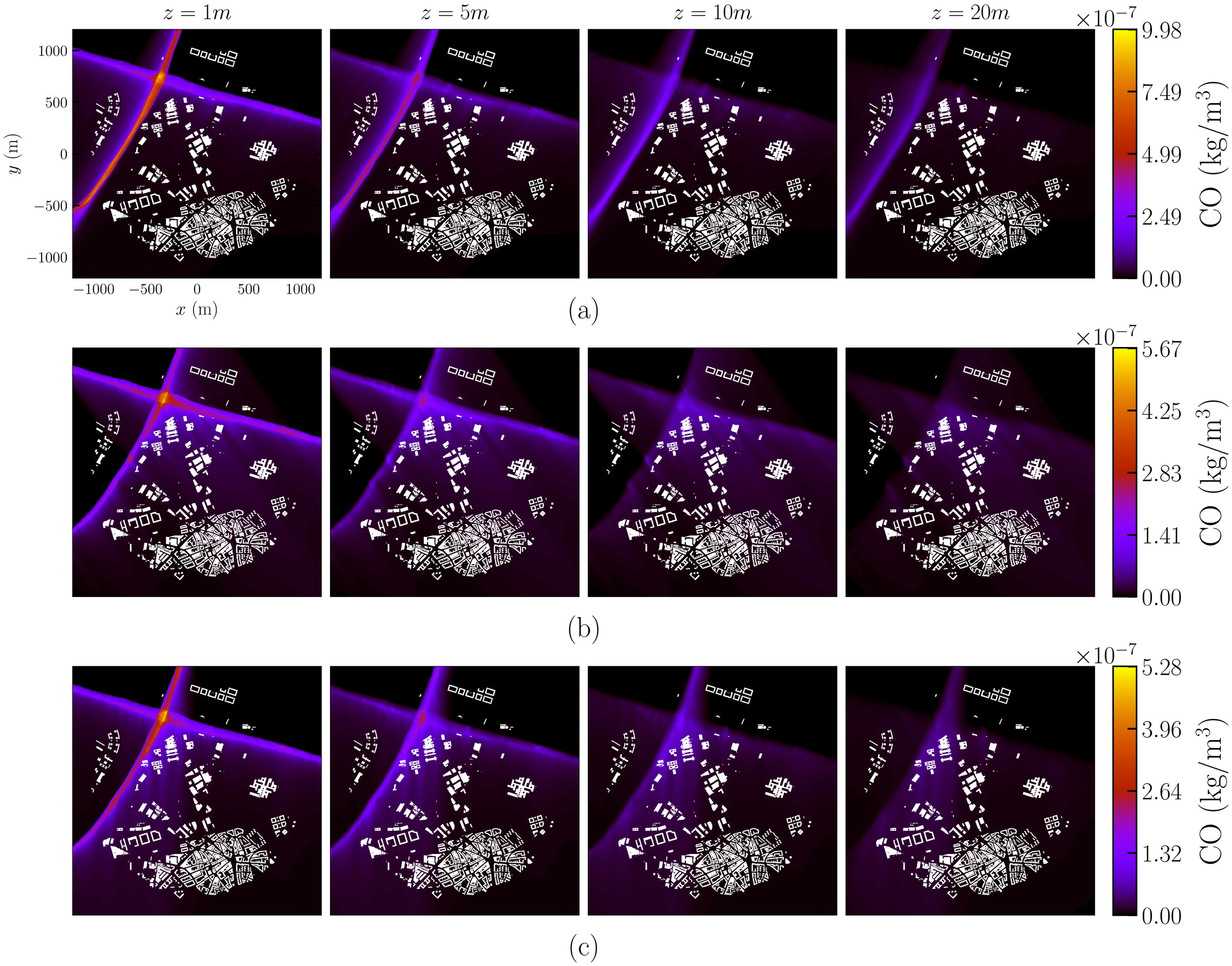}
  \caption{Carbon monoxide (CO) concentration over the Vallecas district at
  the topographic (terrain-following) slices $z = 1$, $5$, $10$ and $20$ m above the ground,
  for three of the twenty-four simulated hours of the 1st of February 2024:
  (a) 10:00, (b) 17:00 and (c) 20:00. Each row shows the four slices of one
  hour, and each hour corresponds to a different wind direction and
  velocity configuration measured at the meteorological station, so the
  comparison illustrates how the pollutant distribution within the district
  changes with both the height above the ground and the inflow condition.}
  \label{fig:CO_slices}
\end{figure*}

\begin{figure*}[!ht]
  \centering
  \includegraphics[width=1\textwidth]{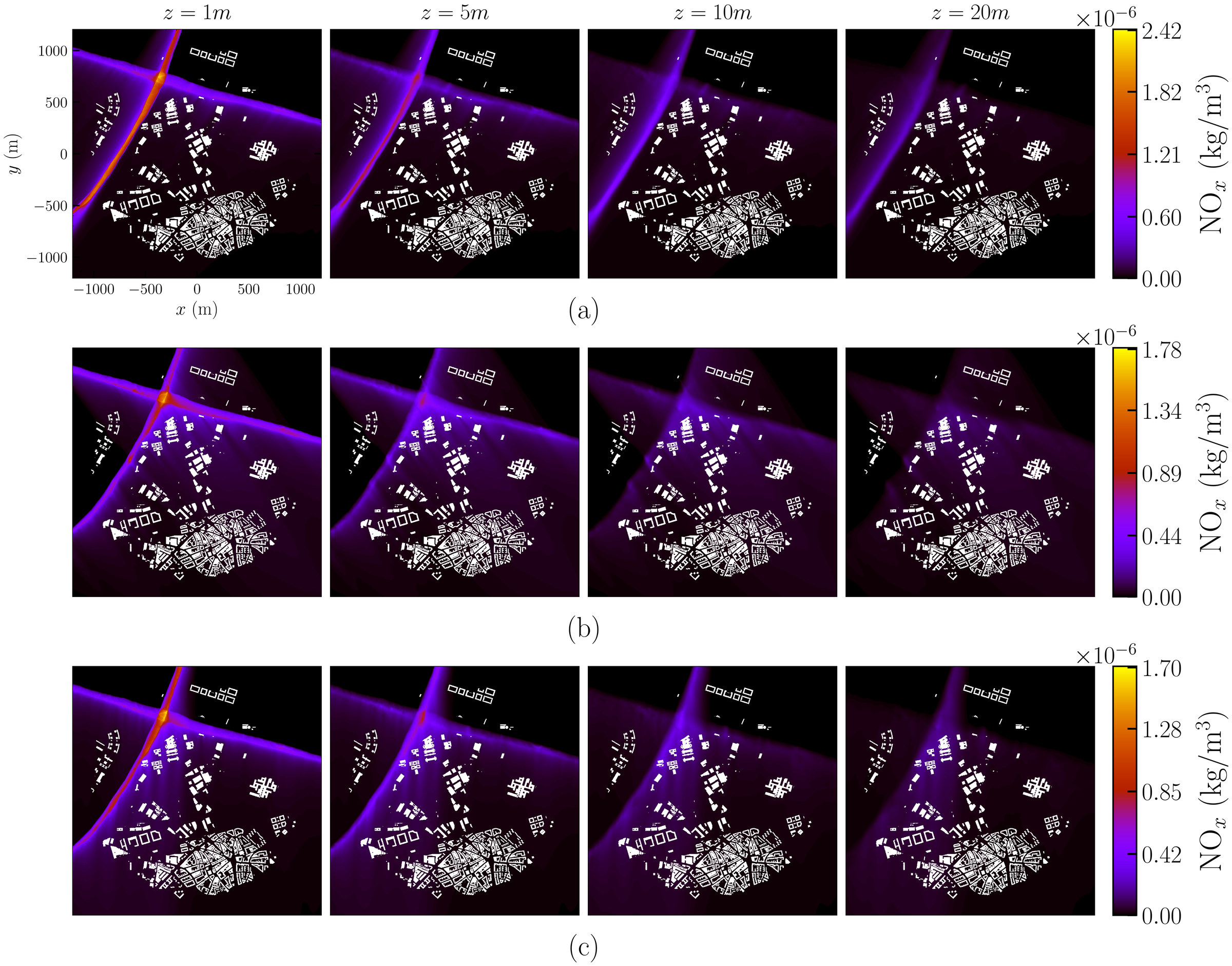}
  \caption{Nitrogen oxides (NO$_x$) concentration over the Vallecas district at
  the topographic (terrain-following) slices $z = 1$, $5$, $10$ and $20$ m above the ground,
  for three of the twenty-four simulated hours of the 1st of February 2024:
  (a) 10:00, (b) 17:00 and (c) 20:00. Each row shows the four slices of one
  hour, and each hour corresponds to a different wind direction and
  velocity configuration measured at the meteorological station, so the
  comparison illustrates how the pollutant distribution within the district
  changes with both the height above the ground and the inflow condition.}
  \label{fig:NOx_slices}
\end{figure*}

Figures \ref{fig:CO_slices} and \ref{fig:NOx_slices} illustrate how the pollutant fields respond to these flow structures. The highest concentrations naturally originate along the A-3 and M-40 corridors, where the emissions are prescribed, but the resulting plumes do not simply follow the road network. They are transported by the local velocity field and redistributed by molecular and turbulent diffusion, the turbulent contribution being dominant for the high Reynolds numbers considered here (equation \eqref{eq:scalar_transport}), producing concentration patterns that closely reflect the underlying flow structures. Here, high-concentration regions consistently develop within low-velocity wakes, recirculation zones and poorly ventilated street canyons, demonstrating that the urban morphology controls where pollutants accumulate as much as the emission sources themselves.

The effect of height is also evident in the concentration fields. At $z=1$ and $5$ m, the pollutant plumes remain narrow and highly concentrated, with sharp gradients and distinct hotspots confined within the urban canopy. As the height increases to $z=10$ and $20$ m, turbulent mixing transfers pollutants from the street canyons towards the flow above the rooftops, while the stronger mean velocity enhances advection. The plume therefore becomes progressively broader and more diffuse: peak concentrations decrease, but the affected area increases as the pollutants are dispersed over a larger volume of air. This behaviour reflects the transition from street-scale transport dominated by building-induced recirculation to the more efficient ventilation of the atmospheric boundary layer above the urban canopy.

The coupled POD and PCA analysis presented in section \ref{sec:podpca_results} builds directly on these observations. Rather than examining individual snapshots, the modal decomposition identifies the dominant flow structures associated with pollutant transport and quantifies the meteorological conditions under which they occur, providing a global description of the mechanisms responsible for pollutant accumulation across the district.

\section{Proper Orthogonal Decomposition}
\label{sec:pod}

\subsection{Purpose and background}

The CFD campaign described in the previous sections generates a large amount of data. Twenty-four steady-state simulations are performed, each producing three-dimensional fields of velocity and pollutant concentration on a computational mesh containing approximately 100 million cells. Analysing these fields individually makes it difficult to identify the dominant physical mechanisms governing pollutant transport, since each hourly simulation corresponds to a different meteorological condition and the interaction between the flow and the urban morphology. As the wind direction varies throughout the day, different buildings and street canyons generate different recirculation zones, wakes and acceleration regions, resulting in distinct pollutant dispersion patterns. A methodology is therefore required to identify the flow structures that repeatedly appear throughout the dataset and to determine under which atmospheric conditions they become dominant.

Proper Orthogonal Decomposition (POD) provides such a framework \citep{Lumley1967,Berkooz1993,Holmes1996}. Rather than analysing each simulation separately, POD extracts the dominant spatial structures shared by the entire dataset. These structures, referred to as POD modes, are ranked according to the amount of energy (or variance) that they represent. Consequently, the first few modes capture the dominant flow and dispersion mechanisms of the district, while the remaining modes describe progressively smaller-scale features and less energetic structures. This reduces the complexity of the dataset while preserving its essential physical information.

The methodology can be summarised in three steps. First, the 24 hourly CFD solutions are arranged as the columns of a single data matrix, which is auto-scaled by subtracting the mean over the snapshots and dividing by the standard deviation \citep{PCA}. Second, the scaled matrix is factorised by means of the Singular Value Decomposition (SVD) \citep{Sirovich1987,Taira2017}, as $\bPhi\,\bSigma\,\bPsi^{\top}$. The columns of $\bPhi$ are the spatial POD modes, the diagonal matrix $\bSigma$ contains the singular values, which rank the modes by the variance they capture, and the columns of $\bPsi$ give the weight of each snapshot in each mode. Third, the same factorisation is interpreted from the point of view of Principal Component Analysis (PCA) \citep{Hotelling1933,PCA}: the entries of $\bPsi$ are used to identify which hours, and therefore which wind conditions, contribute most to each mode. A single SVD thus provides both the dominant spatial structures (POD) and the meteorological conditions associated with them (PCA). Each step is detailed in the rest of this section and in section \ref{sec:pca}.

Originally introduced by Lumley \citep{Lumley1967} for the analysis of turbulent flows, POD identifies the coherent structures of a flow as the eigenfunctions of the two-point correlation tensor. Since then, it has become one of the standard modal decomposition techniques in fluid mechanics \citep{Berkooz1993,Taira2017}, with applications ranging from turbulent wakes and separated flows to urban aerodynamics \citep{PODurban1,PODurban2}. In urban CFD, POD has proved particularly useful for identifying the coherent structures responsible for momentum transport and pollutant dispersion around buildings.

POD is commonly applied to time-resolved datasets, where the snapshots represent successive instants of the same unsteady flow. In that context, it is often combined with techniques such as Dynamic Mode Decomposition (DMD) to identify coherent structures together with their characteristic frequencies \citep{LeClainche2015}. The present study is fundamentally different. The 24 snapshots analysed here do not correspond to successive time instants of a transient simulation but to 24 independent steady RANS solutions, each computed for a different hourly wind condition. Consequently, the objective is not to extract temporal dynamics but to identify the dominant spatial patterns that recur across the different meteorological scenarios. POD is therefore used here as a tool to reveal the principal flow and pollutant structures governing the district, while the associated Principal Component Analysis (PCA) is subsequently employed to determine which hourly wind conditions contribute most strongly to each mode.

\subsection{The snapshot matrix}

The POD analysis begins by organising the CFD results into a snapshot matrix. Let $\mathbf{u}(\mathbf{x},t)$ denote the variable of interest, such as the velocity magnitude or the concentration of a pollutant. The solution corresponding to the $i$-th simulation is represented by $\mathbf{u}^{(i)}$. Each three-dimensional field is reshaped into a column vector by stacking the values at all mesh points, and the resulting snapshots are assembled into the data matrix
\begin{equation}
    \bU = \bigl[\, \mathbf{u}^{(1)} \mid \mathbf{u}^{(2)} \mid \cdots \mid \mathbf{u}^{(N)} \,\bigr] \in \mathbb{R}^{M \times N},
    \label{eq:snapmatrix}
\end{equation}
where $M$ is the number of spatial degrees of freedom, i.e. the number of mesh points multiplied by the number of stored variables, and $N$ is the number of snapshots. In the present study, $N=24$, corresponding to one steady-state CFD simulation for each hour of the selected day. Since each solution contains millions of cells, $M$ is several orders of magnitude larger than $N$, making $\bU$ a highly rectangular matrix. Rather than being a limitation, this property is what makes the snapshot POD method particularly efficient, as it avoids solving the eigenvalue problem in the full spatial domain. The resulting procedure is described in the following subsection.

\subsection{Optimality and the correlation problem}

POD aims to represent the dataset with a small number of spatial structures that retain as much information as possible. Any field can then be approximated as a weighted sum of these modes,
\begin{equation}
    \mathbf{u}^{*}(\mathbf{x}, t) = \sum_{k=1}^{r} a_k(t)\,\psi^{(k)}(\mathbf{x})
    \label{eq:pod_expansion}
\end{equation}
where $\psi^{(k)}(\mathbf{x})$ are the spatial modes and $a_k(t)$ are their corresponding coefficients. The modes are orthonormal under the standard inner product over the computational domain,
\begin{equation}
    \langle f(\mathbf{x}), g(\mathbf{x}) \rangle = \int_{D} f(\mathbf{x})\, g(\mathbf{x}) \, d\mathbf{x}.
    \label{eq:innerproduct}
\end{equation}

which allows each mode to represent a distinct and independent spatial feature of the dataset.

The modes are ordered according to the amount of energy they capture. The first mode contains the largest possible fraction of the variance present in the snapshots, the second captures the largest fraction of the remaining variance while remaining orthogonal to the first, and the process continues in the same way for the subsequent modes. In practice, only the first few modes are usually required to describe the dominant behaviour of the system, while the higher-order modes mainly represent smaller-scale features and less energetic variations.

As shown by Holmes et al. \citep{Holmes1996}, finding these optimal modes is equivalent to solving the eigenvalue problem:

\begin{equation}
    \mathbf{R}\,\psi^{(k)} = \lambda^{k}\,\psi^{(k)},
    \label{eq:correlation_eig}
\end{equation}
where $\mathbf{R}$ is the correlation operator,
\begin{equation}
    \mathbf{R}(\mathbf{x}, \mathbf{x}') = \frac{1}{N} \sum_{i=1}^{N} \mathbf{u}^{(i)}(\mathbf{x})\, \mathbf{u}^{(i)}(\mathbf{x}'),
    \label{eq:correlation}
\end{equation}

constructed from the ensemble of $N$ snapshots. This operator measures how strongly the values of the field at two spatial locations, $\mathbf{x}$ and $\mathbf{x}'$, are correlated across the complete dataset.

The associated eigenvalues are real and non-negative and can be ordered as

\[
\lambda^{1}\geq\lambda^{2}\geq\cdots\geq\lambda^{N}\geq0,
\]

with each eigenvalue representing the energy captured by its corresponding mode. Their relative magnitude therefore provides a direct measure of the importance of each mode and indicates how many modes are needed to accurately represent the original dataset.

\subsection{Computation through the SVD}

The correlation operator $\mathbf{R}$ of equation \eqref{eq:correlation} has dimensions $M \times M$, where $M$ is of the order of millions in the present work, so solving the eigenvalue problem of equation \eqref{eq:correlation_eig} directly would be prohibitively expensive. However, since the number of snapshots is much smaller than the number of spatial degrees of freedom ($N \ll M$), $\mathbf{R}$ has at most $N$ non-zero eigenvalues, and the POD modes can be obtained from the much smaller space spanned by the snapshots, as shown by Sirovich with the method of snapshots \citep{Sirovich1987}. The most direct and numerically robust way of exploiting this property is the Singular Value Decomposition (SVD) of the auto-scaled data matrix \citep{Sirovich1987,Taira2017},

\begin{equation}
    \tilde{\bU}
    =
    \mathbf{D}^{-1}
    \bigl(
    \bU
    -
    \bar{\mathbf{u}}\mathbf{1}^{\top}
    \bigr),
    \label{eq:autoscale}
\end{equation}

where $\bar{\mathbf{u}}=\frac{1}{N}\bU\mathbf{1}$ is the mean over the $N$ snapshots, $\mathbf{1}\in\mathbb{R}^{N}$ is a vector of ones, and $\mathbf{D}=\mathrm{diag}(s_1,\ldots,s_M)$ contains the standard deviation of each spatial degree of freedom over the snapshots, $s_m^2=\frac{1}{N-1}\sum_{i=1}^{N}\bigl(U_{mi}-\bar{u}_m\bigr)^2$. Each row of $\tilde{\bU}$ therefore has zero mean and unit variance across the snapshots \citep{PCA}. The auto-scaled matrix
is decomposed as

\begin{equation}
    \tilde{\bU}
    =
    \bPhi\,\bSigma\,\bPsi^{\top},
    \label{eq:svd}
\end{equation}

where the columns of $\bPhi \in \mathbb{R}^{M\times r}$ are the spatial POD modes, $\bSigma=\mathrm{diag}(\sigma_1,\ldots,\sigma_r)$ contains the singular values, and $\bPsi\in\mathbb{R}^{N\times r}$ contains the coefficients associated with each snapshot. The SVD therefore organises the same data in two complementary ways: the columns of $\bPhi$ describe the dataset in space, while the columns of $\bPsi$ describe it across the snapshots. The singular values are directly related to the POD eigenvalues through

\[
\sigma_k=\sqrt{N\lambda^{k}},
\]

where the $\lambda^{k}$ are the eigenvalues of equation \eqref{eq:correlation_eig} computed from the same auto-scaled data. The SVD thus yields the same modes and eigenvalues as the eigenvalue formulation, and is equivalent to the method of snapshots, without the need to form any correlation matrix.

Denoting by $\bvarphi_k$ the $k$-th column of $\bPhi$, which is the discrete counterpart of $\psi^{(k)}$ in equation \eqref{eq:pod_expansion}, and by $\tilde{\mathbf{u}}^{(i)}$ the $i$-th column of $\tilde{\bU}$, the modal coefficient of mode $k$ in snapshot $i$ is the projection of the snapshot onto the mode,
\begin{equation}
    a_k(t_i)
    =
    \bvarphi_k^{\top}\,\tilde{\mathbf{u}}^{(i)}
    =
    \sigma_k\,\Psi_{ik},
    \label{eq:pod_coeff}
\end{equation}
so that every snapshot is represented as a weighted combination of the POD modes, $\tilde{\mathbf{u}}^{(i)}=\sum_{k=1}^{r}a_k(t_i)\,\bvarphi_k$.

In many POD applications, the modal coefficients are analysed in the frequency domain to identify oscillatory behaviour. That is not the objective here. The 24 snapshots do not represent consecutive instants of the same transient flow, but independent steady-state simulations obtained under different hourly meteorological conditions. Consequently, the coefficient $a_k(t_i)$ directly quantifies the contribution of mode $k$ to the steady-state solution of hour $i$. By comparing these coefficients across the 24 snapshots, it is possible to determine which modes contribute most strongly to each hour. This analysis is presented in section \ref{sec:podpca_results}.

\subsection{Energy ranking}

The POD modes are naturally ranked according to the energy they capture. The contribution of mode $k$ is expressed as the fraction of the total energy,

\begin{equation}
    E_k(\%) =
    \frac{\lambda^{k}}
    {\displaystyle\sum_{i=1}^{N}\lambda^{i}}
    \times 100,
    \label{eq:pod_energy}
\end{equation}

where $\lambda^{k}$ is the eigenvalue associated with the $k$-th mode. When the first few modes account for most of the total energy, they provide an accurate low-dimensional representation of the dataset, which is the basis of reduced-order modelling \citep{Berkooz1993,Taira2017}. The term energy is used here in the usual POD sense, where the eigenvalues $\lambda_i$ measure the variance captured by each mode. For a single-variable velocity decomposition this variance is proportional to the kinetic energy of the field; in the coupled case the snapshot vector combines non-commensurable quantities (velocity magnitude and pollutant concentration), which the auto-scaling of section \ref{sec:pod} renders dimensionless, so the eigenvalues then quantify the variance of the joint standardised state.

Figure \ref{fig:pod_1var} summarises the workflow adopted in this work for the analysis of a single variable. The 24 hourly CFD snapshots are first assembled into the data matrix and auto-scaled by subtracting the mean and dividing by the standard deviation. The SVD is then applied to the scaled matrix to obtain the spatial modes, their energy ranking and the corresponding snapshot coefficients.

In the implementation, the snapshots are stored as rows rather than columns, meaning that the transpose of equation \eqref{eq:snapmatrix} is decomposed. Consequently, the spatial POD modes are returned as the rows of $\bPhi^{\top}$ instead of the columns of $\bPhi$. This is purely a storage convention, since transposing equation \eqref{eq:svd} gives

\[
\tilde{\bU}^{\top}
=
\bPsi\,\bSigma\,\bPhi^{\top},
\]

which preserves exactly the same decomposition.

\subsection{Single-variable and coupled two-variable analysis}

\begin{figure*}[!ht]
  \centering
  \includegraphics[width=\textwidth]{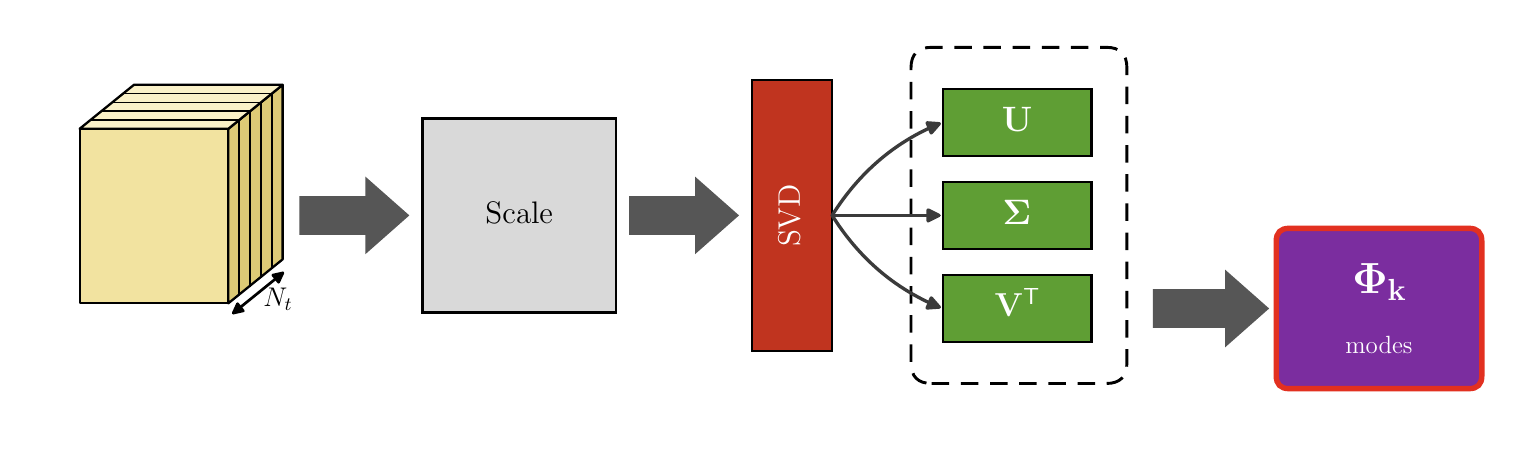}
  \caption{Workflow of the single-variable POD. The velocity magnitude $U$ or the CO concentration is contained into a single data matrix with $N_p$ spatial values per snapshot and $N_t=24$ snapshots. After auto-scaling, the matrix is decomposed by the SVD. Each resulting mode is then stored in $\bvarphi_k$.}
  \label{fig:pod_1var}
\end{figure*}

The POD analysis is carried out in two different ways. In the first approach, only one variable is analysed at a time, either the velocity magnitude $U_{\mathrm{mag}}$ or a pollutant concentration. The resulting modes therefore describe the dominant spatial structures of that single field. The corresponding workflow is illustrated in Figure \ref{fig:pod_1var}.

In the second approach, the velocity and pollutant fields are analysed simultaneously. For each snapshot, the pollutant concentration is concatenated below the velocity magnitude,

\begin{equation}
    \bU =
    \begin{bmatrix}
        U_{\mathrm{mag}} \\
        c
    \end{bmatrix},
    \label{eq:coupled}
\end{equation}

where $c$ represents either the CO, NO$_x$ or PM concentration. Each POD mode therefore contains two components: one describing the velocity field and the other describing the pollutant field. Because both components belong to the same mode, they are associated with the same eigenvalue and the same modal coefficients. This makes it possible to directly identify the dominant flow structures together with the corresponding pollutant distribution, revealing how the two fields are linked under the different wind conditions.

To the authors' knowledge, this is the first application of a coupled POD analysis combining wind velocity magnitude and pollutant concentration for a large-scale urban CFD study.

\begin{figure*}[!ht]
  \centering
  \includegraphics[width=\textwidth]{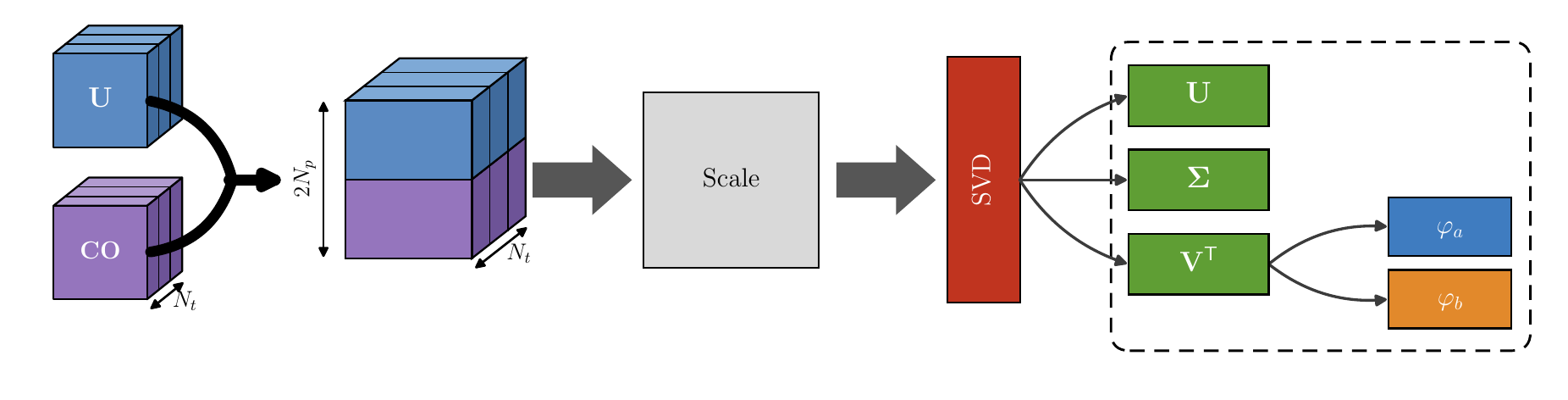}
  \caption{Workflow of the coupled two-variable POD. Two datasets of equal size, the velocity magnitude $U$ and the CO concentration, are concatenated into a single data matrix with $2N_p$ spatial values per snapshot and $N_t=24$ snapshots. After auto-scaling, the matrix is decomposed by the SVD. Each resulting mode is then separated into a velocity component, $\bvarphi_a$, and a pollutant component, $\bvarphi_b$.}
  \label{fig:pod_2var}
\end{figure*}

Figure \ref{fig:pod_2var} summarises the coupled workflow. Two datasets of identical size, the velocity magnitude and one pollutant concentration, are first assembled using the same spatial points and the same 24 hourly simulations. The two fields are then concatenated into a single data matrix, auto-scaled, and decomposed using the same SVD procedure described previously. After the decomposition, each POD mode is separated into its velocity component, $\bvarphi_a^{(k)}$, and pollutant component, $\bvarphi_b^{(k)}$. Since both components share the same modal coefficient, they always appear together, allowing the corresponding flow structures and pollutant patterns to be analysed as a coupled system.

For both the single-variable and coupled analyses, the data are auto-scaled before applying the SVD. Following equation \eqref{eq:autoscale}, each spatial degree of freedom of each variable is centred by subtracting its mean over the snapshots and normalised by its standard deviation \citep{PCA}. This ensures that variables with different units and numerical ranges contribute equally to the decomposition. Without this normalisation, the variable with the largest magnitude would dominate the leading modes simply because of its scale rather than its physical significance.

\section{Principal Component Analysis}
\label{sec:pca}

While POD identifies the dominant spatial structures of the flow and pollutant fields, Principal Component Analysis (PCA) provides a complementary interpretation by showing how each CFD snapshot contributes to those structures. Originally formalised by Hotelling \citep{Hotelling1933}, PCA identifies the directions along which a dataset exhibits the largest variability. In the present study, each of the 24 steady-state CFD simulations is treated as one observation in a high-dimensional space, and PCA is used to determine which wind conditions are most strongly associated with the dominant POD modes.

\subsection{Relationship with POD}

PCA is performed on the covariance matrix of the auto-scaled snapshot matrix,

\begin{equation}
    \mathbf{C}_{\mathrm{PCA}}
    =
    \frac{1}{N-1}
    \tilde{\bU}^{\top}\tilde{\bU},
    \qquad
    \mathbf{C}_{\mathrm{PCA}}\mathbf{w}_k
    =
    \lambda_k\mathbf{w}_k,
    \label{eq:pca}
\end{equation}

where $N=24$ is the number of CFD simulations. The eigenvectors $\mathbf{w}_k$ are the principal components, while the eigenvalues $\lambda_k$ measure the amount of variance explained by each component.

As discussed in section \ref{sec:pod}, PCA and the snapshot POD are mathematically equivalent and are both obtained from the singular value decomposition of the snapshot matrix. The principal components correspond to the right singular vectors of the SVD, and the eigenvalues satisfy

\[
\lambda_k=\frac{\sigma_k^2}{N-1},
\]

meaning that both methods identify exactly the same dominant structures. The difference is therefore one of interpretation rather than mathematics. POD focuses on the spatial modes and the energy they contain, whereas PCA focuses on the contribution of each snapshot to those modes.

In this work, the PCA coefficients are analysed to identify which of the 24 hourly simulations contribute most strongly to each POD mode. Since each snapshot corresponds to a specific wind speed and wind direction, this provides a direct link between the dominant flow and pollutant structures and the meteorological conditions under which they occur. Rather than analysing temporal frequencies, as is common in transient applications, PCA is therefore used here to rank the hourly wind conditions according to their influence on the observed flow and dispersion patterns.

\subsection{Participation of the snapshots}

The ranking is based on the participation of each snapshot in each principal component. The $i$-th entry of the principal component $\mathbf{w}_k$, denoted $w_{ik}$, is the $i$-th entry of the $k$-th right singular vector, i.e. $w_{ik}=\Psi_{ik}$. It is related to the modal coefficient of equation \eqref{eq:pod_coeff}, computed on the auto-scaled snapshots, through $a_k(t_i)=\sigma_k\,w_{ik}$. Since the sign of a POD mode is arbitrary, the participation of snapshot $i$ in component $k$ is defined as the magnitude of this coefficient, normalised by the sum over all snapshots,
\begin{equation}
    P_{ik}
    =
    100\,\frac{\lvert a_k(t_i)\rvert}{\sum_{j=1}^{N}\lvert a_k(t_j)\rvert}
    =
    100\,\frac{\lvert w_{ik}\rvert}{\sum_{j=1}^{N}\lvert w_{jk}\rvert},
    \qquad i=1,\ldots,N,\quad k=1,\ldots,N-1,
    \label{eq:participation}
\end{equation}
where $P_{ik}$ is the percentage of the total absolute coefficient of component $k$ carried by hour $i$. $P_{ik}$ measures how strongly a snapshot is represented by a mode, regardless of whether the mode is added to or subtracted from the mean field. The singular value $\sigma_k$ cancels in the ratio, so $P_{ik}$ compares the snapshots within a single component, while the relative importance of the components is given separately by their energy, in eq. \eqref{eq:pod_energy}.

\section{POD and PCA analysis of the urban dataset}
\label{sec:podpca_results}

\subsection{Application to the present dataset}

POD and PCA are applied to the $N = 24$ hourly RANS snapshots computed over the Puente de Vallecas domain, one per hour of the most polluted day of 2024, each driven by the wind direction and velocity measured at the nearest meteorological station. Two decompositions are compared throughout: the single-variable analysis of the velocity magnitude $U_{\mathrm{mag}}$, following the workflow of figure \ref{fig:pod_1var}, and the coupled two-variable analysis of equation \eqref{eq:coupled}, in which the CO concentration is associated with the velocity magnitude, and inverse, following the workflow of figure \ref{fig:pod_2var}. In both cases the data are auto-scaled as described in section \ref{sec:pod}. The resulting modes are interpreted in relation to the urban morphology of the district, including the street canyons, building wakes and recirculation regions that govern pollutant accumulation.

\subsection{POD modes analysis}

Before interpreting the individual modes, it is useful to clarify what each decomposition optimises, since this governs why the two configurations yield different modes and different variance spectra. When POD is applied to the velocity field alone, the decomposition is optimal in the sense of kinetic energy: its leading modes are the spatial structures that capture the largest fraction of the flow's kinetic energy, quantifying the most energetic dynamic features generated by the urban morphology.

When the velocity magnitude and the CO concentration are instead standardised and stacked into a single state vector, the decomposition no longer optimises pure fluid kinetic energy. The associated correlation operator gains off-diagonal blocks linking the two fields, so the objective becomes the maximisation of the joint spatial covariance between fluid motion and pollutant dispersion. The dominant coupled modes therefore reflect the spatial patterns along which wind-field variations and pollutant transport are most strongly correlated, capturing co-dependent transport mechanisms rather than purely energetic flow features. This reweighting is what redistributes the modal energy reported in section \ref{sec:podpca_results}: part of the variance that the velocity-only ranking concentrates in the first mode is redistributed toward modes expressing strong velocity-pollutant correlation, which is why the leading coupled mode captures markedly less energy than its single-variable counterpart.

\begin{figure*}[!ht]
  \centering
  \includegraphics[width=\textwidth]{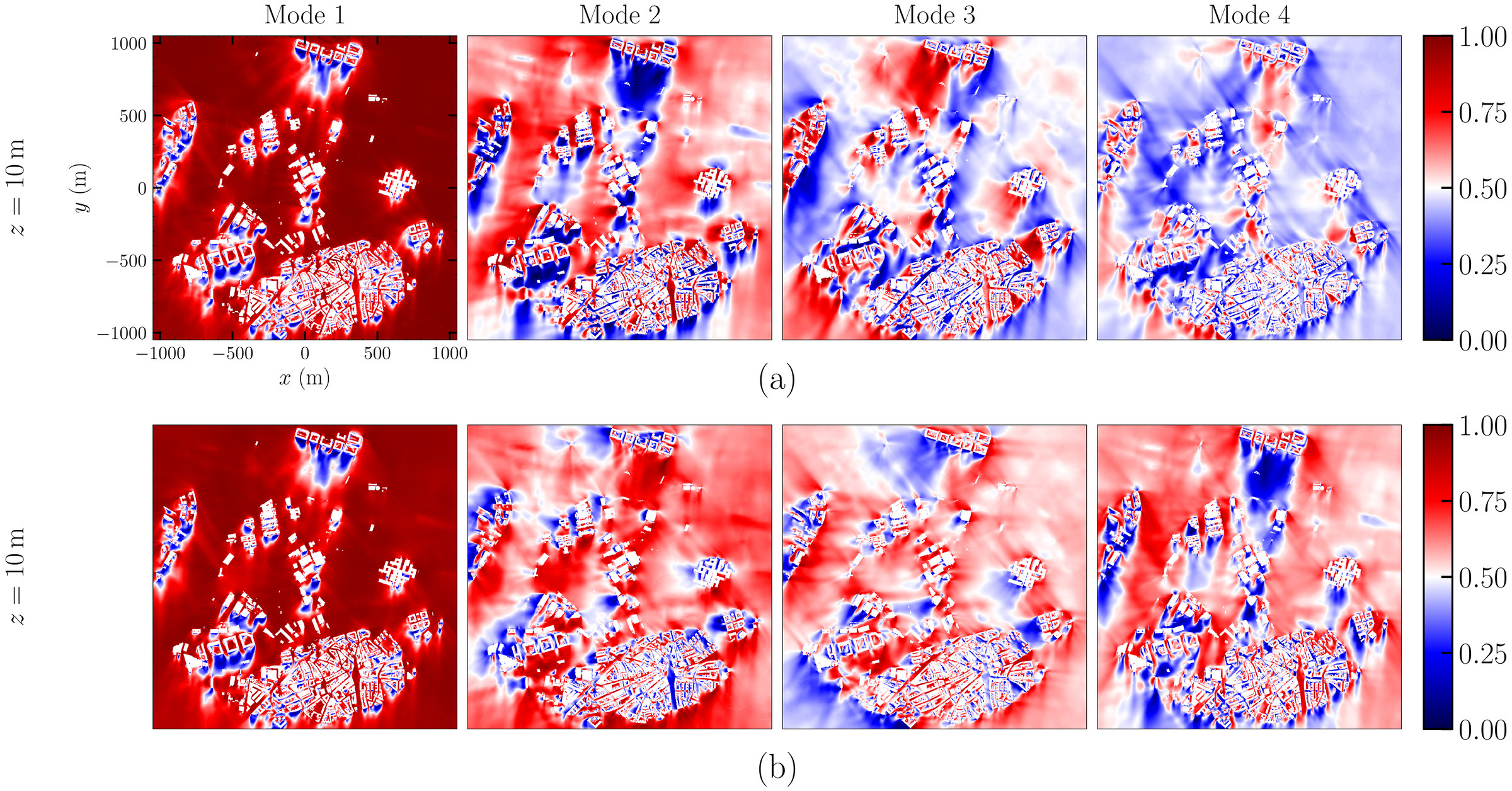}
  \caption{First four POD modes of the urban dataset: (a) is the single-variable decomposition of the velocity magnitude $U_{\mathrm{mag}}$, and (b) is the coupled decomposition of the velocity magnitude and CO concentration. The colour scale represents the normalised per-slice mode amplitude. The complete set of twenty-three modes for both decompositions is provided in the appendix (figures \ref{fig:pod_all_U1} and \ref{fig:pod_all_U2}).}
  \label{fig:podmodes}
\end{figure*}

Figure \ref{fig:podmodes} compares the first four POD modes obtained from the single-variable decomposition of the velocity magnitude (top row) and from the coupled velocity and CO decomposition (bottom row). The complete set of twenty-three modes for both decompositions is provided in the appendix (figures \ref{fig:pod_all_U1} and \ref{fig:pod_all_U2}).

For the single-variable decomposition, the first mode is a high intensity area that reveals a dominant wind direction, the one accounting for the largest share of the variance of the dataset, as expected of the most energetic structure. The second mode identifies a dominant wind direction associated with a north-east inflow, highlighting the regions of the district that are most affected by that wind direction pattern. The third mode represents another dominant wind direction from the north-east but with a different incidence angle, producing a different organisation of the wakes and accelerated street corridors. The fourth mode captures a lower-energy dominant wind direction that preserves many of the spatial characteristics of the previous mode while representing a smaller turbulent vortexes.

The coupled decomposition produces a different organisation of the dominant structures. Each mode consists of the pair $(\bvarphi_a,\bvarphi_b)$ introduced in figure \ref{fig:pod_2var}, and the velocity fields shown in the bottom row correspond to the velocity component $\bvarphi_a$. It is worth noticing that compared to the single-variable decomposition, the first mode no longer represents exactly the same dominant dynamics. The first mode of the coupled decomposition redesigns the blue area, which represents mostly the wake of buildings where the pollutants are trapped. This area becomes larger than it is represented in single-variable decomposition. This redistribution of the modal energy indicates that introducing the pollutant field changes the statistical importance of the flow structures: the coupled decomposition shows that the mode with the most variance is now different than the single-variable decomposition, and changes the interpretation of how the pollutants are evolving in this district. The same observation can be done with the other high energy modes: the second mode now represents a new high intensity area, unidentified by the single-variable decomposition, the third mode also represents a new high intensity area of a dominant wind directions coming from the east, whereas the fourth mode represents a dominant wind direction comparable to the first mode of the single-variable decomposition method, with more information in the blue areas, in the wake of buildings. 

\begin{figure*}[!ht]
  \centering
  \includegraphics[width=\textwidth]{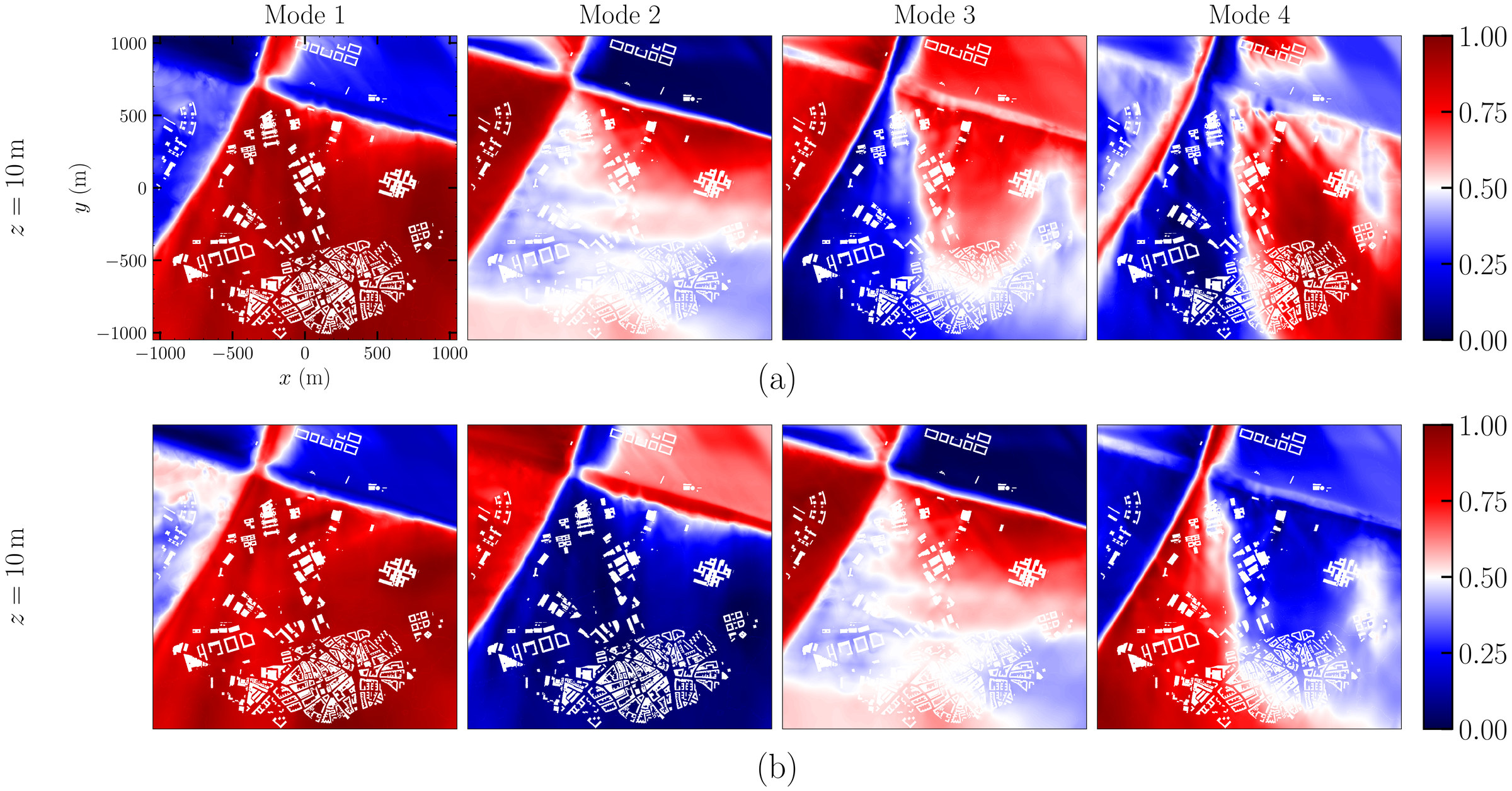}
  \caption{First four POD modes of the urban dataset using the carbon monoxide concentration as the primary variable: (a) is the single-variable decomposition of the CO concentration, and (b) is the coupled decomposition of the CO concentration and velocity magnitude. The colour scale represents the normalised per-slice mode amplitude. The complete set of twenty-three modes for both decompositions is provided in the appendix (figures \ref{fig:pod_all_CO1} and \ref{fig:pod_all_CO2}).}
  \label{fig:podmodes_CO}
\end{figure*}

The same analysis is then repeated with the CO concentration as the primary variable, first considering the pollutant alone and then coupling it with the velocity magnitude. This corresponds to analysing the pollutant component $\bvarphi_b$ of the coupled modes introduced in figure \ref{fig:pod_2var}. Figure \ref{fig:podmodes_CO} presents the first four modes for both decompositions, while the complete set of twenty-three modes is provided in the appendix (figures \ref{fig:pod_all_CO1} and \ref{fig:pod_all_CO2}).

For the single-variable decomposition, the first mode represents again high intensity area, but this time it reveals a dominant pollutant concentration structure, accounting for the largest share of the variance over the 24 simulations. The second mode identifies a dominant pollutant concentration influenced by a wind direction from the west, producing high pollutant concentrations around the buildings bordering the M-40 motorway. The third mode corresponds to a dominant pollutant concentration from the north and highlights the accumulation zones generated along the A-3 motorway. The fourth mode is associated with a dominant pollutant concentraiton from the north-west and reveals additional coherent regions of pollutant accumulation distributed throughout the district.

The coupled decomposition again modifies the interpretation of the dominant structures. In this case the first mode remains very similar than the one for the single variable study, but adding new information about pollutants being trapped in the group of a buildings, near the east corner of the crossroads. The third and fourth modes remain associated with dominant wind directions from the west and the north, respectively, similarly to the corresponding modes of the single-variable decomposition. The modal energy distribution has changed between the two decompositions methods. Modes two and three in single variable decomposition are now modes three and four, leaving the place to a new high intensity area in mode 2. Overall, the area with higher intensity of the mode become better defined and are organised into clearer spatial patterns, making the influence of each dominant wind direction on pollutant trapping easier to identify. Different stagnation regions emerge at different modal energy levels, providing a more detailed description of how the urban morphology organises pollutant dispersion under the influence of velocity with different dominant wind directions.

The comparison between the single-variable and coupled decompositions demonstrates the additional physical information provided by the coupled approach. The pollutant field alone identifies where pollutants accumulate, whereas the coupled decomposition simultaneously identifies the dominant wind direction responsible for each accumulation pattern with the influence of the velocity field. Likewise, the velocity field alone describes the dominant airflow structures but does not directly indicate their effect on pollutant transport. By combining both variables into a single decomposition, each coupled POD mode connects a flow structure with the regions of the district where the pollutant concentration shows the highest activity, providing a direct interpretation of how the flow structures generated by the urban morphology control pollutant accumulation throughout the district.

\subsection{Energy content and singular value spectrum}

\begin{figure*}[!ht]
  \centering
  \includegraphics[width=\textwidth]{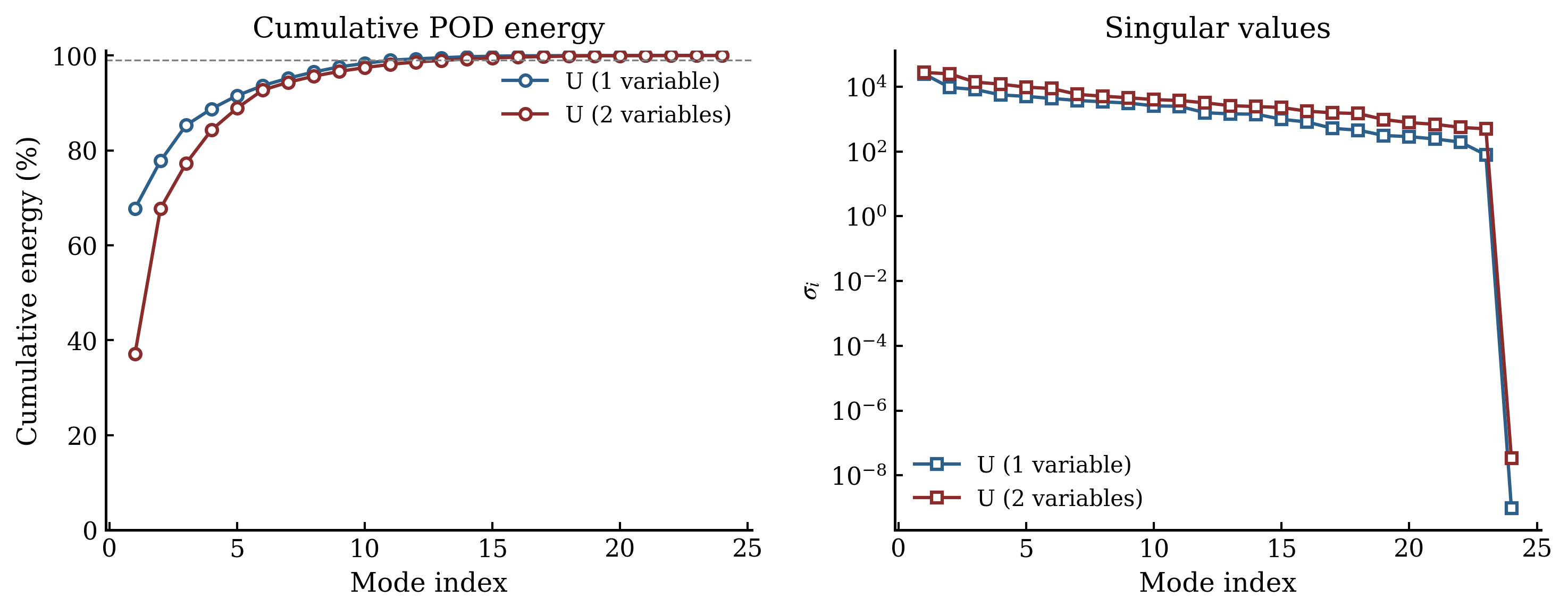}
  \caption{Cumulative POD energy $E(\%)$ (left) and singular values $\sigma_i$ (right) for the velocity magnitude, comparing the single-variable decomposition ($U$, 1 variable) and the coupled two-variable decomposition ($U$, 2 variables). The dashed line indicates the conventional $99\%$ cumulative energy threshold.}
  \label{fig:pod_spectrum_U}
\end{figure*}

\begin{figure*}[!ht]
  \centering
  \includegraphics[width=\textwidth]{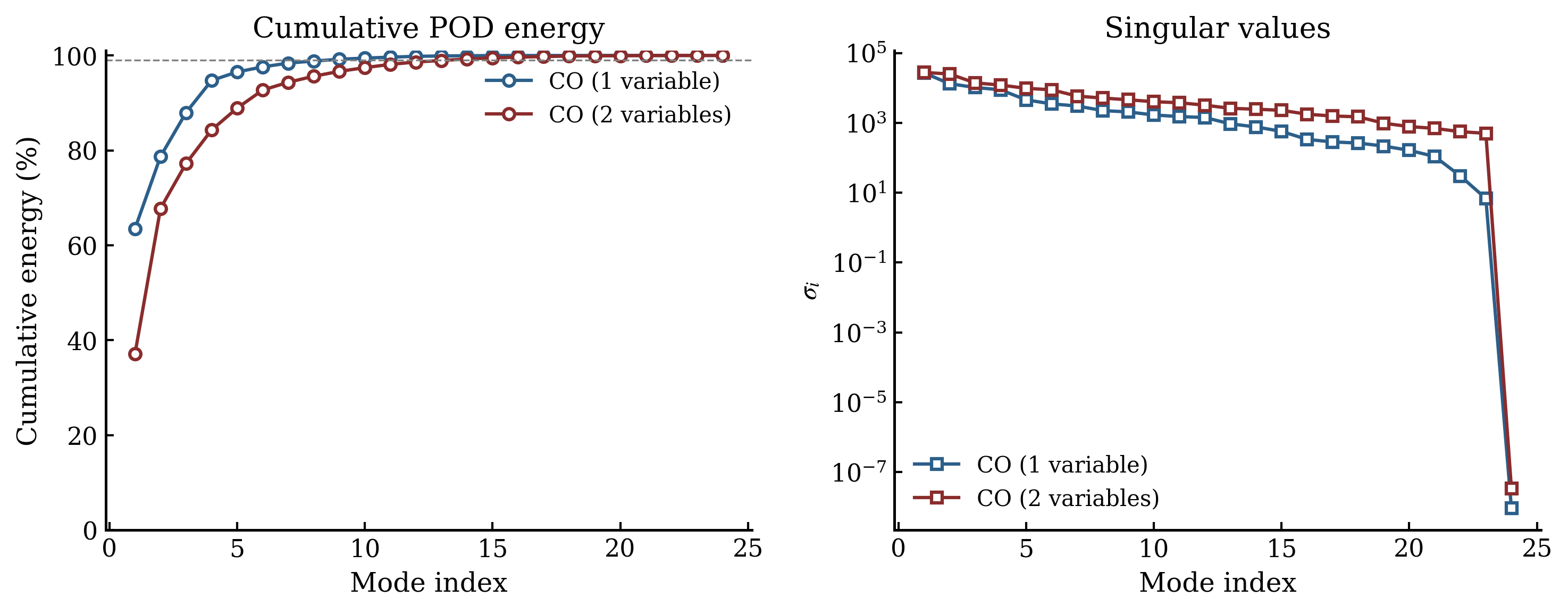}
  \caption{As figure \ref{fig:pod_spectrum_U}, for the CO concentration.}
  \label{fig:pod_spectrum_CO}
\end{figure*}

Figures \ref{fig:pod_spectrum_U} and \ref{fig:pod_spectrum_CO} report, respectively for the velocity magnitude and the CO concentration, the cumulative POD energy $E(\%)$ of equation \eqref{eq:pod_energy} and the singular values $\sigma_i$ of equation \eqref{eq:svd}, comparing the single-variable and coupled two-variable decompositions.

The cumulative energy distributions (left panels) exhibit very similar behaviour for the velocity magnitude and the CO concentration. In both cases, the first mode of the coupled decomposition captures substantially less energy than the first mode of the single-variable decomposition, approximately $37\%$ instead of $68\%$ for the velocity magnitude and $37\%$ instead of $64\%$ for the CO concentration. This reflects the redistribution of variance produced by coupling the velocity and pollutant fields into a single decomposition. The difference remains noticeable over approximately the first five modes, after which the cumulative energy curves progressively converge. Both decompositions reach the conventional $99\%$ cumulative energy threshold after approximately fourteen modes, indicating that introducing the second variable redistributes the energy among the leading modes but does not increase the number of modes required to represent the dataset accurately.

The singular value spectra (right panels) also display similar behaviour for both variables. In all cases, the singular values decrease smoothly over the first twenty-three modes, while the two-variable decomposition consistently exhibits larger singular values than the corresponding single-variable decomposition because the concatenated dataset contains a larger overall variance. Both spectra then exhibit an abrupt drop at the final mode. This behaviour is not associated with any physical feature of the flow or pollutant fields but follows directly from the algebraic properties of the decomposition. Since the dataset contains $N=24$ snapshots, mean-centering reduces the rank of the data matrix to at most $N-1=23$. Consequently, the twenty-fourth singular value is numerically negligible and does not represent an independent energetic structure of the dataset.

\subsection{Participation of the hourly snapshots}

\begin{figure*}[!ht]
  \centering
  \includegraphics[width=\textwidth]{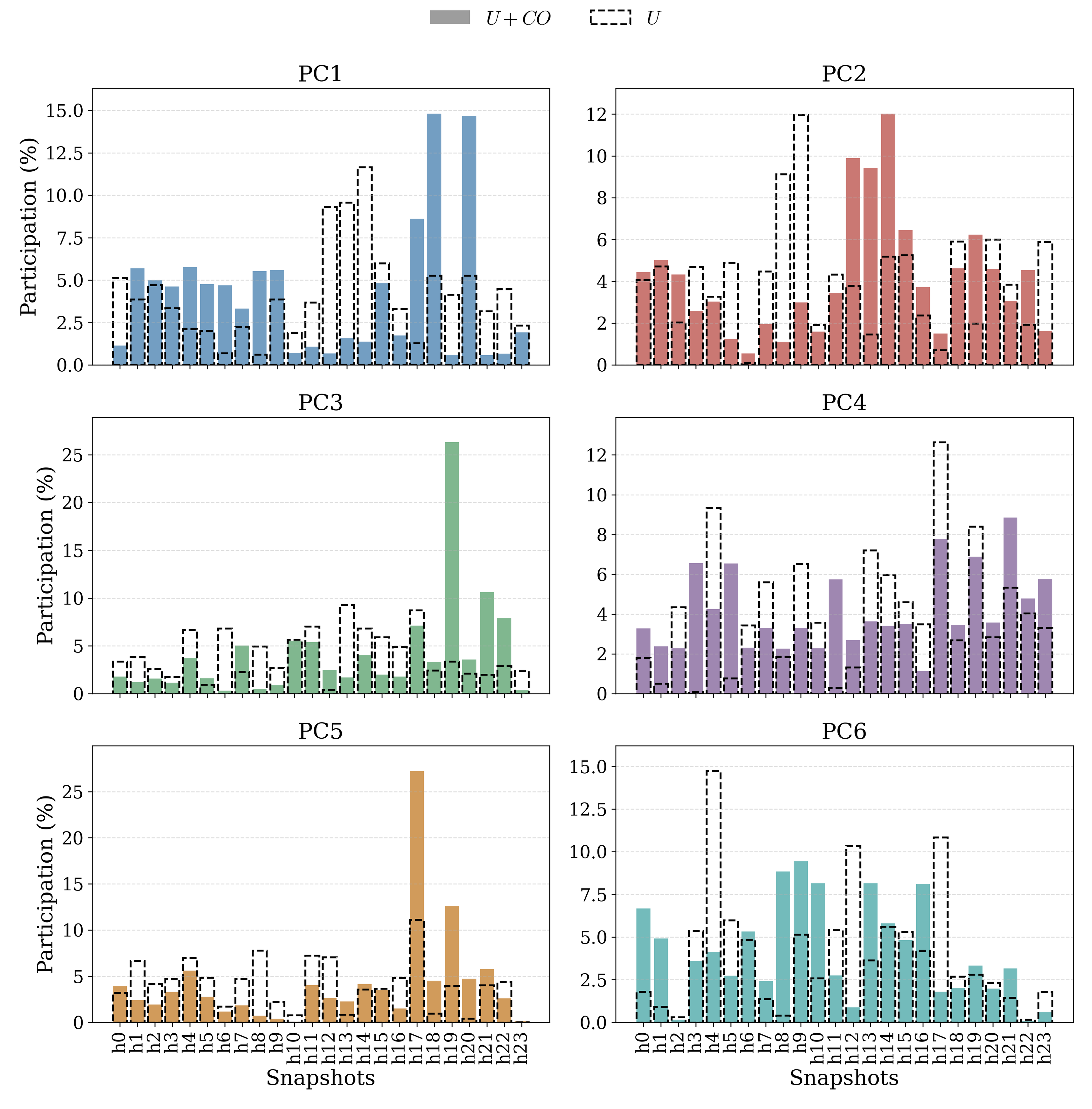}
  \caption{Participation $P_{ik}$ (eq. \eqref{eq:participation}), of each of the twenty-four hourly snapshots in the
  first six principal components (PC1 to PC6). The filled bars correspond
  to the coupled decomposition of the velocity magnitude and the CO
  concentration ($U+\mathrm{CO}$), and the dashed outline to the velocity
  magnitude alone ($U$). Adding the pollutant shifts the dominant
  contributions from the central hours of the day to the evening.}
  \label{fig:pca_participation}
\end{figure*}

The contribution of each hourly snapshot to a principal component is measured by its participation, defined in eq. \eqref{eq:participation}. Figure \ref{fig:pca_participation} shows the contribution of each of the twenty-four hourly snapshots to the first six principal components. The analysis is presented first for the velocity magnitude alone and then for the coupled velocity-CO decomposition. Only the first six of the twenty-three principal components are discussed here, while the complete set (PC1-PC23) is provided in the appendix (figures \ref{fig:pca_all_1} and \ref{fig:pca_all_2}). Comparing the two columns reveals that including the pollutant field changes which hours contribute most strongly to each component.

For PC1, the velocity-only decomposition is dominated by hours h12, h13, and h14. These three snapshots correspond to northerly or north-easterly winds, with reference velocities between $1.12$ and $1.23$ m/s at $z_{\text{ref}} = 5.5$ m, representing the strongest winds of the day. When the CO field is included, the dominant contribution shifts to hours h18 and h20. These hours are also associated with northerly winds, but with a much lower reference velocity of $0.48$ m/s. The wind direction therefore remains largely unchanged, which is not surprising since most of the simulated day is characterized by northerly or north-easterly flow (figure \ref{fig:wind_rose}). The main difference lies in the wind speed. Once the pollutant field is incorporated, the decomposition emphasizes the hours when CO accumulates within the urban canopy, rather than those with the highest flow energy.

A similar pattern is observed for PC2. In the velocity-only analysis, the component is largely controlled by a two hours, h9 and h10, corresponding to another north-easterly flow condition, while the remaining hours contribute more uniformly. In the coupled decomposition, however, the dominant contribution shifts to three consecutive hours, h12 to h14, which also fall within the north-east to north wind sector.

PC3 and PC5 exhibit an even more pronounced change. In the velocity-only decomposition, no individual hour clearly dominates either component, and the contributions are distributed relatively evenly across the twenty-four snapshots. After including the CO field, a single hour becomes clearly dominant in each case: h19 for PC3 and h17 for PC5. These key snapshots cannot be identified from the velocity field alone, highlighting the additional information introduced by the pollutant distribution.

The same behaviour is observed for the remaining components. PC4 and PC6 are shown in figure \ref{fig:pca_participation}. Across all principal components, coupling velocity magnitude with CO concentration changes the ranking of the hourly snapshots and, consequently, the wind conditions that define each mode.

These differences are particularly relevant for air quality studies. The dominant hours identified by the coupled decomposition correspond to periods when the wind field and pollutant accumulation reinforce one another, creating conditions that favour stagnation and elevated exposure. As demonstrated by PC1, these are not necessarily the hours with the strongest winds or the most common meteorological conditions. Instead, they are often linked to low winds periods within the prevailing wind sector, conditions that would receive little attention in a velocity-only analysis because such an approach reflects flow energy rather than pollutant retention.

From a practical perspective, the coupled analysis could identify a small number of low-wind periods within the dominant wind sector that control pollutant build-up, thus supporting urban planning decisions, such as the placement of buildings relative to streets and courtyards where stagnation is expected. The same information could also guide traffic management measures, including temporary access restrictions or speed limits, by targeting the periods of poorest ventilation rather than simply the hours of highest traffic demand. In addition, it could improve the placement and operation of air quality monitoring stations by focusing observations on the locations and times where pollutant accumulation is most likely, instead of relying solely on generic worst-case assumptions.

\section{Conclusion}

This work presented an integrated computational framework for analysing urban airflow and pollutant transport over a real urban area by combining large-scale Computational Fluid Dynamics (CFD), Proper Orthogonal Decomposition (POD) and Principal Component Analysis (PCA). The methodology was demonstrated for the Puente de Vallecas district (Madrid), an urban area currently undergoing redevelopment and located between two major traffic corridors.

The CFD campaign consisted of twenty-four steady Reynolds-Averaged Navier-Stokes simulations, each representing one hour of the most polluted day recorded in 2024. Rather than relying on a single design scenario, every simulation incorporated the corresponding measured meteorological conditions together with hourly traffic emissions estimated from the COPERT methodology. This approach captures the natural variability of both the atmospheric forcing and the emission sources throughout the day, producing a comprehensive database of realistic urban flow and pollutant fields. Such a strategy provides considerably more information than a conventional single-scenario CFD study and is directly applicable to urban planning, where future developments must be evaluated under a range of representative environmental conditions rather than under one isolated wind direction.

The resulting CFD database was subsequently analysed using Proper Orthogonal Decomposition. Beyond its traditional role as a dimensionality-reduction technique, POD proved to be an effective tool for identifying the dominant coherent structures governing transport within the urban canopy. The decomposition isolated the principal ventilation pathways, recirculation regions and pollutant accumulation zones while reducing a large number of high-dimensional CFD solutions to a small number of physically interpretable modes. This demonstrates that modal analysis can transform large CFD datasets into information that is considerably easier to interpret while preserving the dominant transport mechanisms responsible for pollutant dispersion.

Principal Component Analysis complemented the POD decomposition by establishing the relationship between the modal structures and the individual hourly simulations. Rather than simply ranking energetic modes, the PCA coefficients identified which meteorological conditions contributed most strongly to each coherent structure. Consequently, the methodology not only reveals where important flow and pollutant patterns occur, but also under which atmospheric conditions they develop, providing a direct connection between physical transport mechanisms and the environmental scenarios responsible for them.

The principal contribution of this work is the introduction of a coupled two-variable POD/PCA framework, in which the velocity magnitude and pollutant concentration are analysed together instead of independently. Previous urban applications of POD have generally been restricted to a single variable, usually the velocity field, or turbulent kinetic energy, whereas the coupled decomposition was applied here, to the authors' knowledge for the first time in a realistic urban CFD application, to a dataset combining velocity and pollutant concentration. In this paper, urban pollutant dispersion is governed by the interaction between airflow and scalar transport, yet these variables are generally studied separately. The present results show that analysing them together reveals coherent transport mechanisms that cannot be identified from either field alone. While a single-variable velocity analysis identifies only the hydrodynamically energetic structures, the coupled decomposition redistributes the modal energy, and highlights the direct spatial relationship between ventilation patterns and pollutant accumulation. The different snapshots of these coupled modes demonstrates that the conditions governing pollutant retention are often weaker ventilation episodes that favour stagnation within the urban canopy, and shows additional areas that are not visible with velocity-only modal decomposition. These coupled flow-pollutant structures would remain hidden in conventional single-variable analyses. On top of that, the coupled analysis applied on PCA allows to identify the hours of the day that are most relevant for pollutant accumulation, which is crucial for urban planning and traffic management.

Overall, the proposed methodology establishes a unified framework that combines physics-based numerical simulation with data-driven modal analysis to investigate urban air quality. The approach substantially improves the interpretation of large urban CFD databases while providing physically meaningful indicators of pollutant transport and accumulation that are directly relevant for urban planning and environmental decision-making. Although demonstrated here for the Vallecas district, the methodology is entirely general and can be readily applied to other urban environments, different pollutants, or higher-fidelity simulations such as Large Eddy Simulation. Future work will focus on extending the framework to transient simulations and additional environmental variables, enabling an even more comprehensive characterisation of urban atmospheric processes.

\section*{Acknowledgements}

The authors acknowledge the MODELAIR project that has received funding from the European Union’s Horizon Europe research and innovation programme under the Marie Sklodowska-Curie grant agreement No. 101072559. The results of this publication reflect only the author’s views and do not necessarily reflect those of the European Union. The European Union can not be held responsible for them. S.L.C. and J.M.P. acknowledge the grant PID2023-147790OB-I00 funded by MCIU/AEI/10.13039  501100011033 /FEDER, UE.  The authors gratefully acknowledge the Universidad Politécnica de Madrid (\url{https://www.upm.es/}) for providing computing resources on Magerit Supercomputer.

\appendix

\section{Hourly velocity and CO concentration fields}
\label{app:hourly}

\begin{sidewaysfigure*}
  \centering
  \includegraphics[width=\textwidth]{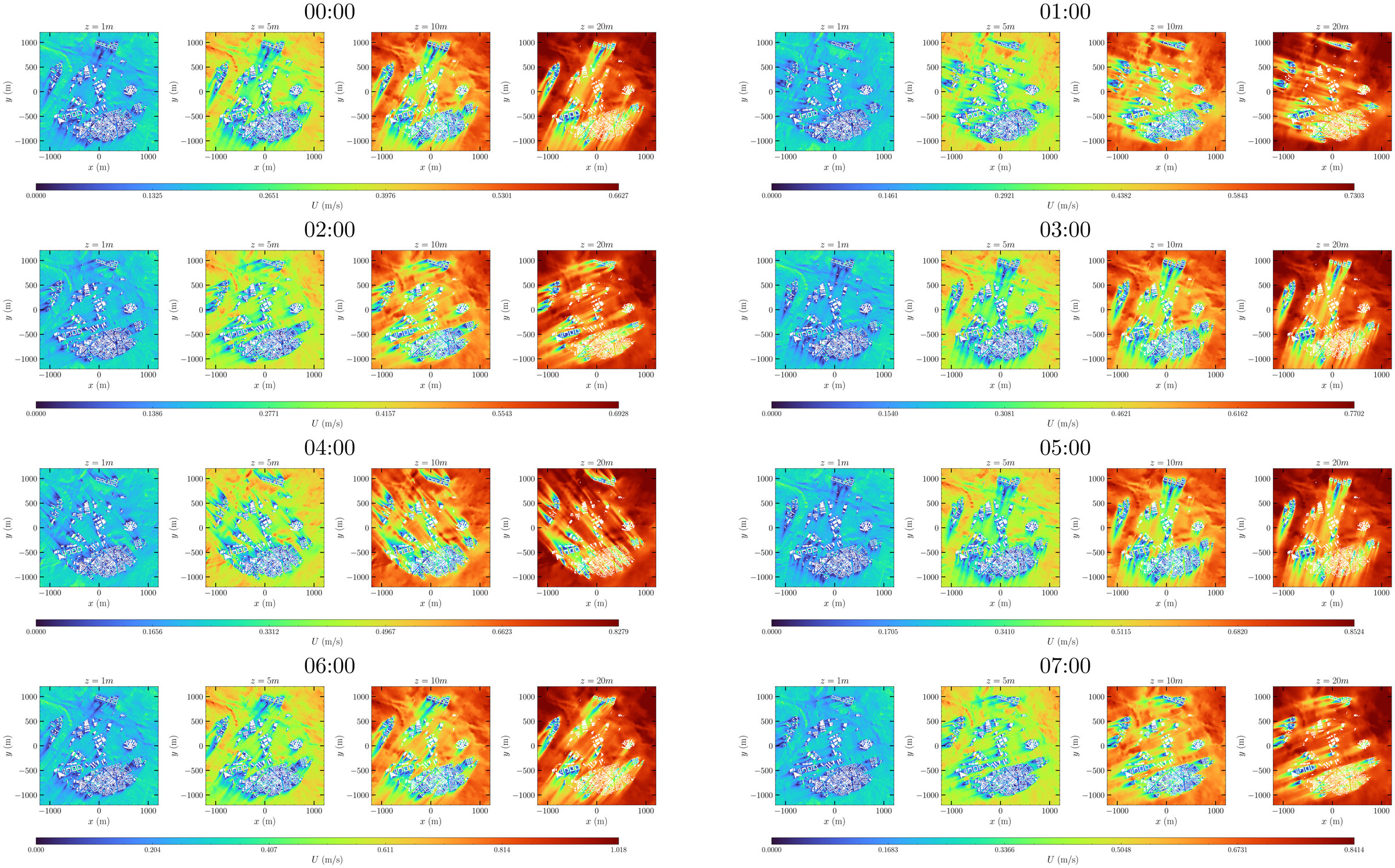}
  \caption{Velocity magnitude $U$ at the topographic (terrain-following) slices $z = 1$, $5$,
  $10$ and $20$ m above the ground, for the hourly simulations from 00:00
  to 07:00 of the 1st of February 2024. Each block shows the four slices
  of one hour and carries its own colour scale.}
  \label{fig:U_all_1}
\end{sidewaysfigure*}

\begin{sidewaysfigure*}
  \centering
  \includegraphics[width=\textwidth]{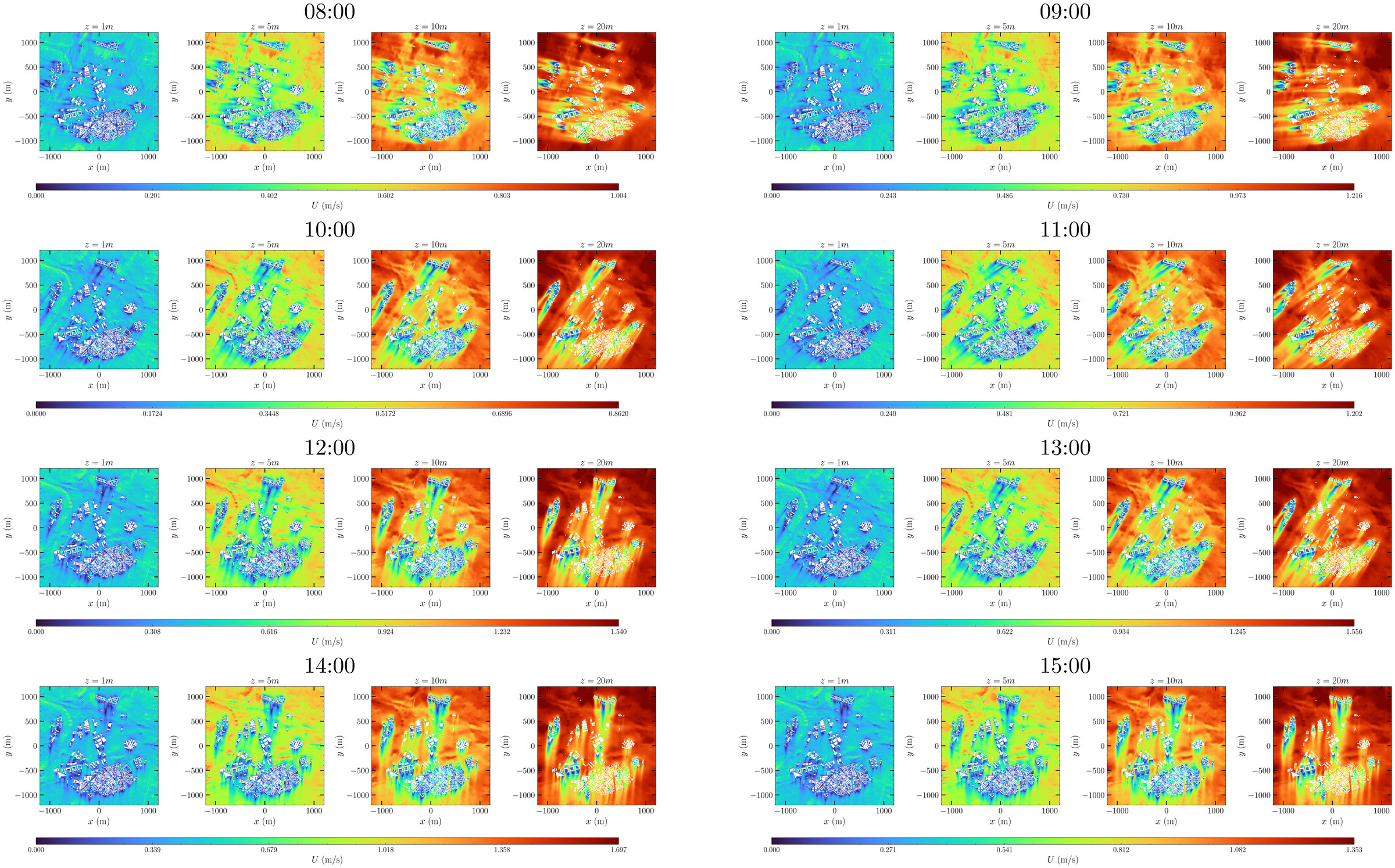}
  \caption{As figure \ref{fig:U_all_1}, for the hourly simulations from
  08:00 to 15:00.}
  \label{fig:U_all_2}
\end{sidewaysfigure*}

\begin{sidewaysfigure*}
  \centering
  \includegraphics[width=\textwidth]{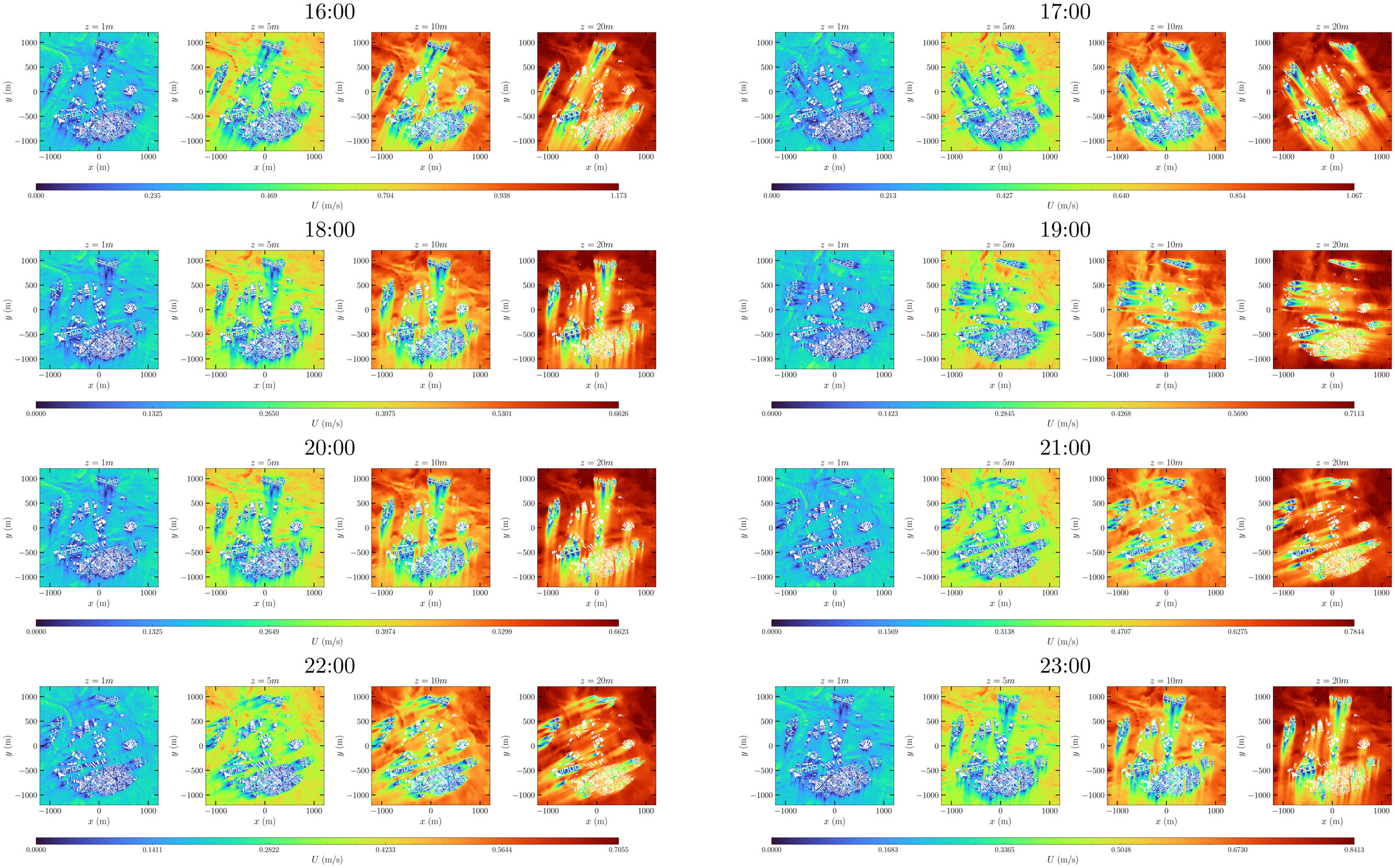}
  \caption{As figure \ref{fig:U_all_1}, for the hourly simulations from
  16:00 to 23:00.}
  \label{fig:U_all_3}
\end{sidewaysfigure*}

\begin{sidewaysfigure*}
  \centering
  \includegraphics[width=\textwidth]{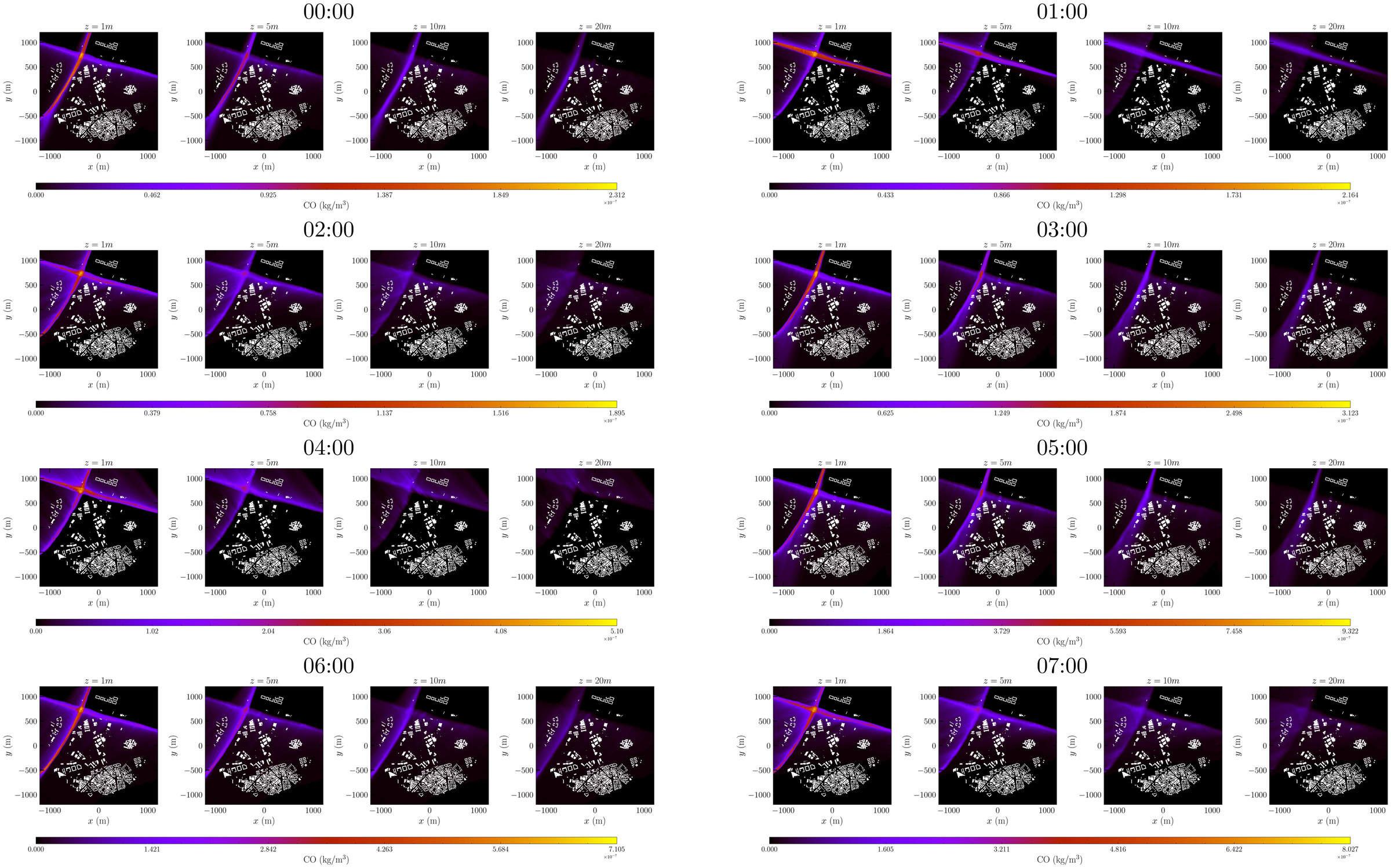}
  \caption{Carbon monoxide concentration at the topographic (terrain-following) slices
  $z = 1$, $5$, $10$ and $20$ m above the ground, for the hourly
  simulations from 00:00 to 07:00 of the 1st of February 2024. Each block
  shows the four slices of one hour and carries its own colour scale.}
  \label{fig:CO_all_1}
\end{sidewaysfigure*}

\begin{sidewaysfigure*}
  \centering
  \includegraphics[width=\textwidth]{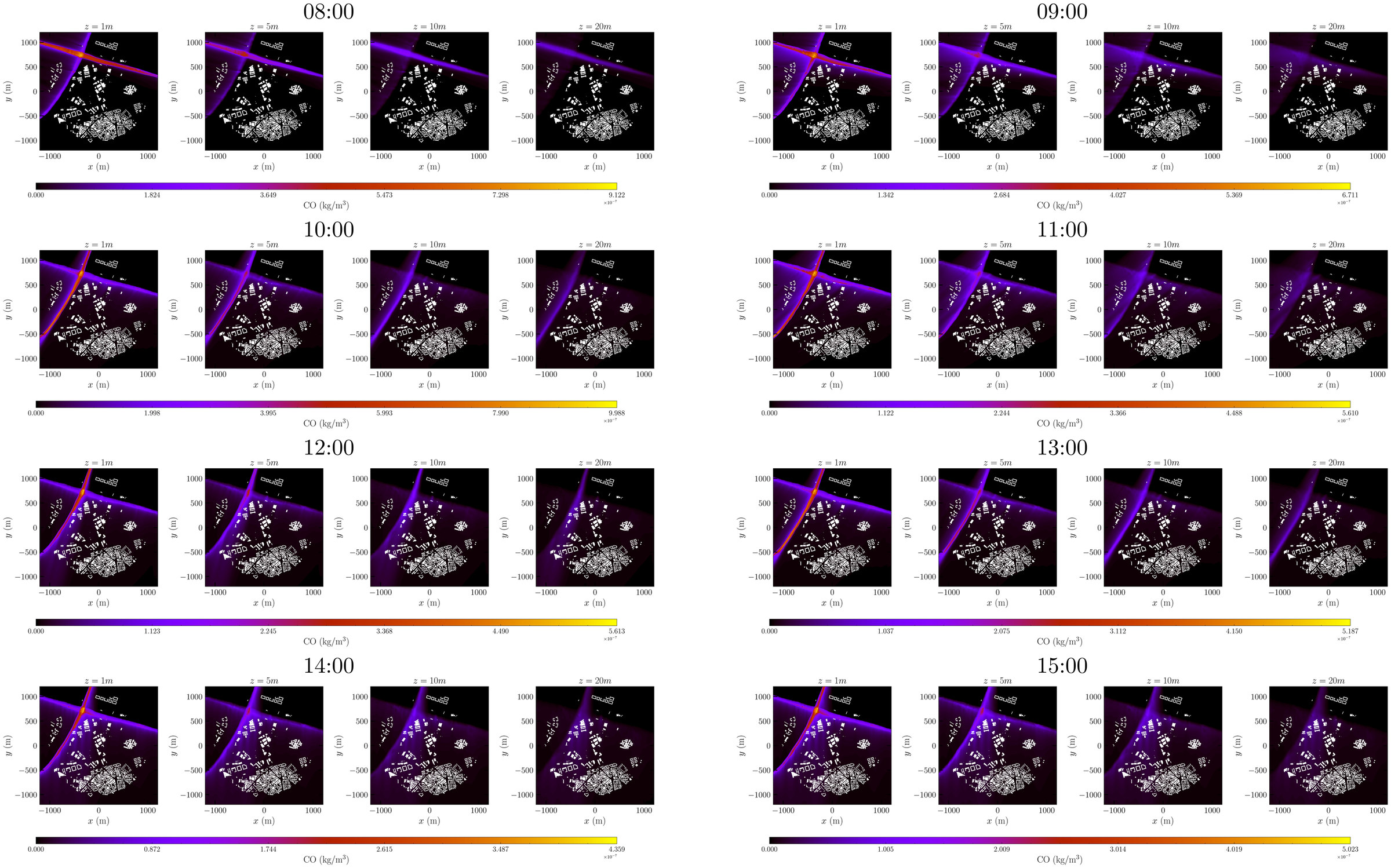}
  \caption{As figure \ref{fig:CO_all_1}, for the hourly simulations from
  08:00 to 15:00.}
  \label{fig:CO_all_2}
\end{sidewaysfigure*}

\begin{sidewaysfigure*}
  \centering
  \includegraphics[width=\textwidth]{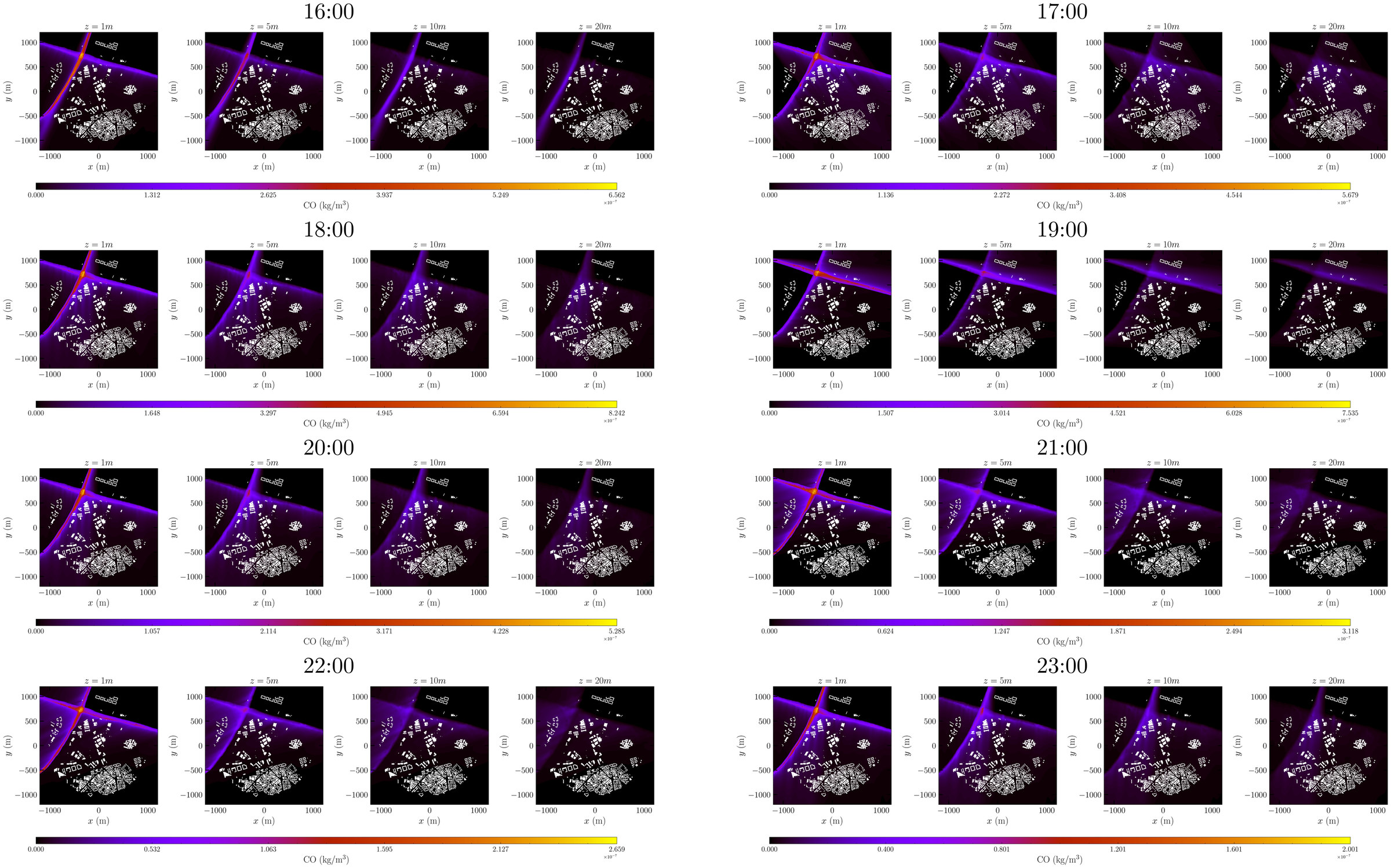}
  \caption{As figure \ref{fig:CO_all_1}, for the hourly simulations from
  16:00 to 23:00.}
  \label{fig:CO_all_3}
\end{sidewaysfigure*}

Figures \ref{fig:U_all_1}--\ref{fig:U_all_3} collect the velocity
magnitude fields of the twenty-four hourly simulations at the four
topographic (terrain-following) slices $z = 1$, $5$, $10$ and $20$ m above the ground, in the
format of figure \ref{fig:velocity_slices}, and figures
\ref{fig:CO_all_1}--\ref{fig:CO_all_3} the corresponding carbon monoxide
concentration fields. Each hourly block carries its own colour scale.

\section{Complete set of POD modes}
\label{app:pod}

\begin{sidewaysfigure*}
  \centering
  \includegraphics[width=\textwidth]{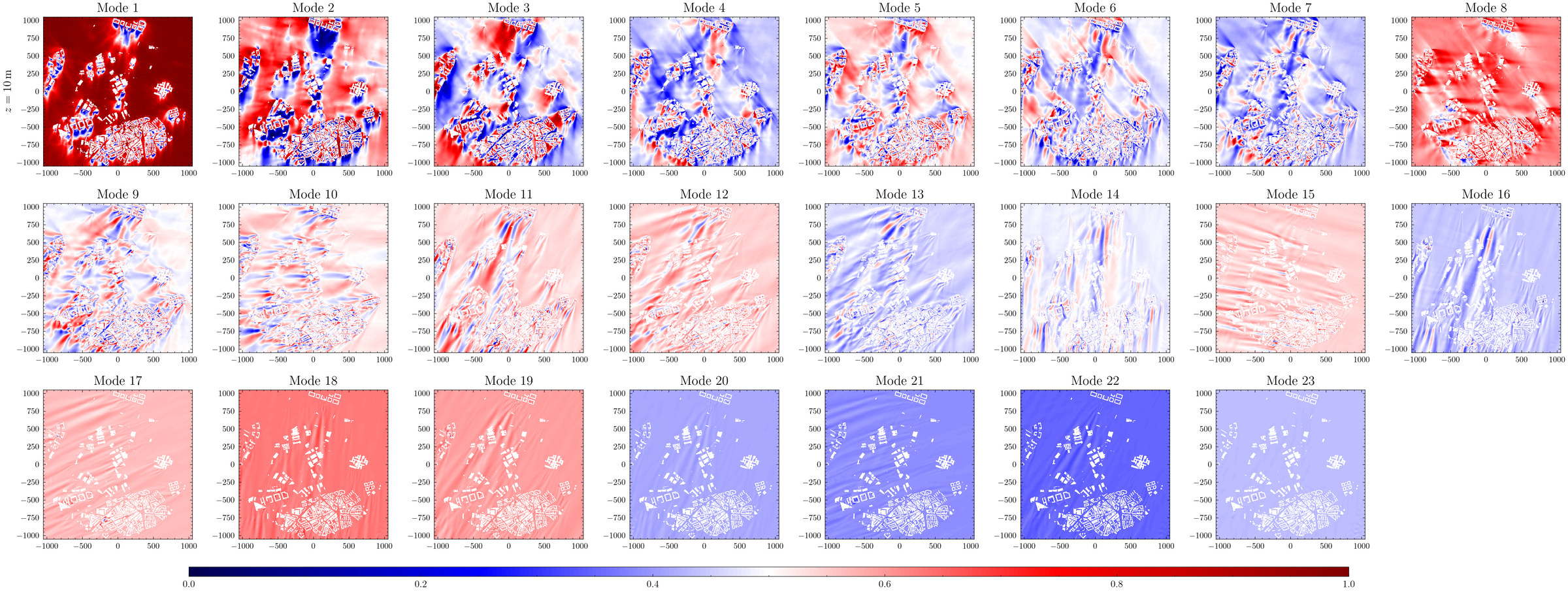}
  \caption{Complete set of the twenty-three POD modes of the
  single-variable decomposition of the velocity magnitude
  $U_{\mathrm{mag}}$, extending the top row of figure
  \ref{fig:podmodes}. The colour scale is the normalised per-slice mode
  amplitude.}
  \label{fig:pod_all_U1}
\end{sidewaysfigure*}

\begin{sidewaysfigure*}
  \centering
  \includegraphics[width=\textwidth]{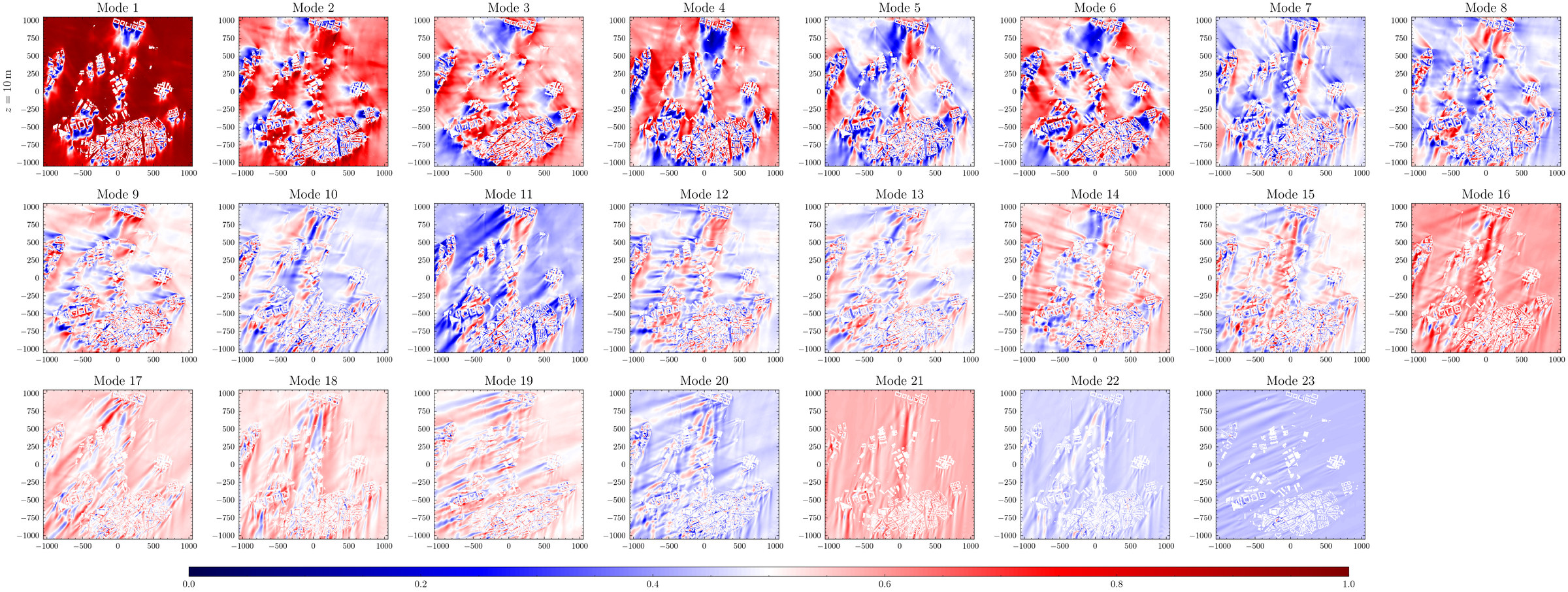}
  \caption{Complete set of the twenty-three POD modes of the
  two-variable decomposition of the velocity magnitude jointly with the
  CO concentration, velocity part $\bvarphi_a$, extending the bottom row
  of figure \ref{fig:podmodes}. The colour scale is the normalised
  per-slice mode amplitude.}
  \label{fig:pod_all_U2}
\end{sidewaysfigure*}

\begin{sidewaysfigure*}
  \centering
  \includegraphics[width=\textwidth]{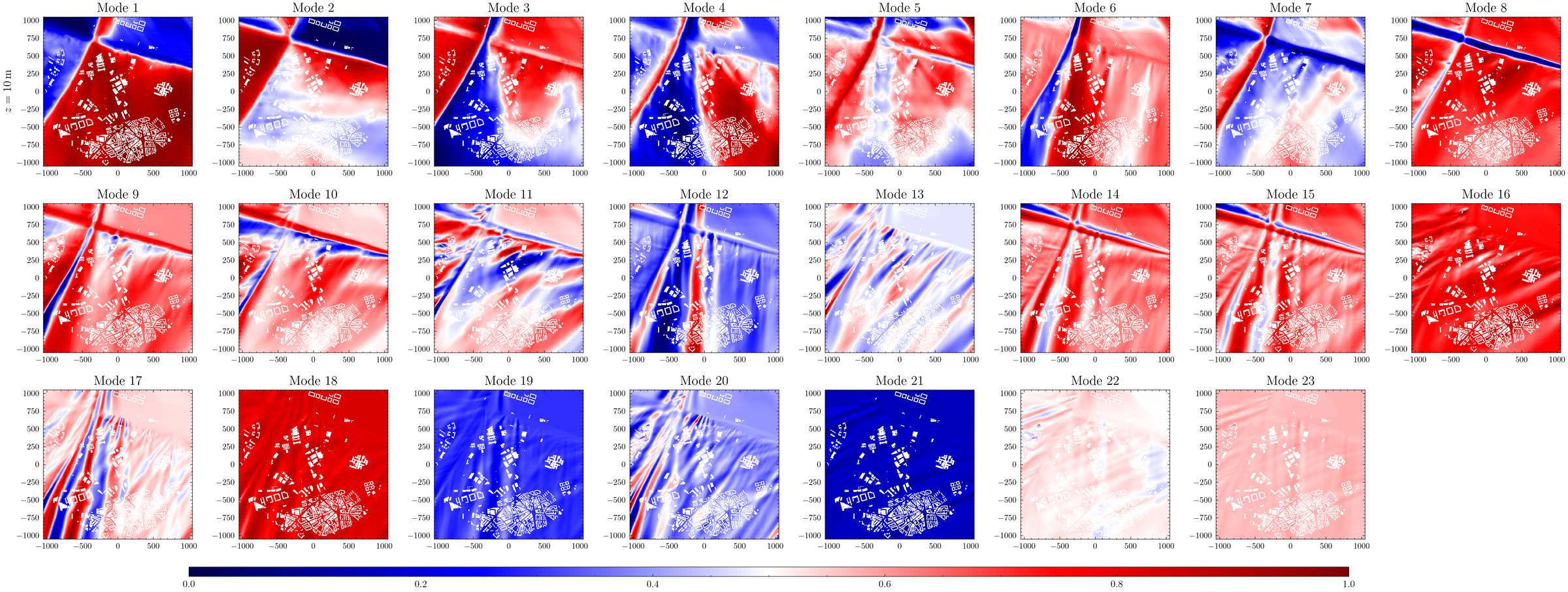}
  \caption{Complete set of the twenty-three POD modes of the
  single-variable decomposition of the CO concentration, extending the
  top row of figure \ref{fig:podmodes_CO}. The colour scale is the
  normalised per-slice mode amplitude.}
  \label{fig:pod_all_CO1}
\end{sidewaysfigure*}

\begin{sidewaysfigure*}
  \centering
  \includegraphics[width=\textwidth]{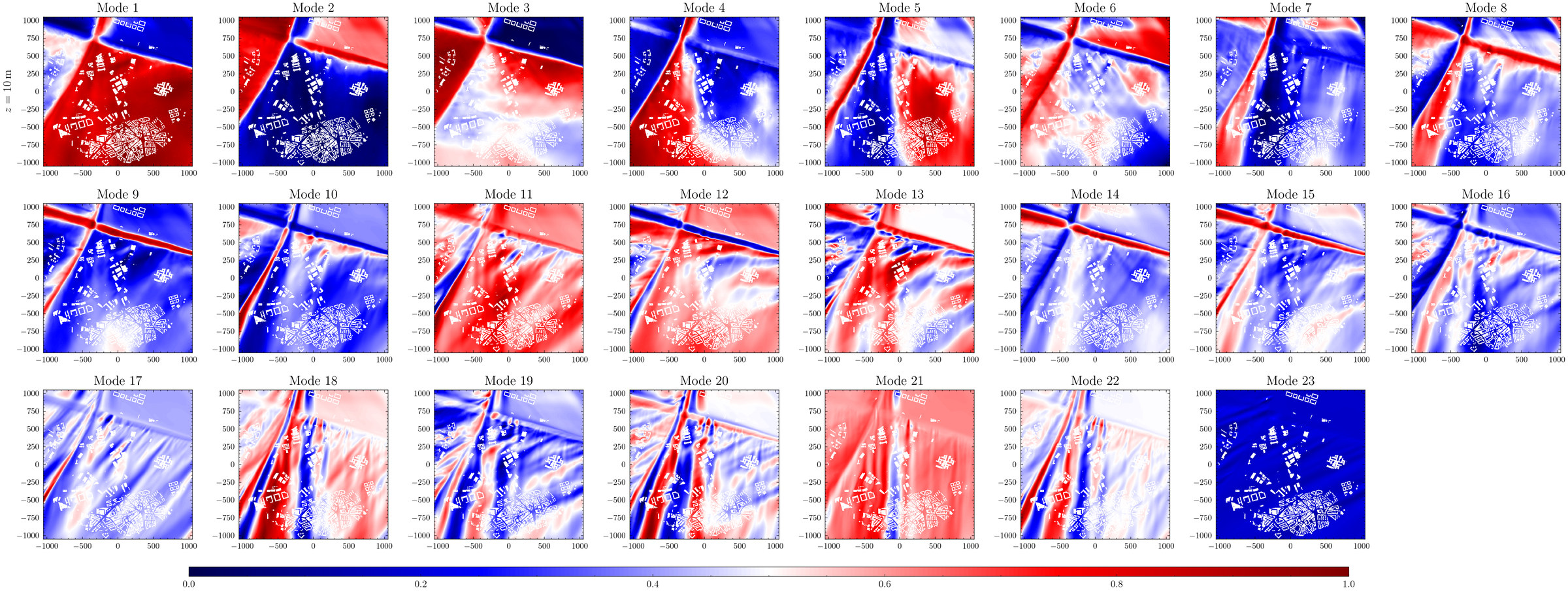}
  \caption{Complete set of the twenty-three POD modes of the
  two-variable decomposition of the CO concentration jointly with the
  velocity magnitude, pollutant part $\bvarphi_b$, extending the bottom
  row of figure \ref{fig:podmodes_CO}. The colour scale is the
  normalised per-slice mode amplitude.}
  \label{fig:pod_all_CO2}
\end{sidewaysfigure*}

Figures \ref{fig:podmodes} and \ref{fig:podmodes_CO} of the main text show
only the first four POD modes of each decomposition, ranked by energy.
Figures \ref{fig:pod_all_U1}--\ref{fig:pod_all_CO2} below report the
complete set of $N - 1 = 23$ non-trivial modes for the four
decompositions discussed in section \ref{sec:podpca_results}: the
single-variable and two-variable analyses of the velocity magnitude, and
the single-variable and two-variable analyses of the CO concentration.

\section{Participation of all principal components}
\label{app:pca}

\begin{sidewaysfigure*}
  \centering
  \includegraphics[width=\textwidth]{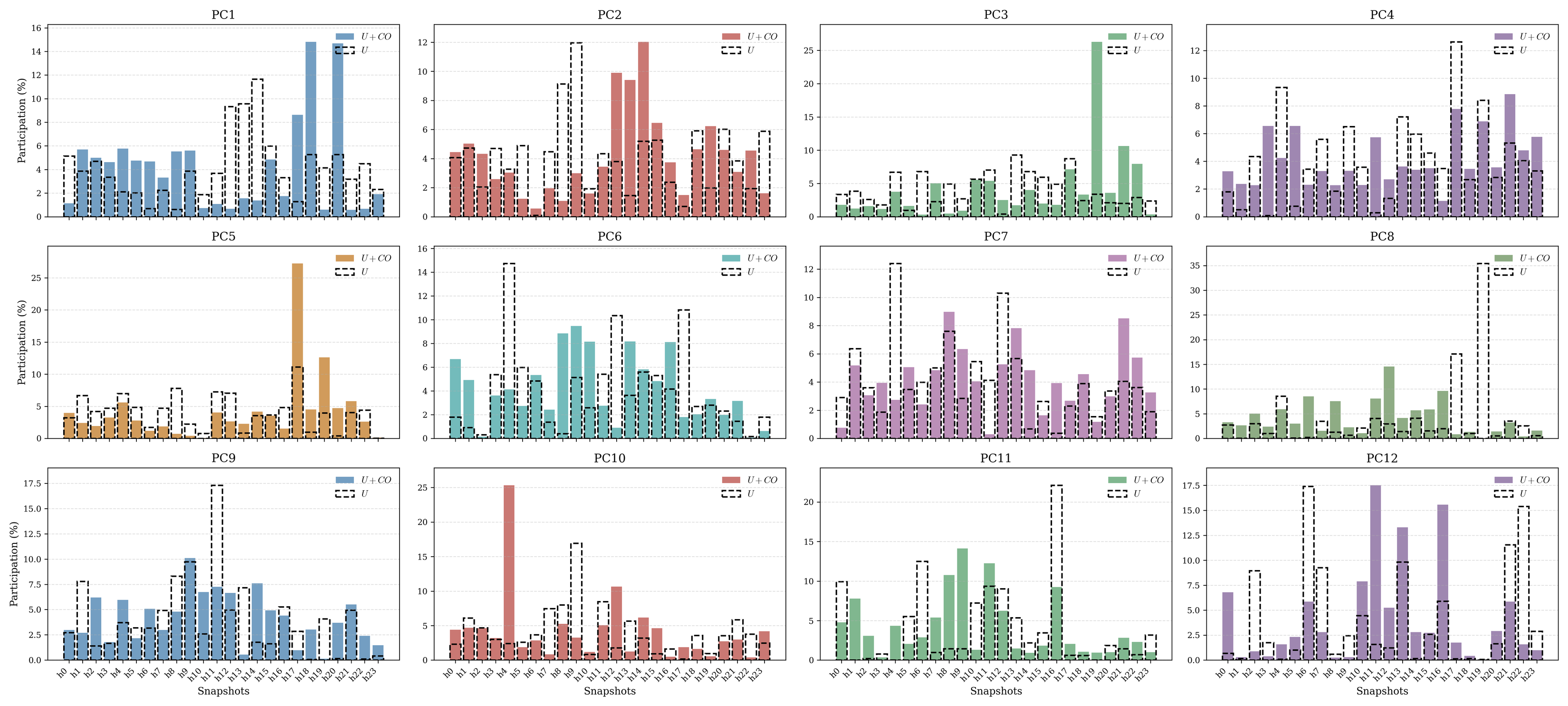}
  \caption{Participation of each of the twenty-four hourly snapshots
  (h0 to h23) in principal components PC1 to PC12. In every panel, the
  filled bars correspond to the coupled decomposition of the velocity
  magnitude and the CO concentration ($U + \mathrm{CO}$), and the black
  dashed outline to the velocity magnitude alone ($U$); the vertical axis
  is the participation $P_{ik}$ of the corresponding hourly snapshot, equation \eqref{eq:participation}, in percent,
  and the horizontal axis lists the twenty-four hourly snapshots. This
  figure and figure \ref{fig:pca_all_2} together extend figure
  \ref{fig:pca_participation} of the main text, where only the first six
  components are shown.}
  \label{fig:pca_all_1}
\end{sidewaysfigure*}

\begin{sidewaysfigure*}
  \centering
  \includegraphics[width=\textwidth]{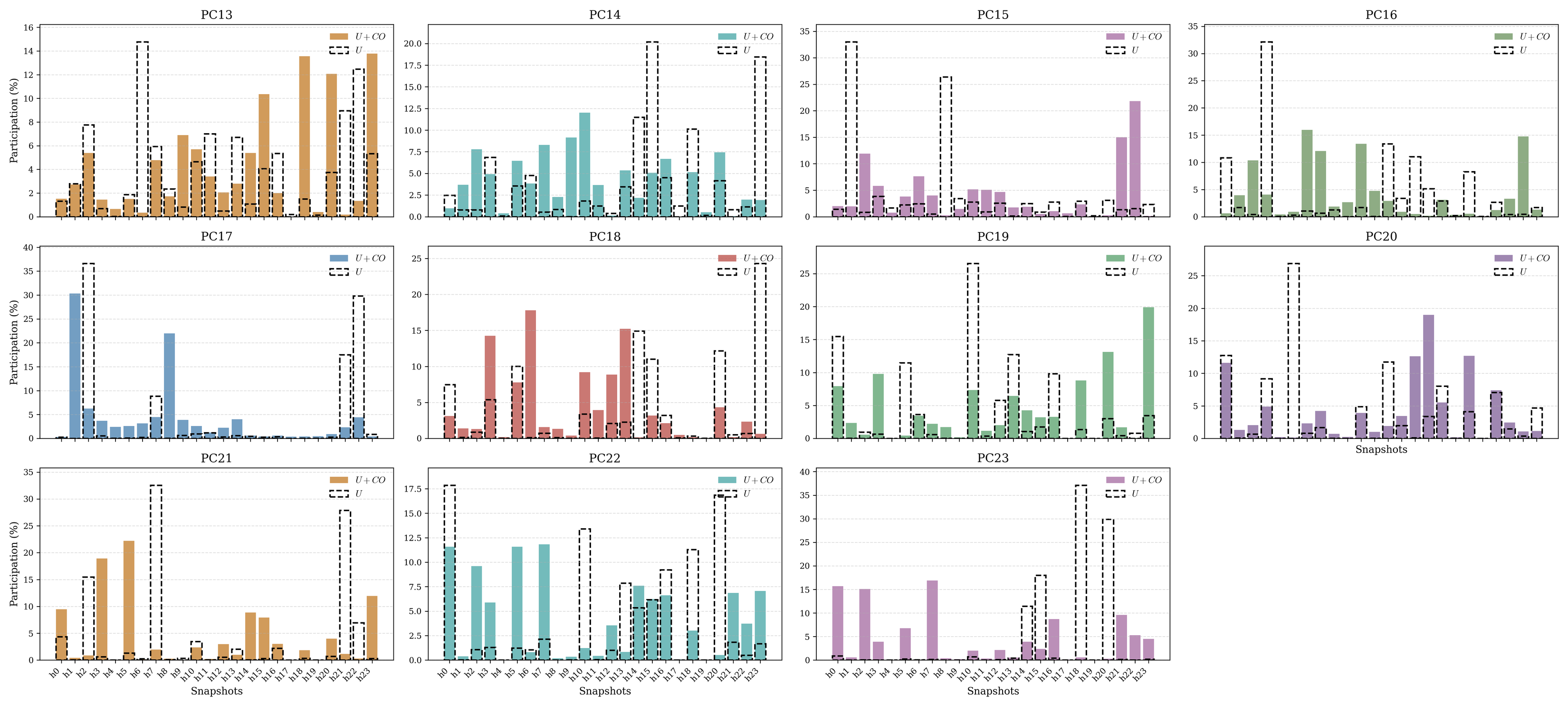}
  \caption{As figure \ref{fig:pca_all_1}, for principal components PC13
  to PC23.}
  \label{fig:pca_all_2}
\end{sidewaysfigure*}

Figure \ref{fig:pca_participation} in the main text shows, for brevity,
only the first six of the principal components obtained from the coupled
decomposition of the velocity magnitude and the CO concentration. Figures
\ref{fig:pca_all_1} and \ref{fig:pca_all_2} below report the complete set,
covering all $N - 1 = 23$ non-trivial principal components (PC1 to PC23),
in the same format as figure \ref{fig:pca_participation}.

\bibliographystyle{elsarticle-num}
\bibliography{main}

\end{document}